\documentclass[10pt,twocolumn,aps,pra,superscriptaddress,amsmath,amssymb,
longbibliography,floatfix, nofootinbib]{revtex4-1}
\usepackage[T1]{fontenc}
\usepackage[utf8]{inputenc}
\usepackage{capt-of}
\usepackage[USenglish]{babel}
\usepackage[sc,osf]{mathpazo}
\usepackage[scaled=0.86]{berasans}
\usepackage[scaled=1.03]{inconsolata}
\usepackage{amsthm}
\usepackage{bm,graphicx,booktabs}
\usepackage{xcolor,tikz}
\usetikzlibrary{arrows.meta,calc,positioning,decorations.pathreplacing}
\definecolor{linkblue}{HTML}{285C91}
\usepackage[colorlinks=true,allcolors=linkblue]{hyperref}
\usepackage{orcidlink}
\hypersetup{pdftitle={Classical Local Algorithms Beat QAOA on the Ring of Disagrees},pdfauthor={V Vijendran, Dax Enshan Koh, Syed M Assad}}
\definecolor{symblue}{HTML}{285C91}
\definecolor{breakred}{HTML}{BD5637}
\definecolor{hiergreen}{HTML}{198378}
\definecolor{ink}{HTML}{263849}
\newcommand{\R}{\mathbb R}
\newcommand{\Z}{\mathbb Z}
\newcommand{\E}{\mathbb E}
\newcommand{\Prob}{\mathbb P}
\newcommand{\1}{\mathbf 1}
\DeclareMathOperator{\sgn}{sgn}
\DeclareMathOperator{\Cut}{Cut}

\newcommand{\aodd}{\alpha_p^{\mathrm{odd}}}
\newcommand{\aunr}{\alpha_p^{\mathrm{unr}}}
\newcommand{\aqaoa}{\alpha_p^{\mathrm{QAOA}}}
\newcommand{\aub}{\alpha_p^{\mathrm{ub}}}
\newcommand{\fall}[2]{(#1)_{\underline{#2}}}
\newtheorem{theorem}{Theorem}
\newtheorem{proposition}[theorem]{Proposition}
\newtheorem{lemma}[theorem]{Lemma}
\newtheorem{corollary}[theorem]{Corollary}
\makeatletter
\@ifundefined{proof}{\newenvironment{proof}[1][Proof]{\par\noindent\textit{#1.}\ }{\hfill$\square$\par\smallskip}}{}

\def\@hangfrom@section#1#2#3{\@hangfrom{#1#2}#3}
\def\@hangfroms@section#1#2{#1#2}

\newcommand{\appendixtableofcontents}{%
  \begingroup
    \renewcommand{\tocname}{Appendix Table of Contents}%
    \hypersetup{linktoc=all}%
    \c@tocdepth=2\relax
    \let\apx@contentsline\contentsline
    \def\contentsline##1##2##3##4{}%
    \def\appendix@toc{\let\contentsline\apx@contentsline}%
    \def\l@section{\@dottedtocline{1}{0em}{2.8em}}%
    \def\l@subsection{\@dottedtocline{2}{2.8em}{2.4em}}%
    \def\l@subsubsection##1##2{}%
    \def\numberline##1{\hb@xt@\@tempdima{##1\hfil}}%
    \tableofcontents
  \endgroup
}
\makeatother
\newcommand{\cqt}{\href{https://ror.org/01mgdzc49}{Centre for Quantum Technologies}, \href{https://ror.org/01tgyzw49}{National University of Singapore}, Singapore 117543, Republic of Singapore}
\newcommand{\qinc}{Quantum Innovation Centre (Q.InC), \href{https://ror.org/036wvzt09}{Agency for Science, Technology and Research (A*STAR)}, 4 Fusionopolis Way, Kinesis \#05-01, Singapore 138635, Republic of Singapore}
\newcommand{\sit}{Engineering Cluster, \href{https://ror.org/01v2c2791}{Singapore Institute of Technology}, 1 Punggol Coast Road, Singapore 828608, Republic of Singapore}

\begin{document}
\title{Classical Local Algorithms Beat QAOA on the Ring of Disagrees}
\author{V Vijendran\,\orcidlink{0000-0003-3398-1821}}
\email{vjqntm@gmail.com}
\affiliation{\cqt}
\affiliation{\qinc}
\author{Dax Enshan Koh\,\orcidlink{0000-0002-8968-591X}}
\affiliation{\qinc}
\affiliation{\sit}
\author{Syed M Assad\,\orcidlink{0000-0002-5416-7098}}
\affiliation{\qinc}

\begin{abstract}
The ring of disagrees, or MaxCut on a cycle, is a minimal setting for
studying optimisation with limited local information. The optimal expected
cut fraction of the quantum approximate optimisation algorithm (QAOA) at
level $p$ was recently shown to be $(2p+1)/(2p+2)$ on cycles of length
$n\ge2p+2$. Can a classical local algorithm, in which every vertex applies the same rule to independent random seeds within radius $p$, exceed this value?
For independent uniform seeds in $[-1,1]$, we prove that the answer is no
if the rule is spin-flip odd, meaning that its output reverses almost surely
when all input seeds are negated. The optimum among such rules is exactly
the QAOA value, attained both by a cosine-weighted linear rule and by a
nonlinear rule using the seed of largest magnitude. Relaxing oddness
permits better cuts at every radius. At radius one, a four-symbol rule
achieves $97/128>3/4$. For every $p\ge2$, a translation-equivariant,
reflection-invariant rule based on the positions of the three largest
seeds cuts a larger expected fraction of edges than QAOA, by
$\Theta(p^{-2})$ as $p$ grows. Consulting further ranks of the window raises the expected cut fraction for $p\ge3$, and a correction based on the signs of the seeds adds a further $1/(4^p((p+1)!)^2)$ for every $p\ge2$. These rules are explicit and require no parameter optimisation. Moreover, a finite-label version of the top-three rule beats QAOA using $O(\log p)$ independent fair bits per vertex. A universal upper bound of $(2p+2)/(2p+3)$ places the top-three rule within $O(p^{-4})$ of the optimum over all measurable local rules in this model. Consequently, this optimum exceeds the level-$p$ QAOA value by $1/(4p^2)-5/(8p^3)+O(p^{-4})$ as $p\to\infty$.
\end{abstract}

\maketitle

\section{Introduction}
\label{sec:introduction}

The search for useful quantum algorithms that can operate with modest
circuit depth has motivated considerable interest in variational
approaches~\cite{cerezo2021variational,bharti2022noisy}. These algorithms
combine a parameterised quantum circuit with a classical optimiser, which
adjusts the circuit parameters to improve a chosen objective~\cite{mcClean2016theory}. The quantum approximate optimisation algorithm
(QAOA), introduced by Farhi, Goldstone, and Gutmann in 2014~\cite{Farhi2014},
applies this approach to combinatorial optimisation.

QAOA encodes the objective in a diagonal cost Hamiltonian and seeks a state
whose measurement yields good approximate solutions. For a maximisation
problem, maximising its expectation is equivalent to minimising the energy
of the negative cost Hamiltonian, whose ground states encode optimal
assignments. Starting from a uniform superposition, the circuit alternates
between cost and mixer evolutions. The cost evolution assigns phases
according to objective values, while the mixer allows these phase
differences to affect sampling probabilities through interference. At level
$p$, the circuit contains $p$ such alternations, controlled by $2p$ angles.
A classical optimiser tunes these angles using estimates of the expected
objective value obtained from measurements of the prepared state.

Increasing $p$ enlarges the family of available states and allows
information to propagate further through the circuit. For MaxCut, the cost
evolution couples qubits along graph edges, while the mixer acts on
individual qubits. Once the angles are fixed, each output has a backward
light cone contained within its radius-$p$ neighbourhood, so level-$p$ QAOA
is a quantum \emph{local} algorithm. This is the regime that shallow
circuits on near-term devices can reach, and it makes classical local
algorithms, in which each vertex chooses its output using only its
radius-$p$ neighbourhood, the natural point of comparison. Classical
algorithms with global access are not restricted in this way, so beating them
says little about what the circuit does with its limited view. Locality is also a limitation in its own right: on graphs of bounded degree, measurements at distant vertices are uncorrelated when $p$ is small, which is the starting point of the no-go results cited below~\cite{FGG2020typical,FGG2020worst}. Comparing QAOA with classical local algorithms of the same radius asks a sharper question: when both can use only the same local information, how effectively can each coordinate a good cut?

The \emph{ring of disagrees} is the sharpest setting for this comparison.
It is MaxCut on a cycle, or equivalently an antiferromagnetic Ising
ring~\cite{wang2018quantum}, and was one of the examples in the original
QAOA proposal, where Farhi, Goldstone, and Gutmann conjectured that, on
cycles with at least $2p+2$ vertices, the largest expected fraction of edges
cut by level-$p$ QAOA is
\begin{equation}
 \aqaoa=\frac{2p+1}{2p+2}.
 \label{eq:benchmark}
\end{equation}
With global access the problem is trivial, since on an even cycle an
alternating assignment cuts every edge. For a local algorithm, the
difficulty is purely one of coordination: each vertex must decide which of
the two alternating patterns to follow using only its local view, and
neighbouring vertices must agree despite seeing overlapping but different
parts of the ring. The ring therefore isolates the effect of locality from
the hardness of finding a global optimum, and asks directly how well
vertices can coordinate when each sees only radius $p$.

Coordination under limited information has a long history in classical
computer science. It appears in symmetry-breaking techniques such as
deterministic coin tossing and randomised maximal independent
sets~\cite{ColeVishkin1986,Luby1986}, and is studied systematically in
distributed computing~\cite{Linial1992,NaorStockmeyer1995,Suomela2013}. There, a processor at each vertex exchanges messages with its neighbours, so
after $p$ rounds it knows exactly its radius-$p$ neighbourhood, the same
information available to a level-$p$ QAOA output. When no perfect solution
can be assembled from such local views, approximation asks how many
constraints can still be satisfied. Algorithms of this kind can be described
as a common function applied to independent random labels, which gives a
factor of i.i.d.\ randomness~\cite{Lyons2017}. For a function of fixed
radius this is a finite-radius factor, and on a cycle it is a block factor.
Such rules have yielded large cuts in triangle-free
graphs~\cite{Hirvonen2017}, and they form a comparison class for QAOA far
broader than any single heuristic.

The lead has changed hands repeatedly between QAOA and classical local
algorithms. For MaxCut on high-girth regular graphs, classical local
algorithms match or outperform QAOA at level one~\cite{Hastings2019} and
level two~\cite{Marwaha2021}, with further constructions and bounds in
Refs.~\cite{BarakMarwaha2022,ThompsonParekhMarwaha2022}. Greater depth then reversed this:
QAOA at $p=11$ passes the earlier large-degree classical
benchmark~\cite{Basso2022}, and a modified classical construction passes it
again~\cite{Hastings2021}. Numerical experiments on low-girth graphs, such as
additive product graphs and planar grids, again show constant-depth QAOA
outperforming the best-known classical local algorithms~\cite{Li2025LowGirth}.

Once the locality restriction is dropped, classical algorithms can also
outperform QAOA. For Max E3LIN2 with each variable occurring in at most $D$
constraints, a classical algorithm~\cite{Barak2015} satisfies a
$1/2+\Omega(D^{-1/2})$ fraction of the constraints, beating the
$1/2+\Omega(D^{-3/4})$ fraction from the revised level-one QAOA
analysis~\cite{Farhi2014E3LIN2}, and global classical algorithms outperform
QAOA at every constant level on certain MaxCut instances~\cite{Bravyi2020}. Locality arguments give limits of a similar kind: for $p$ below a multiple of
$\log n$, QAOA cannot come close to optimal for maximum independent set on
random graphs~\cite{FGG2020typical}, nor for MaxCut on bipartite random regular graphs, where the optimum is easy to find  classically~\cite{FGG2020worst}.
Quantum algorithms can drop the restriction too. Recursive QAOA, introduced
in the same work, repeatedly uses level-one QAOA to eliminate
variables~\cite{Bravyi2020,bae2025modified,vijendran2026near}. Its level-one
version finds exact maximum cuts on cycles~\cite{Bravyi2020} and complete
graphs~\cite{bae2024recursive}, where level-one QAOA falls short, and a
modified version solves MaxCut exactly on bipartite graphs~\cite{bae2025modified}. However, the benefit of recursion diminishes
with problem size, which has been linked to the locality of the QAOA
subroutine~\cite{dw96-xxfy}. Overall, these results compare particular
algorithms rather than bounding all classical algorithms, so a meaningful
comparison must specify the graph family, the available information, and the
communication radius.

The ring of disagrees meets these requirements, and the conjecture on the
optimal performance of level-$p$ QAOA on it, Eq.~\eqref{eq:benchmark}, has
now been resolved. Marwaha~\cite{Marwaha2026} proved it for all $p$ using
quantum signal processing, with extensive assistance from ChatGPT~5.5~Pro and
some from Claude~Opus~4.8, and Kol \emph{et al.}~\cite{Kol2026} independently
reported a proof for even cycles, also AI-assisted and verified in Lean~4. The
matching upper bound was already known from the exact decomposition of the
residual energy by Mbeng, Fazio, and Santoro~\cite{Mbeng2019}, so what these
proofs settle is that QAOA attains it. The value holds whenever $n\ge2p+2$.
With the conjecture resolved, a sharper question becomes possible:
\emph{can a classical local algorithm with the same radius do better?} We show
that it can, at every radius. Answering it brings us back to where QAOA began.
The ring appeared in the original proposal, after which attention moved on to
high-girth graphs, bounded-degree constraint problems and no-go theorems~\cite{Bravyi2020,FGG2020typical,FGG2020worst}, and
we now return to the cycle. The comparison has come full circle---pun
intended, although we assure the reader that the argument is not circular.

\begin{figure*}[t]
  \centering
  \resizebox{\textwidth}{!}{%
\begingroup%
\definecolor{ringInk}{HTML}{242B2A}%
\definecolor{ringUnset}{HTML}{DADFE0}%
\definecolor{ringUp}{HTML}{B8DDA2}%
\definecolor{ringDown}{HTML}{EFA092}%
\definecolor{ringBlue}{HTML}{356E9F}%
\definecolor{ringViolet}{HTML}{795A90}%
\definecolor{ringBlueWash}{HTML}{E5F0F8}%
\definecolor{ringVioletWash}{HTML}{F0EAF5}%
\begin{tikzpicture}[
  x=1cm,y=1cm,line cap=round,line join=round,text=ringInk,
  ring edge/.style={draw=ringInk,line width=1.01pt},
  ring mouth/.style={draw=ringInk,line width=.78pt},
  ring band/.style={line width=23.6pt},
  ring band fill/.style={line width=22.45pt},
  ring hop/.style={->,>=stealth,shorten <=9.25pt,shorten >=11.0pt,line width=.99pt},
  ring step/.style={->,>=latex,draw=ringInk,line width=1.65pt},
  ring letter/.style={font=\sffamily\bfseries\small,inner sep=0pt,anchor=base west},
  ring seed/.style={font=\small,inner sep=.6pt},
  ring site/.style={font=\small,inner sep=0pt},
  ring math/.style={font=\small,inner sep=0pt},
  ring count/.style={font=\sffamily\bfseries\fontsize{15}{16}\selectfont,inner sep=0pt},
  ring count label/.style={font=\sffamily\small,inner sep=0pt}
]

\def\ringRadius{1.82}
\def\ringFaceRadius{.300}
\def\ringHaloRadius{.371}
\def\ringSeeds{{-.9,-.2,.4,-.7,.1,.8,-.3,.6,-.5,.05}}

\expandafter\let\expandafter\ringFor\csname @for\endcsname
\newcommand{\ringEvaluate}[1]{%
  \def\ringMaxMagnitude{-1}\def\ringSpin{1}%
  \ringFor\ringOffset:=-2,-1,0,1,2\do{%
    \pgfmathtruncatemacro{\ringNeighbour}{mod(#1+\ringOffset+10,10)}%
    \pgfmathsetmacro{\ringSeed}{\ringSeeds[\ringNeighbour]}%
    \pgfmathsetmacro{\ringMagnitude}{abs(\ringSeed)}%
    \ifdim\ringMagnitude pt>\ringMaxMagnitude pt\relax
      \let\ringMaxMagnitude\ringMagnitude
      \pgfmathtruncatemacro{\ringSpin}{sign(\ringSeed)*(1-2*mod(abs(\ringOffset),2))}%
    \else
      \ifdim\ringMagnitude pt=\ringMaxMagnitude pt\relax
        \def\ringSpin{1}
      \fi
    \fi
  }%
}
\ringEvaluate{9}\let\ringPreviousSpin\ringSpin
\def\ringCutCount{0}
\ringFor\ringSite:=0,1,2,3,4,5,6,7,8,9\do{%
  \ringEvaluate{\ringSite}%
  \expandafter\let\csname ringFigOneSpin\ringSite\endcsname\ringSpin
  \ifnum\ringSpin=\ringPreviousSpin\relax\else
    \edef\ringCutCount{\number\numexpr\ringCutCount+1\relax}%
  \fi
  \let\ringPreviousSpin\ringSpin
}

\newcommand{\ringSmile}{%
  \draw[ring mouth] (-.171,-.026)
    .. controls (-.103,-.182) and (.103,-.182) .. (.171,-.026);}
\newcommand{\ringFrown}{%
  \draw[ring mouth] (-.171,-.146)
    .. controls (-.089,.018) and (.089,.018) .. (.171,-.146);}
\newcommand{\ringEyesAndOutline}{%
  \draw[draw=ringInk,line width=.98pt] (0,0) circle[radius=\ringFaceRadius];
  \foreach \eye in {-.091,.091}
    \fill[ringInk] (\eye,.074) circle[radius=.0195];}

\newcommand{\ringSplitFace}[1]{%
  \ifodd#1\relax
    \def\ringLeftFill{ringDown}\def\ringRightFill{ringUp}%
    \let\ringLeftMouth\ringFrown\let\ringRightMouth\ringSmile
  \else
    \def\ringLeftFill{ringUp}\def\ringRightFill{ringDown}%
    \let\ringLeftMouth\ringSmile\let\ringRightMouth\ringFrown
  \fi
  \fill[\ringRightFill] (0,0) circle[radius=\ringFaceRadius];
  \fill[\ringLeftFill] (0,\ringFaceRadius)
    arc[start angle=90,end angle=270,radius=\ringFaceRadius] -- cycle;
  \draw[draw=ringInk!48,line width=.36pt]
    (0,-\ringFaceRadius)--(0,\ringFaceRadius);
  \begin{scope}
    \clip (-.30,-.30) rectangle (-.012,.30);
    \ringLeftMouth
  \end{scope}
  \begin{scope}
    \clip (.012,-.30) rectangle (.30,.30);
    \ringRightMouth
  \end{scope}
  \ringEyesAndOutline
}
\newcommand{\ringFace}[2]{%
  \ifcase#1\relax
    \fill[ringUnset] (0,0) circle[radius=\ringFaceRadius];
    \draw[ring mouth] (-.120,-.088)--(.120,-.088);
    \ringEyesAndOutline
  \or
    \ringSplitFace{#2}%
  \or
    \ifnum\csname ringFigOneSpin#2\endcsname=1\relax
      \fill[ringUp] (0,0) circle[radius=\ringFaceRadius];\ringSmile
    \else
      \fill[ringDown] (0,0) circle[radius=\ringFaceRadius];\ringFrown
    \fi
    \ringEyesAndOutline
  \fi
}

\newcommand{\ringWindows}{%
  \def\ringWindowU{(rv0)--(rv1)--(rv2)--(rv3)--(rv4)}
  \def\ringWindowV{(rv6)--(rv7)--(rv8)--(rv9)--(rv0)}
  \draw[ring band,draw=ringBlue!58]   \ringWindowU;
  \draw[ring band,draw=ringViolet!58] \ringWindowV;
  \draw[ring band fill,draw=ringBlueWash]   \ringWindowU;
  \draw[ring band fill,draw=ringVioletWash] \ringWindowV;
}
\newcommand{\ringSeedArrows}[2]{%
  \foreach \fromSite/\toSite in {#2}{%
    \draw[draw=#1!82!black,line width=.79pt] (rv\fromSite)--(rv\toSite);
    \draw[ring hop,draw=#1!90!black] (rv\fromSite)--(rv\toSite);
  }%
}
\newcommand{\ringCentreLabel}[2]{%
  \node[ring count] at (0,.12) {#1};
  \node[ring count label] at (0,-.23) {#2};
}
\newcommand{\ringRadiusLabel}{%
  \node[ring count] at (0,.27) {Radius};
  \node[ring count label] at (0,-.19) {\textit{p}\enspace=\enspace 2};
}
\newcommand{\ringPanel}[3]{%
  \begin{scope}[shift={(#1,0)}]
    \foreach \j in {0,...,9}
      \coordinate (rv\j) at ({90-36*\j}:\ringRadius);
    \ifnum#2=1\relax \ringWindows\fi
    \foreach \j in {0,...,9}{%
      \pgfmathtruncatemacro{\nextSite}{mod(\j+1,10)}
      \draw[ring edge] (rv\j)--(rv\nextSite);
    }
    \ifnum#2=1\relax
      \ringSeedArrows{ringBlue}{0/1,1/2,4/3,3/2}
      \ringSeedArrows{ringViolet}{0/9,9/8,6/7,7/8}
    \fi
    \foreach \j in {0,...,9}{%
      \begin{scope}[shift={(rv\j)}]\ringFace{#2}{\j}\end{scope}
    }
    \foreach \j/\tint in {2/ringBlue,8/ringViolet}
      \draw[draw=\tint,line width=1.06pt] (rv\j) circle[radius=\ringHaloRadius];
    \ifnum#2=1\relax
      \node[ring site,text=ringBlue,anchor=west,xshift=.58cm] at (rv2) {$u$};
      \node[ring site,text=ringViolet,anchor=east,xshift=-.58cm] at (rv8) {$v$};
    \else
      \node[ring site,text=ringBlue]   at (28:1.37) {$u$};
      \node[ring site,text=ringViolet] at (152:1.37) {$v$};
    \fi
    \ifcase#2\relax
      \foreach \j/\where in {0/south,1/south west,2/west,3/west,
          4/north west,5/north,6/north east,7/east,8/east,9/south east}{%
        \pgfmathsetmacro{\valueAtSite}{\ringSeeds[\j]}
        \node[ring seed,anchor=\where] at ({90-36*\j}:2.267)
          {$\pgfmathprintnumber[fixed,precision=2]{\valueAtSite}$};
      }
      \node[ring math] at (0,-.035)
        {$\sigma_j\stackrel{\mathrm{iid}}{\sim}\mathrm{Unif}[-1,1]$};
    \or
      \ringRadiusLabel
    \or
      \ringCentreLabel{\ringCutCount/10}{Edges Cut}
    \fi
    \node[ring letter] at (-2.22,2.39) {#3)};
  \end{scope}%
}

\ringPanel{0}{0}{a}
  \ringPanel{6.12}{1}{b}
  \ringPanel{12.24}{2}{c}
  \draw[ring step] (2.65,0)--(3.65,0);
  \draw[ring step] (8.75,0)--(9.75,0);
\end{tikzpicture}%
\endgroup%
%
  }
  \caption{\textbf{From Private Seeds to a Cut on the Ring of Disagrees.}
\textbf{(a)} Each vertex is a processor with its own random-number
generator. The private seeds $\sigma_j$ are independent draws from
the same law, here uniform on $[-1,1]$. The numbers show one
realisation on $C_{10}$, with all spins initially unset (grey faces).
\textbf{(b)} The arrows show seeds travelling one edge per communication
round. After $p$ rounds a processor can read the seeds originating
at most $p$ edges away. On a ring, these are its own seed and the
$p$ seeds on either side. Every vertex $j$ applies the same rule
$X_j=f_p(\sigma_{j-p},\ldots,\sigma_{j+p})$ to these $2p+1$ seeds,
with indices taken modulo $n$. Because only seeds enter $f_p$, each
processor can decide as soon as its window is available. The
processors can work in parallel, and their order of completion has
no effect on any spin. At $p=2$, the blue and violet bands mark the
five-seed windows of $u$ and $v$, respectively. The split faces
denote the two possible output spins.
\textbf{(c)} The radius-two rule of Section~\ref{sec:nonlinear-rule}
selects the seed of largest magnitude in its window. It keeps that seed's sign when the seed sits at an even position of the window, counting from the left end, and reverses it otherwise. Both $u$ and $v$ select $-0.9$ two edges away and return $-1$. The seeds $-0.9$ and $0.8$ lie five edges apart, so each five-seed window contains exactly one of them. Their opposite signs give the same
alternating pattern around the ring. All ten edges are cut, each joining a green smile ($+1$) to a red frown ($-1$); this realisation is better than typical, since averaged over seeds the rule cuts a fraction $5/6$ of the edges at $p=2$.}
\label{fig:ring-locality}
\end{figure*}
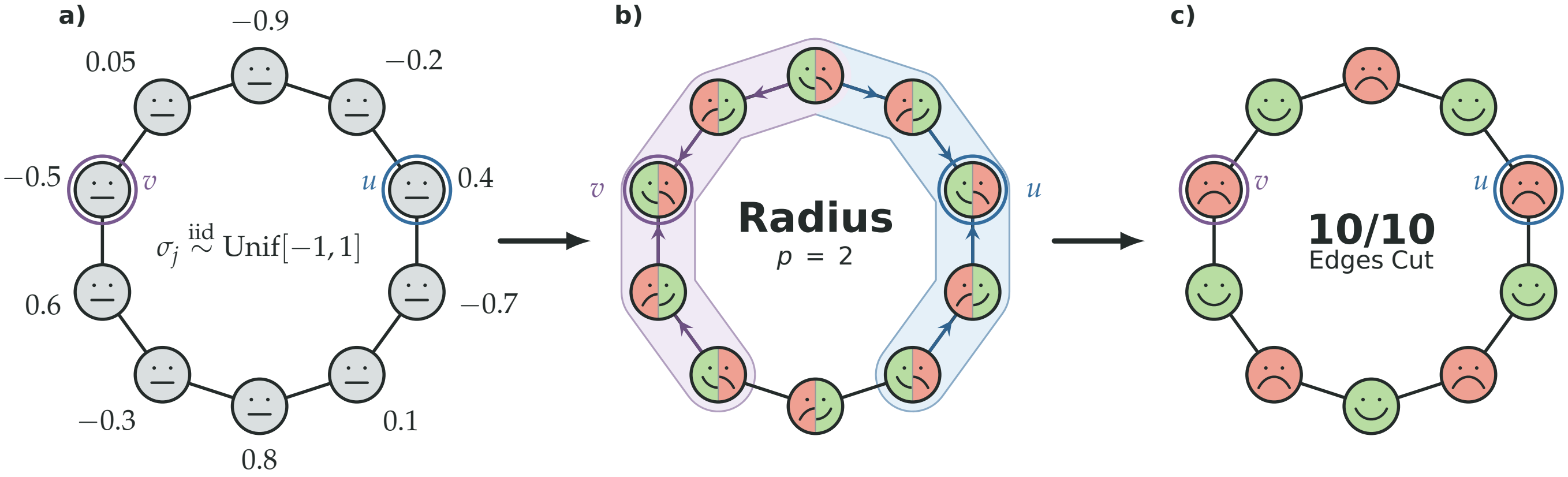

We work in an anonymous classical model.\footnote{By \emph{anonymous} we mean
that vertices have no unique identifiers or other labels. Every vertex runs the same rule, and the only things that distinguish one vertex from another are its own seed and the seeds it receives from its neighbours, together with a common orientation of the ring, which reflection-invariant rules do not need.} Each vertex draws an independent uniform seed in $[-1,1]$. After $p$ rounds, in which neighbours relay seeds one edge per round, every vertex can read the $2p+1$ seeds in its radius-$p$ neighbourhood, and applies the same measurable function $f_p$ to this window. Neighbouring vertices can still coordinate because their windows overlap. Figure~\ref{fig:ring-locality} follows one realisation on $C_{10}$ at $p=2$, from the private seeds\footnote{A seed is \emph{private} when only its own vertex knows it at the start. There is no shared source of randomness, so any common random choice must be built from the seeds that travel along the edges. Shared randomness would ease coordination, as Section~\ref{sec:discussion} discusses for a shared random sign.} through the communication rounds to the resulting cut, with the overlapping windows of two neighbouring vertices highlighted and the largest-magnitude rule described below as the local rule. The rule is independent of the cycle length, and vertices have no identifiers, distinguished origin, or prescribed alternating partition, since any of these would ease coordination without changing the radius; in a parameterised quantum circuit, site-dependent parameters can play this role
\cite{vijendran2024expressive,govia2021freedom,ng2024analytical}.
We distinguish rules that are \emph{spin-flip odd}, meaning that negating
every input seed negates the output spin, from rules with no such
restriction. Because negating all seeds preserves their joint distribution,
an odd rule produces each output assignment and its global spin flip with
equal probabilities. This distributional symmetry alone does not imply
oddness, since it does not specify how the output changes when a given input
is negated.

We prove that, for every $p\ge1$ and $n\ge2p+2$, the best
spin-flip-odd classical rule of radius $p$ on $C_n$ has the same
expected cut fraction as optimally tuned level-$p$ QAOA,
$\aodd=\aqaoa$. The upper bound follows from a parity argument
on an auxiliary path of $2p+2$ edges, each with the same cut
probability as an edge of the ring. The seed windows at the two
ends are negatives of one another, so every odd rule assigns
opposite spins to the ends of an even-length path and must leave
at least one edge uncut. Two translation-equivariant,
reflection-invariant rules attain the bound. The first takes the
sign of a weighted sum of the seeds, with cosine weights that
alternate in sign across the window. The second selects the seed of largest magnitude and takes its sign if the seed sits at an even position of the window, counting from the left end, and
reverses it otherwise. For Hastings's linear local updates~\cite{Hastings2019}, we give
explicit parameter schedules that reproduce the cosine rule's cut
at odd depth and bring the expected cut fraction arbitrarily
close to $\aqaoa$ at even depth (Appendix~\ref{app:hastings}).

Any classical improvement over QAOA must therefore break oddness: a rule that
beats the odd optimum by $\delta>0$ must give the same spin on a seed window
and on its negation with probability at least $(2p+2)\delta$. At radius one,
very little structure is needed. A rule in which each vertex records only
which quarter of $[-1,1]$ each seed in its window falls into cuts a fraction
$97/128>3/4$ of the edges, as can be checked exactly by finite enumeration.
Flin \emph{et al.}~\cite{Flin2026} had already proved a stronger radius-one
value with continuous seeds,
$0.75882<\alpha_1^{\mathrm{unr}}\le0.76121$, so our four-symbol rule is a
compact witness rather than the sharpest radius-one result.

For every $p\ge2$, we give an explicit rule that exceeds QAOA. The
\emph{top-three} rule uses only the positions of the three largest seeds in
its window. When the largest seed is in the interior, it serves as the local
reference for alternation: both neighbours can see it, and it sits at
positions of opposite parity in their two windows. When it is at a window
endpoint, one neighbour cannot see it, and the next two ranks resolve the
ambiguity. The rule is translation equivariant and reflection invariant, so
it needs neither a distinguished vertex nor a preferred direction, and its
expected cut fraction is
\begin{equation}
 \alpha_p(f_p^{(3)})
 =1-\frac{2p^2-p+1}{(p+1)(2p-1)(2p+1)},
 \qquad p\ge2,
 \label{eq:Cintro}
\end{equation}
which exceeds $\aqaoa$ for every $p\ge2$ by an amount of order $p^{-2}$. At
radius two this is $38/45$ against $5/6$. The rule takes $O(p)$ comparisons
per vertex and requires no parameter optimisation.

The top-three rule belongs to a hierarchy of top-$k$ rules, $2\le k\le2p+1$,
in which a top-$k$ rule consults the positions of the $k$ largest seeds. The
top-two rule matches QAOA at $p=2$ and exceeds it for $p\ge3$, so the third
rank is what gives an improvement at every $p\ge2$. Consulting more ranks
never decreases the cut on any assignment of distinct seeds, and each rank
from $3$ through $2p-1$ strictly increases the expected cut fraction, after
which nothing changes. We call the rule at $k=2p-1$ the full rule. It
coincides with the top-three rule at $p=2$, and at radius three the top-two,
top-three and full rules cut $37/42$, $31/35$ and $1117/1260$ of the edges.
Because the top-$k$ rules use only the relative order of the seeds, they
ignore signs, and the full rule leaves room for improvement: it assigns spin
$+1$ to every strictly monotone window, so the edges inside a monotone run
are left uncut. Flipping the spin to $-1$ at the centre of a monotone window
with exactly $p+1$ negative seeds, where the run crosses zero, never
decreases the cut and sometimes cuts two previously uncut edges. This
\emph{sign-corrected} rule $\widehat f_p$ is reflection invariant and exceeds
the full rule by $1/(4^p((p+1)!)^2)$ in expected cut fraction for every
$p\ge2$.

All of these rules use continuous seeds, which supply an unbounded amount of
private randomness, so it is natural to ask whether the improvement over QAOA
depends on this (Section~\ref{sec:finite-randomness}). It does not. Two
private fair bits per vertex are necessary and sufficient to beat QAOA at
radius one, and a single bit suffices at radii two and three, where the exact
one-bit optima are $27/32$ and $113/128$. For every $p\ge2$, a finite-label
version of the top-three rule still beats QAOA with $O(\log p)$ independent
fair bits per vertex.

How much more could any local rule cut than the rules above? Write $\aunr$
for the supremum of the expected cut fraction over all measurable radius-$p$
rules, including rules that distinguish the two directions around the ring
and use the full numerical values of their seeds. An upper bound comes from
an auxiliary odd cycle of length $2p+3$, the shortest on which the two
windows at an edge cover $2p+2$ distinct seeds. Every edge of this cycle has
the same cut probability as an edge of $C_n$, yet every spin assignment
leaves at least one edge uncut. Hence $\aunr\le\aub=(2p+2)/(2p+3)$, and a
result of Alon and Feldheim~\cite{AlonFeldheim2014} on overlapping windows of
independent seeds makes this bound strict for every fixed $p$. Combined with
the rules above, this gives, for every $p\ge2$,
\begin{equation}
 \aodd=\aqaoa
 <\alpha_p(f_p^{(3)})
 <\alpha_p(\widehat f_p)
 \le\aunr<\aub .
 \label{eq:central}
\end{equation}
At $p=1$ the four-symbol rule likewise gives
$\alpha_1^{\mathrm{QAOA}}<\alpha_1^{\mathrm{unr}}$.

This interval is narrow. The top-three value lies within $O(p^{-4})$ of
$\aub$, and the sign-corrected rule is closer still. Although the strict
inequality means $\aub$ itself is never attained, $\aunr$ is squeezed between
the value of our rules and $\aub$, so the optimal gain over QAOA is
determined through order $p^{-3}$,
\[
 \aunr-\aqaoa
 =\frac{1}{4p^2}-\frac{5}{8p^3}+O(p^{-4}).
\]
The exact value of $\aunr$ at fixed radius, and whether this expansion has a
$p^{-4}$ term, remain open (Section~\ref{sec:discussion}).

These results compare the best expected cut fractions that classical local
rules and level-$p$ QAOA with optimal angles can reach at the same radius.
They determine the classical odd optimum exactly and give explicit rules
within $O(p^{-4})$ of the best possible unrestricted value. How well more
general quantum local algorithms can do at the same radius remains open.

The paper is organised as follows. Section~\ref{sec:model} introduces
MaxCut on the ring, the classical local model, QAOA on the ring, and the
spin-flip symmetry that separates odd rules from the rest.
Section~\ref{sec:symmetric} proves that the odd optimum equals the QAOA value
and gives two rules that attain it. Section~\ref{sec:breaking} establishes a
universal upper bound for all radius-$p$ rules, relates the gain over QAOA to
how often a rule violates oddness, and constructs rules that beat QAOA: the
four-symbol rule, the top-three rule, the hierarchy of top-$k$ rules, the
sign correction, and finite-randomness versions.
Section~\ref{sec:near} shows how close these rules come to the optimum,
Section~\ref{sec:discussion} discusses the results and open questions, and
Section~\ref{sec:conclusion} concludes. The appendices contain the detailed
proofs and exact counts, together with the implementation of the cosine rule
through Hastings's local updates.

\section{Preliminaries}
\label{sec:model}

\subsection{MaxCut and the Ring of Disagrees}
\label{sec:maxcut}

Let $G=(V,E)$ be a finite, simple, undirected graph with unweighted edges. The maximum-cut problem, or MaxCut, asks for a partition of
$V$ into two sets that maximises the number of edges between them.
Representing the two sets by spins $x_v\in\{-1,+1\}$, the size of
the cut is
\begin{equation}
    \Cut_G(x)
    =\sum_{\{u,v\}\in E}\frac{1-x_ux_v}{2}.
    \label{eq:cut-general}
\end{equation}
Each edge contributes one when its endpoint spins disagree and zero
otherwise.

Finding a maximum cut is $\mathsf{NP}$-hard on general graphs, and deciding
whether a cut of at least a prescribed size exists is $\mathsf{NP}$-complete
even for unweighted graphs~\cite{Garey1976}. This has motivated
approximation algorithms with provable guarantees. Assigning each
vertex independently to either part with equal probability cuts
each edge with probability $1/2$, giving an expected cut size of
$|E|/2$. The Goemans--Williamson algorithm provides a stronger
worst-case guarantee through a semidefinite relaxation, producing
a cut whose expected size is at least $\alpha_{\mathrm{GW}}$ times the
optimum~\cite{GoemansWilliamson1995}, where
$\alpha_{\mathrm{GW}} =  \min_{0<\theta<\pi}
\theta
\csc^2(\theta/2)/\pi
\approx 0.878567$.

There are also limits to
approximation. H{\aa}stad proved that achieving any fixed
approximation guarantee greater than $16/17$ is
$\mathsf{NP}$-hard~\cite{Hastad2001}, while Khot, Kindler, Mossel, and
O'Donnell showed that, under the Unique Games Conjecture\footnote{In October 2026,
OpenAI released a collection of manuscripts addressing several open problems,
including a claimed proof of the Unique Games
Conjecture~\cite{OpenAIUniqueGames2026}.},
achieving any fixed approximation guarantee greater than
$\alpha_{\mathrm{GW}}$ is
$\mathsf{NP}$-hard~\cite{KhotKindlerMosselODonnell2007}\footnote{OpenAI also claims a
direct proof of this MaxCut hardness threshold~\cite{OpenAIMaxCut2026}, which
would establish the result without assuming the Unique Games Conjecture.}.
These worst-case barriers concern general graphs; more restricted
graph families can admit exact polynomial-time algorithms.

Cycles form one such family. We consider the cycle $C_n$ on
vertices $0,\ldots,n-1$, with edges joining consecutive vertices
and indices understood modulo $n$. Every vertex therefore has
exactly two neighbours. In the QAOA literature, MaxCut on this
graph is known as the \emph{ring of disagrees}~\cite{Farhi2014}.
Writing $\Cut(x)=\Cut_{C_n}(x)$, the objective becomes
\begin{equation}
    \Cut(x)
    =\sum_{j=0}^{n-1}\frac{1-x_jx_{j+1}}{2},
    \qquad x_n=x_0.
    \label{eq:cut}
\end{equation}
Maximising this expression is equivalent to minimising the
antiferromagnetic Ising energy
$\sum_j x_jx_{j+1}=n-2\Cut(x)$, which favours opposite spins at
neighbouring vertices. We use the cut-maximisation convention
throughout.

The optimal assignments follow directly from this preference for
alternation. For even $n$, the two perfectly alternating assignments
cut all $n$ edges. For odd $n$, alternation cannot close consistently
around the ring, so at least one edge must remain uncut. Alternating
along the first $n-1$ edges leaves only the closing edge uncut and
attains the maximum cut size $n-1$. We refer to an uncut edge as a
\emph{defect}, since it interrupts the alternating pattern.
With access to the entire cycle, a centralised algorithm can
construct either type of optimal assignment in linear time by
choosing a starting vertex and alternating spins as it traverses
the ring.

To compare the classical and quantum algorithms considered here,
we evaluate their random output assignments $X$ through the
\emph{expected cut fraction},
\begin{equation}
    \frac{\E[\Cut(X)]}{n}
    =\frac{1}{n}\sum_{j=0}^{n-1}
      \Prob(X_j\ne X_{j+1}).
    \label{eq:cut-fraction}
\end{equation}
This is the average probability that an edge is cut, with the
expectation taken over the algorithm's random choices and, for a
quantum algorithm, its measurement outcomes.

Our question is how closely the optimal cut fraction can be
approached when each vertex must choose its spin using only
information from a bounded neighbourhood. Although a global
traversal readily produces an optimal assignment, a local
algorithm must coordinate its alternating choices using these
restricted views of the ring. The following subsection introduces
local algorithms and specifies the information available to each
vertex.

\subsection{Local Algorithms on the Ring of Disagrees}
\label{sec:local-ring}

A local algorithm builds a solution from decisions based on nearby information. On the ring, we can picture a processor at each vertex, exchanging messages with its
neighbours before choosing a spin. In the \emph{LOCAL}
model of distributed computing, these exchanges take place
in synchronous rounds~\cite{Linial1992,Suomela2013}.
Information travels at most one edge per round, so each additional round extends the region that can influence
a vertex's decision. Tracing these possible influences
backwards through the computation gives the vertex's
\emph{backward light cone}.

Message sizes and local computation are unrestricted in this model: what matters is how far information can travel
before an output is chosen. If the number of rounds is
bounded independently of the cycle length, the algorithm
is called \emph{constant-time}. Even on a cycle, where an
optimal cut is easy to find with global access, this leaves
a question about coordination: how closely can vertices
with limited views approach the optimum, and how much
do they gain from a larger communication radius?

To make this question precise, fix a radius $p\ge1$ and
consider a cycle with $n\ge2p+2$ vertices.\footnote{For $n\le2p+1$, a
radius-$p$ neighbourhood contains the whole cycle, so the radius is no
restriction: if the rule may depend on $n$, the vertices can elect the one
with the largest seed as leader and alternate around the ring, which is
optimal. The condition $n\ge2p+2$ is the regime in which locality genuinely
limits what a vertex can see.} Each vertex $j$
starts with a seed $\sigma_j$, sampled independently
and uniformly from $[-1,1]$. These seeds supply all of the
algorithm's randomness; allowing a continuous seed is a
convenient way to include arbitrarily many random
bits. After $p$ rounds, vertex $j$ can collect the $2p+1$
seeds in its neighbourhood. We let every vertex use the
same measurable function
$f_p:[-1,1]^{2p+1}\to\{-1,+1\}$ to choose its spin:
\begin{equation}
    X_j=f_p(\sigma_{j-p},\ldots,\sigma_{j+p}),
    \label{eq:block}
\end{equation}
where indices are understood modulo $n$. Such a construction
is called a radius-$p$ \emph{block factor} of independent,
identically distributed randomness.

Here the subscripts help us describe the local windows,
but they are not information available to the algorithm.
The vertices are \emph{anonymous}: they receive no unique
identifiers, distinguished starting vertex, or prescribed
bipartition. For each fixed $p$, the rule is also independent
of the cycle length. Applying the same rule everywhere
means that shifting the seeds around the ring simply
shifts the resulting spins. This property is known as
\emph{translation equivariance}.

Ordering the seeds in each window distinguishes the two
directions around the ring, so the general model assumes
a common orientation. For some rules, however, reversing
the window does not change the output. These
\emph{reflection-invariant} rules can be implemented
without a common orientation.

The overlap between windows allows neighbouring vertices
to coordinate their choices, even though their initial
seeds are independent. At radius one, each vertex sees
three seeds, and adjacent vertices share two of them.
Whether their joining edge is cut therefore depends on
four seeds. For radius $p$, the corresponding union contains
$2p+2$ seeds, which explains our assumption $n\ge2p+2$:
it ensures that these seeds belong to distinct vertices.
Their joint distribution is consequently the same for
every edge and every cycle length in this range.

We can therefore analyse the expected cut fraction by
looking at a single edge. Writing
\begin{equation}
    \alpha_p(f_p):=\Prob(X_0\ne X_1),
    \label{eq:alpha}
\end{equation}
and summing the identical cut probabilities over all
$n$ edges gives
\begin{equation}
    \frac{\E[\Cut(X)]}{n}=\alpha_p(f_p).
    \label{eq:cycle}
\end{equation}
For a fixed rule, this quantity is independent of $n$
whenever $n\ge2p+2$.

Finding the best local rule is nontrivial even at radius
one. In their study of approximate two-colouring of cycles,
Flin \emph{et al.}~\cite{Flin2026} constructed a one-round
algorithm on oriented cycles with an expected cut fraction
exceeding $0.75882$. This provides a radius-one precedent
for the questions we pursue across all radii, with
particular attention to the role of symmetry. To compare
these classical rules with a quantum approach, we next
introduce QAOA.

\subsection{QAOA on the Ring of Disagrees}
\label{sec:qaoa}

The quantum approximate optimisation algorithm (QAOA)
was introduced by Farhi, Goldstone, and Gutmann as a
variational approach to combinatorial optimisation~\cite{Farhi2014}.
An optimisation problem is encoded in a diagonal Hamiltonian
whose ground states represent optimal assignments, and a
parameterised circuit is used to seek states with low
expected energy. For MaxCut, we retain the equivalent
maximisation convention used in the preceding subsections.

QAOA constructs its variational states by alternating
between cost and mixer evolutions. The cost evolution
encodes objective values in relative phases, while the
mixer couples different assignments, allowing interference
to favour better solutions. On the ring, we associate
a qubit with each vertex and take
\begin{equation}
    H_C=\frac12\sum_{j=0}^{n-1}(I-Z_jZ_{j+1}),
    \qquad
    H_M=\sum_{j=0}^{n-1}X_j.
    \label{eq:hamiltonians}
\end{equation}
Here $X_j$ and $Z_j$ denote Pauli operators; in classical
expressions, $X_j$ continues to denote an output spin.
The expectation $\langle H_C\rangle$ is the expected
cut size, so maximising it is equivalent to seeking
the ground-state energy of $-H_C$.

Starting from $|+\rangle^{\otimes n}$, level-$p$ QAOA
applies $p$ cost--mixer alternations to prepare
\begin{equation}
    |\bm\gamma,\bm\beta\rangle=e^{-i\beta_pH_M}e^{-i\gamma_pH_C}\cdots e^{-i\beta_1H_M}e^{-i\gamma_1H_C}|+\rangle^{\otimes n}.
    \label{eq:qaoa}
\end{equation}
The $2p$ real angles $\gamma_t$ and $\beta_t$ control
the two evolutions at each level and are chosen to
maximise $\langle H_C\rangle$.

The level $p$ also determines the spatial range relevant
to our comparison with classical local algorithms.
With the angles fixed, the mixer acts separately on
each qubit and does not enlarge a backward light cone.
Each cost step consists of commuting interactions between
neighbours and can enlarge the cone by at most one vertex
on either side. After $p$ levels, a single output therefore
has a light cone contained in its radius-$p$ neighbourhood,
while the cut observable on an edge involves at most
$2p+2$ qubits~\cite{Farhi2014,Bravyi2020}.
Together with the product initial state, this makes
fixed-level QAOA a \emph{quantum local algorithm}, with
the same spatial radius as the classical rules
in Eq.~\eqref{eq:block}.

The ring is particularly useful for this comparison
because the best expected cut fraction attainable by
standard QAOA is known exactly. For $n\ge2p+2$,
\begin{equation}
    \alpha_p^{\mathrm{QAOA}}
    :=\max_{\bm\gamma,\bm\beta}\frac{\langle H_C\rangle}{n}
    =\frac{2p+1}{2p+2}.
    \label{eq:qaoa-optimum}
\end{equation}
This value was conjectured in the original QAOA
proposal~\cite{Farhi2014} and established for all levels
by Marwaha~\cite{Marwaha2026}, with an independent proof
for even cycles by Kol \emph{et al.}~\cite{Kol2026}.
Both proofs use the ring's free-fermion representation
and quantum signal processing to reformulate the
optimisation in terms of polynomials. Marwaha
characterises the Laurent polynomials realisable by
QAOA and constructs a pair that attains the bound.
Kol \emph{et al.} exploit a symmetry of the reduced
dynamics to construct a polynomial whose zeros enforce
optimality, then recover suitable QAOA angles through
polynomial factorisation. Their proof is also formally
verified in Lean~4.

We compare the classical rules against this fully
optimised value at the same radius, so the benchmark
does not depend on a particular parameter optimisation
procedure. The next subsection examines the role
of symmetry in this comparison.

\subsection{Symmetries of Local Rules}
\label{sec:symmetry-definition}

The two spin values have no preferred role in MaxCut.
Negating every spin simply exchanges the two sides of
the cut and leaves its size unchanged. In our classical
model, a natural way to respect this symmetry is to pair
each seed configuration with its negative and require
the corresponding outputs to be opposite. We call a
local rule \emph{spin-flip odd} when
\begin{equation}
    f_p(-u)=-f_p(u)
    \quad\text{for almost every }u.
    \label{eq:oddness}
\end{equation}
Here $-u$ negates every coordinate of the input window,
and the condition is understood under the product
uniform seed distribution. The almost-everywhere
qualification allows arbitrary choices on events of
probability zero, such as ties. For example, taking the sign of a linear combination of
the seeds with at least one nonzero coefficient gives
a spin-flip-odd rule.

Since the seed distribution is unchanged by negation,
an odd rule produces every spin configuration with the
same probability as its global spin flip. The same
distributional symmetry appears in QAOA. The global
Pauli flip $P=\prod_j X_j$ commutes with both Hamiltonians
in Eq.~\eqref{eq:hamiltonians}, and the initial state
$|+\rangle^{\otimes n}$ is a $+1$ eigenstate of $P$.
The QAOA state therefore retains this symmetry throughout
the circuit, as does its output distribution.

Our comparison concerns the optimal expected cut
fractions of the two models. Equality of these
values does not imply that QAOA's output distribution
can be generated by an odd classical local rule.

Relaxing oddness does not require additional information
or communication. Each vertex still applies a common
rule to independent seeds within its radius-$p$
neighbourhood. The improvement comes from how the
rule uses the information already available.

To quantify what this additional freedom offers,
we write $\aodd$ for the supremum of the expected
cut fraction among spin-flip-odd radius-$p$ rules,
and $\aunr$ for the corresponding supremum over all
radius-$p$ rules in our model. Both use the same
anonymous model with independent seeds and the same
communication radius. The next section shows that
the odd optimum matches the QAOA benchmark. We then
construct rules that exceed this value by relaxing
Eq.~\eqref{eq:oddness}.
\section{Classical Local Algorithms That Match QAOA}
\label{sec:symmetric}

The spin-flip condition leaves considerable freedom in how a vertex
uses its local information. To understand what is gained by relaxing
it, we first determine the best performance available within the odd
class. On the ring, this optimum coincides exactly with the QAOA
benchmark. We begin with the following universal bound and then give
two constructions that attain it.

\begin{theorem}
\label{thm:symmetric}
Let $p\ge1$ and $n\ge2p+2$ be integers, and let $f_p$
be a spin-flip-odd radius-$p$ rule in the model of
Section~\ref{sec:local-ring}. Its expected cut fraction
on $C_n$ satisfies
\begin{equation}
 \alpha_p(f_p)\le\frac{2p+1}{2p+2}.
 \label{eq:odd-bound}
\end{equation}
\end{theorem}

The proof is given in Appendix~\ref{app:odd-bound}.
It also establishes the bound for any symmetric real seed
distribution with no atom at zero, provided the rule is
odd with probability one under the corresponding product
distribution. The bound equals $\aqaoa$. We next give two
explicit rules that attain it.

\subsection{A Linear Rule with Cosine Weights}
\label{sec:linear-rule}

A simple way to favour alternation is to take the sign of a weighted
sum whose coefficients alternate in sign. As the window moves from
one vertex to the next, each shared seed shifts by one position.
A seed that contributes positively to one sum therefore contributes
negatively to the other. We choose a cosine profile for the
magnitudes of the weights, giving the rule $f_p^{\mathrm{lin}}$
with output
\begin{equation}
 X_j^{\mathrm{lin}}=\sgn\!\left[
 \sum_{r=-p}^{p}(-1)^r
 \cos\!\left(\frac{r\pi}{2p+2}\right)\sigma_{j+r}\right].
 \label{eq:linear}
\end{equation}
The central seed has weight one, and the weights decrease in
magnitude towards either end of the window. Seeds at equal
distances to the left and right receive the same weight, so the
rule is reflection invariant. It is also spin-flip odd, since
negating all the seeds negates their weighted sum and hence
reverses the output except on a tie, which has probability zero.

\begin{proposition}
\label{prop:linear}
For independent uniform seeds on $[-1,1]$, the rule
\eqref{eq:linear} has expected cut fraction
\begin{equation}
 \alpha_p(f_p^{\mathrm{lin}})
 =\frac{2p+1}{2p+2}=\aqaoa
 \label{eq:linear-value}
\end{equation}
for every $p\ge1$ and every cycle with $n\ge2p+2$.
\end{proposition}

The proof in Appendix~\ref{app:linear} follows the weighted sum
along the same auxiliary sequence used to prove the upper bound
in Theorem~\ref{thm:symmetric}. With probability one, the sum
changes sign at $2p+1$ of the $2p+2$ steps, leaving exactly one
auxiliary edge uncut. Since the radius $p$ fixes every coefficient,
the rule attains the bound without any parameter optimisation.

The cosine weights in Eq.~\eqref{eq:linear} also tell us how to
choose the parameters in Hastings's local updates for
MaxCut~\cite{Hastings2019}. Each vertex starts with its own seed
and, in each linear round, subtracts a multiple of the sum of the
two scores it receives from its neighbours. It takes the sign only
after $p$ rounds. Appendix~\ref{app:hastings} shows that, for
$n\ge2p+2$, the supremum of the expected cut fraction over these
finite-parameter schedules is $\aqaoa$. At odd depth, explicit
parameters reproduce the cosine scores up to a common nonzero
factor, so the two rules cut the same edges. At even depth, the
expected cut fraction approaches $\aqaoa$ as one parameter grows
with the others fixed. If that round uses only the negative
neighbour sum, the resulting $p$ rounds reproduce the cosine cut
exactly.

\subsection{A Nonlinear Rule Based on a Local Reference}
\label{sec:nonlinear-rule}

One can also attain the bound by selecting a single seed as a
reference for alternation. Each vertex chooses the seed of largest
magnitude in its window. Neighbouring windows share $2p$ of their
$2p+1$ seeds, so both vertices choose the same reference whenever
the largest magnitude across the two windows lies in their overlap.
As the window moves one vertex to the right, that seed shifts one
position to the left within the window. Its position is therefore
even in one window and odd in the other. Keeping the seed's sign
at even positions and reversing it at odd ones then gives the two
vertices opposite spins.

Number the positions from $0$ on the left to $2p$ on the right.
When the largest magnitude is unique, the rule is
\begin{equation}
 \begin{aligned}
 f_p^\star(u_0,\ldots,u_{2p})
 &=(-1)^\kappa\sgn(u_\kappa),\\
 \kappa&=\mathop{\rm arg\,max}_{0\le r\le2p}|u_r|.
 \end{aligned}
 \label{eq:anchor}
\end{equation}
The nonlinear step is the choice of $\kappa$, which depends on the
seed magnitudes. Reversing a window moves the selected seed from
$\kappa$ to $2p-\kappa$, a position of the same parity. On a tie
for largest magnitude, we assign spin $+1$ in either orientation.
Thus the rule is reflection invariant on every input. Negating all
the seeds leaves a unique maximiser at the same position and
reverses its sign. Since ties have probability zero, the rule is
also spin-flip odd under the uniform seed law.

\begin{proposition}
\label{prop:anchor}
For independent uniform seeds on $[-1,1]$, the rule
\eqref{eq:anchor} has expected cut fraction
\begin{equation}
 \alpha_p(f_p^\star)=\frac{2p+1}{2p+2}=\aqaoa
 \label{eq:anchor-value}
\end{equation}
for every $p\ge1$ and every cycle with $n\ge2p+2$.
\end{proposition}

An edge can remain uncut only when the largest magnitude lies at
one of the two positions outside the overlap. The vertices then
choose different seeds, and their spins agree with probability
$1/2$. Appendix~\ref{app:anchor} obtains Eq.~\eqref{eq:anchor-value}
by averaging over the position of the largest magnitude.

Both the cosine-weighted rule and the largest-magnitude rule
attain the upper bound in Theorem~\ref{thm:symmetric}, so
$\aodd=\aqaoa$. The next section asks how much a local rule can
gain at the same radius by relaxing spin-flip oddness. We give
an upper bound for all radius-$p$ rules, quantify how often a
rule must violate oddness to achieve a given gain, and construct
explicit rules that beat QAOA.

\section{Classical Local Algorithms That Beat QAOA}
\label{sec:breaking}

The best spin-flip odd rules match level-$p$ QAOA on the ring.
We now show that dropping oddness allows a classical rule to
cut more edges in expectation at every radius. As in
Section~\ref{sec:local-ring}, the seeds are independent and
uniform on $[-1,1]$, and every vertex applies the same measurable
rule $f_p$ to its ordered window of $2p+1$ seeds. Before
constructing rules that beat QAOA, we ask how large a gain is
possible using only the information in such a window.

\begin{theorem}
\label{thm:upper}
For $p\ge1$ and $n\ge2p+2$, the expected cut fraction of every
radius-$p$ local rule $f_p$ on $C_n$ satisfies
\begin{equation}
 \alpha_p(f_p)\le \aub:=\frac{2p+2}{2p+3}.
 \label{eq:upper}
\end{equation}
\end{theorem}

\begin{figure}[t]
  \centering
  \resizebox{\columnwidth}{!}{%
\begingroup\sffamily%
\definecolor{riInk}{HTML}{202524}%
\definecolor{riHappy}{HTML}{B8DDA2}%
\definecolor{riSad}{HTML}{EFA092}%
\definecolor{riBlue}{HTML}{3C75A7}%
\definecolor{riPaleBlue}{HTML}{E0EFF9}%
\definecolor{riPlum}{HTML}{79659B}%
\definecolor{riPalePlum}{HTML}{EFEBF5}%
\definecolor{riCut}{HTML}{198378}%
\definecolor{riDefect}{HTML}{BD5637}%
\definecolor{riMuted}{HTML}{626A70}%
\definecolor{riBorder}{HTML}{B7BFBB}%
\definecolor{riSeed}{HTML}{F6F7F5}%
\definecolor{riGold}{HTML}{F2DFA7}%
\definecolor{riSilver}{HTML}{DEE5EA}%
\definecolor{riBronze}{HTML}{E8C8AF}%
\newcommand{\riFace}[1]{%
  \ifnum#1=1\relax\def\riFill{riHappy}%
  \else\def\riFill{riSad}\fi
  \path[fill=\riFill,draw=riInk,line width=0.8pt]
    (0,0) circle[radius=0.248];
  \fill[riInk] (-0.076,0.060) circle[radius=0.017];
  \fill[riInk] ( 0.076,0.060) circle[radius=0.017];
  \ifnum#1=1\relax
    \draw[riInk,line width=0.65pt,line cap=round]
      (-0.137,-0.037) .. controls (-0.083,-0.148) and
      (0.083,-0.148) .. (0.137,-0.037);
  \else
    \draw[riInk,line width=0.65pt,line cap=round]
      (-0.137,-0.125) .. controls (-0.075,0.008) and
      (0.075,0.008) .. (0.137,-0.125);
  \fi
}%

\begin{tikzpicture}[x=1cm,y=1cm,text=riInk,font=\sffamily\mdseries,
  seed/.style={draw=riBorder,fill=riSeed,line width=.6pt,
    rounded corners=2pt,minimum width=8.0mm,minimum height=6.0mm,
    inner sep=0pt,font=\fontsize{9}{11}\selectfont}]
  \path (-.016,0) -- (8.266,0);
  \node[anchor=west,inner sep=0pt,font=\fontsize{9}{11}\selectfont]
    at (0,.98) {(a)};
  \node[anchor=west,inner sep=0pt,font=\fontsize{9}{11}\selectfont]
    at (0,-1.22) {(b)};

  \begin{scope}[shift={(.268125,.10)},scale=.935,transform shape]
  \draw[riBlue,line width=.9pt,rounded corners=2pt]
    (0,.45)--(0,.66)--(6.80,.66)--(6.80,.45);
  \node[inner sep=0pt,text=riBlue,font=\fontsize{9}{11}\selectfont]
    at (3.40,.94) {$N_2(v)$};

  \draw[riPlum,line width=.9pt,rounded corners=2pt]
    (1.45,-.45)--(1.45,-.66)--(8.25,-.66)--(8.25,-.45);
  \node[inner sep=0pt,text=riPlum,font=\fontsize{9}{11}\selectfont]
    at (4.85,-.94) {$N_2(w)$};
  \foreach \i in {0,...,5}{
    \pgfmathtruncatemacro{\j}{\i-2}
    \node[seed] at ({.50+1.45*\i},0) {$\sigma_{\j}$};
  }
  \end{scope}

  \begin{scope}[shift={(4.125,-3.92)},scale=1.725]
    \draw[riBlue!16,line width=4pt,line cap=round]
      (192.857143:1.40) arc[start angle=192.857143,end angle=-12.857143,radius=1.40];
    \draw[riBlue,line width=.8pt]
      (192.857143:1.40) arc[start angle=192.857143,end angle=-12.857143,radius=1.40];
    \draw[riPlum!16,line width=4pt,line cap=round]
      (141.428571:1.60) arc[start angle=141.428571,end angle=-64.285714,radius=1.60];
    \draw[riPlum,line width=.8pt]
      (141.428571:1.60) arc[start angle=141.428571,end angle=-64.285714,radius=1.60];
    \foreach \a in {192.857143,-12.857143}{
      \draw[riBlue,line width=.8pt] (\a:1.345)--(\a:1.455);
    }
    \foreach \a in {141.428571,-64.285714}{
      \draw[riPlum,line width=.8pt] (\a:1.545)--(\a:1.655);
    }
    \foreach \i in {0,...,6}{
      \coordinate (oc\i) at ({90-360*\i/7}:1.00);
    }
    \foreach \i in {0,...,5}{
      \pgfmathtruncatemacro{\next}{\i+1}
      \draw[riCut,line width=1.25pt] (oc\i)--(oc\next);
    }
    \draw[riDefect,line width=1.35pt,dash pattern=on 2.3pt off 1.8pt]
      (oc6)--(oc0);
    \path[fill=riPaleBlue,draw=riBlue,line width=.85pt]
      (oc0) circle[radius=.305];
    \path[fill=riPalePlum,draw=riPlum,line width=.85pt]
      (oc1) circle[radius=.305];
    \foreach \i in {0,...,6}{
      \pgfmathtruncatemacro{\bit}{1-mod(\i,2)}
      \begin{scope}[shift={(oc\i)}]\riFace{\bit}\end{scope}
    }
    \node[text=riBlue,inner sep=0pt,font=\fontsize{9}{11}\selectfont]
      at (90:.52) {$v$};
    \node[text=riPlum,inner sep=0pt,font=\fontsize{9}{11}\selectfont]
      at (38.571429:.47) {$w$};
    \node[anchor=center,inner sep=0pt,font=\fontsize{11}{13}\selectfont]
      at (0,0) {$C_7$};
  \end{scope}
\end{tikzpicture}%
\endgroup%
%
  }
  \caption{\textbf{Why a Seven-Cycle Bounds Every Radius-Two Rule.}
(a) On $C_n$ with $n\ge6$, the adjacent vertices $v$ and $w$
carry seeds $\sigma_0$ and $\sigma_1$, respectively. Of the six
seeds shown, $v$ reads the first five (blue bracket) and $w$
reads the last five (purple bracket).
(b) The arcs mark the same two windows on $C_7$, the shortest
odd cycle on which all six seed positions are distinct. On
either cycle, the rule $f_2$ reads the first five and the last
five entries of a block of six independent uniform seeds.
Thus each edge of $C_7$ has the same cut probability
$\alpha_2(f_2)$ as an edge of $C_n$. The smiles and frowns
show one spin assignment with a single uncut edge (dashed red).
Since spins cannot alternate around all seven edges, every
assignment cuts at most six. The expected number of cut edges
on $C_7$ therefore satisfies $7\alpha_2(f_2)\le6$, giving
$\alpha_2(f_2)\le6/7$ on the original cycle $C_n$.}
  \label{fig:odd-cycle-obstruction}
\end{figure}
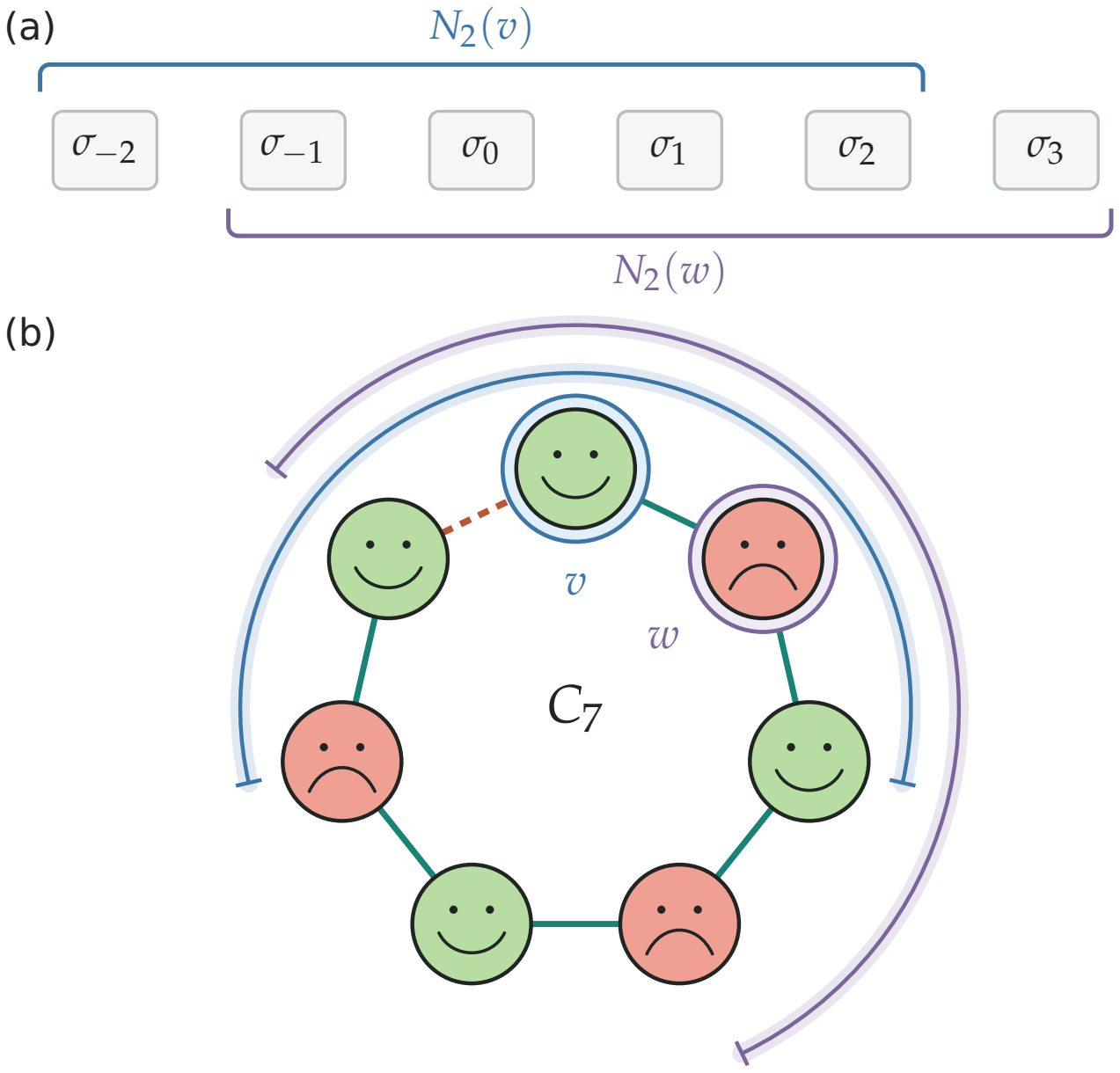

The fraction in Eq.~\eqref{eq:upper} is the largest fraction of
edges that any spin assignment can cut on the odd cycle
$C_{2p+3}$. To see why this also bounds the expected cut fraction
on $C_n$, consider what determines whether a single edge is cut.
Its endpoints read the first $2p+1$ and the last $2p+1$ entries
of a block of $2p+2$ consecutive seeds.
Figure~\ref{fig:odd-cycle-obstruction} illustrates this at $p=2$.
The two windows in panel~(a) use six independent seeds, and
panel~(b) shows that the same pair of windows fits on $C_7$.

At general radius $p$, the shortest odd cycle on which all
$2p+2$ seed positions are distinct is $C_{2p+3}$. The ordered
block of seeds has the same distribution there as on $C_n$.
Applying $f_p$ at the two endpoints therefore gives the same
edge-cut probability $\alpha_p(f_p)$ on both cycles. The
expected number of cut edges on $C_{2p+3}$ is consequently
$(2p+3)\alpha_p(f_p)$. Going around an odd cycle forces at
least one pair of adjacent spins to agree, so this count is
at most $2p+2$. Dividing by $2p+3$ gives
Eq.~\eqref{eq:upper}. Appendix~\ref{app:unrestricted-bound}
gives the full proof of Theorem~\ref{thm:upper}.

The assignment in Fig.~\ref{fig:odd-cycle-obstruction}(b) cuts
six of the seven edges. Could a radius-$p$ rule on $C_{2p+3}$
likewise leave just one edge uncut with probability arbitrarily
close to one? To answer this, consider three consecutive
vertices on the auxiliary cycle. Their windows together contain
$2p+3$ distinct independent seeds. A result of Alon and
Feldheim~\cite{AlonFeldheim2014} implies that all three output
spins agree with probability at least $c_p>0$, where the same
$c_p$ works for every rule at radius $p$.

When those three spins agree, the two edges between them are
uncut. The number of uncut edges on an odd cycle is odd, so
there must be at least a third uncut edge elsewhere on the
cycle. Thus every rule leaves at least one edge uncut on every
draw and at least three with probability at least $c_p$. This
gives a strict bound even after taking the supremum over rules.

\begin{corollary}
\label{cor:strict-odd-cycle}
For every fixed $p\ge1$, the unrestricted optimum $\aunr$ in
the model of Theorem~\ref{thm:upper} satisfies
\[
 \aunr<\aub=\frac{2p+2}{2p+3}.
\]
\end{corollary}

Appendix~\ref{app:strict-odd-cycle} proves Corollary~\ref{cor:strict-odd-cycle} by bounding how often a local rule leaves at least three edges uncut on the
auxiliary cycle. To express what it means for the gain over QAOA, recall that the odd
optimum is $\aodd=\aqaoa=(2p+1)/(2p+2)$. Subtracting this value gives
\begin{equation}
 \begin{aligned}[b]
 \aunr-\aqaoa
 &<\aub-\aqaoa\\
 &=\frac{1}{(2p+2)(2p+3)}.
 \end{aligned}
 \label{eq:allowed-gain}
\end{equation}
At radius one, for example, the odd-cycle argument places
$\alpha_1^{\mathrm{unr}}$ strictly below $4/5$.
Flin \emph{et al.}~\cite{Flin2026} give the sharper numerical
bound $\alpha_1^{\mathrm{unr}}\le0.76121$.

Equation~\eqref{eq:allowed-gain} bounds the gain using the
radius alone. For an individual rule, we can say more by asking how often it
violates oddness. Let $V$ be a window of $2p+1$ independent uniform
seeds on $[-1,1]$. Since the output is a sign, oddness fails
precisely when $V$ and $-V$ give the same output. Write
\begin{equation}
 \varepsilon_f:=\Prob\bigl(f_p(-V)=f_p(V)\bigr)
 \label{eq:oddness-failure}
\end{equation}
for the probability of this event. The following proposition
bounds the gain in terms of how often it occurs.

\begin{proposition}
\label{prop:approxodd}
Under the assumptions of Theorem~\ref{thm:upper},
\begin{equation}
 \alpha_p(f_p)\le
 \min\left\{\aub,\ \aqaoa+\frac{\varepsilon_f}{2p+2}\right\}.
 \label{eq:approxodd}
\end{equation}
\end{proposition}

Appendix~\ref{app:approxodd} proves
Proposition~\ref{prop:approxodd}. When $\varepsilon_f=0$,
it recovers the odd bound $\alpha_p(f_p)\le\aqaoa$. More
generally, a rule that improves on QAOA by $\delta>0$ must
violate oddness with probability at least $(2p+2)\delta$.
How the rule uses those windows matters. A constant rule,
for example, violates oddness on every window and always
gives neighbouring vertices the same spin. We next give a
four-symbol rule whose neighbouring outputs disagree often
enough to beat $3/4$ at radius one. After constructing rules
for larger radii, we compare their cut fractions with $\aub$
in Section~\ref{sec:near}.

\subsection{A Four-Symbol Rule at Radius One}
\label{sec:radius-one}

We begin with a simple example of how a radius-one rule can beat
the QAOA value of $3/4$. Suppose each vertex records which
quarter of $[-1,1]$ contains its seed. Label the intervals
$[-1,-1/2)$, $[-1/2,0)$, $[0,1/2)$, and $[1/2,1]$ by
$0,1,2,3$, respectively, and let $C_j$ be the label at vertex
$j$. Since the seeds are independent and uniform, the labels
are independent and each of the four values occurs with
probability $1/4$.

In one round, each vertex sends its label to its two neighbours.
Vertex $j$ then sees the ordered triple $(C_{j-1},C_j,C_{j+1})$.
To choose its spin, it uses the left neighbour's label to select
a matrix, its own label to select the row, and the right
neighbour's label to select the column. The entry gives the
output of the four-symbol rule $f_1^{\mathrm{four}}$,
\begin{equation}
 X_j=G_{C_{j-1}}(C_j,C_{j+1}).
 \label{eq:four-rule}
\end{equation}
Rows and columns are numbered from $0$ to $3$. In the four
matrices below, $+$ and $-$ denote spins $+1$ and $-1$.
\begin{equation}
 \begin{aligned}
 G_0&=\begin{pmatrix}
 -&+&+&-\\ -&-&-&-\\ -&-&-&-\\ -&+&+&-
 \end{pmatrix},&
 G_1&=\begin{pmatrix}
 +&+&+&+\\ -&+&+&-\\ -&-&+&-\\ -&+&+&+
 \end{pmatrix},\\[3pt]
 G_2&=\begin{pmatrix}
 +&+&+&+\\ -&+&+&+\\ -&-&+&-\\ +&+&+&+
 \end{pmatrix},&
 G_3&=\begin{pmatrix}
 +&+&+&+\\ -&-&-&-\\ -&-&-&-\\ -&+&+&-
 \end{pmatrix}.
 \end{aligned}
 \label{eq:four-tables}
\end{equation}

To decide whether an edge is cut, read the table once for each
endpoint. For example, suppose four consecutive vertices have
labels $(0,1,2,2)$. The vertex labelled $1$ sees $(0,1,2)$ and
reads $G_0(1,2)=-1$. Its right neighbour sees $(1,2,2)$ and
reads $G_1(2,2)=+1$. Their spins are opposite, so the edge
between them is cut.

\begin{proposition}
\label{prop:radius-one}
Let $n\ge4$ and give the vertices of $C_n$ independent uniform
seeds on $[-1,1]$. The four-symbol rule $f_1^{\mathrm{four}}$
of Eq.~\eqref{eq:four-rule} has expected cut fraction
\begin{equation}
 \alpha_1(f_1^{\mathrm{four}})
 =\frac{194}{256}=\frac{97}{128}=\frac34+\frac1{128}.
 \label{eq:radius-one-value}
\end{equation}
\end{proposition}

For $n\ge4$, the four labels around any edge come from distinct
vertices, so all $4^4=256$ ordered quadruples are equally likely.
Repeating the same check gives opposite middle spins in $194$
of these cases. Appendix~\ref{app:radius-one} gives the full count.

Our rule leaves an expected fraction $31/128=0.2421875$ of the
edges uncut. This agrees with the four-symbol optimum reported
by Flin \emph{et al.}~\cite{Flin2026}, who give the minimum
uncut fraction as approximately $0.2422$. With continuous seeds,
they obtain an expected cut fraction above $0.75882$.

The tables also show where spin-flip oddness fails. Negating
the seeds sends each label $c$ to $3-c$ almost surely, so it
exchanges the triples $(0,0,0)$ and $(3,3,3)$. Each occurs with
probability $1/64$, and both give spin $-1$. Every vertex uses
the same lookup, so the rule is translation equivariant. It uses
the common orientation of the ring to distinguish left from right.
We next show that a reflection-invariant rule can also beat
level-$p$ QAOA for every $p\ge2$.

\subsection{The Top-Three Rule for Larger Radii}
\label{sec:top-three}

For $p\ge2$, we return to the idea of choosing a seed as a local
reference for alternation. In Section~\ref{sec:nonlinear-rule},
each vertex chose the seed of largest magnitude and used its sign
to fix an alternating pattern. Here we rank the seeds by value,
from largest to smallest, and set the spin from the position of
the chosen seed alone. The largest seed is our first choice. We
turn to the second or third only when the largest lies at an
endpoint of the window.

\begin{figure}[t]
  \centering
  \resizebox{\columnwidth}{!}{%
    \input{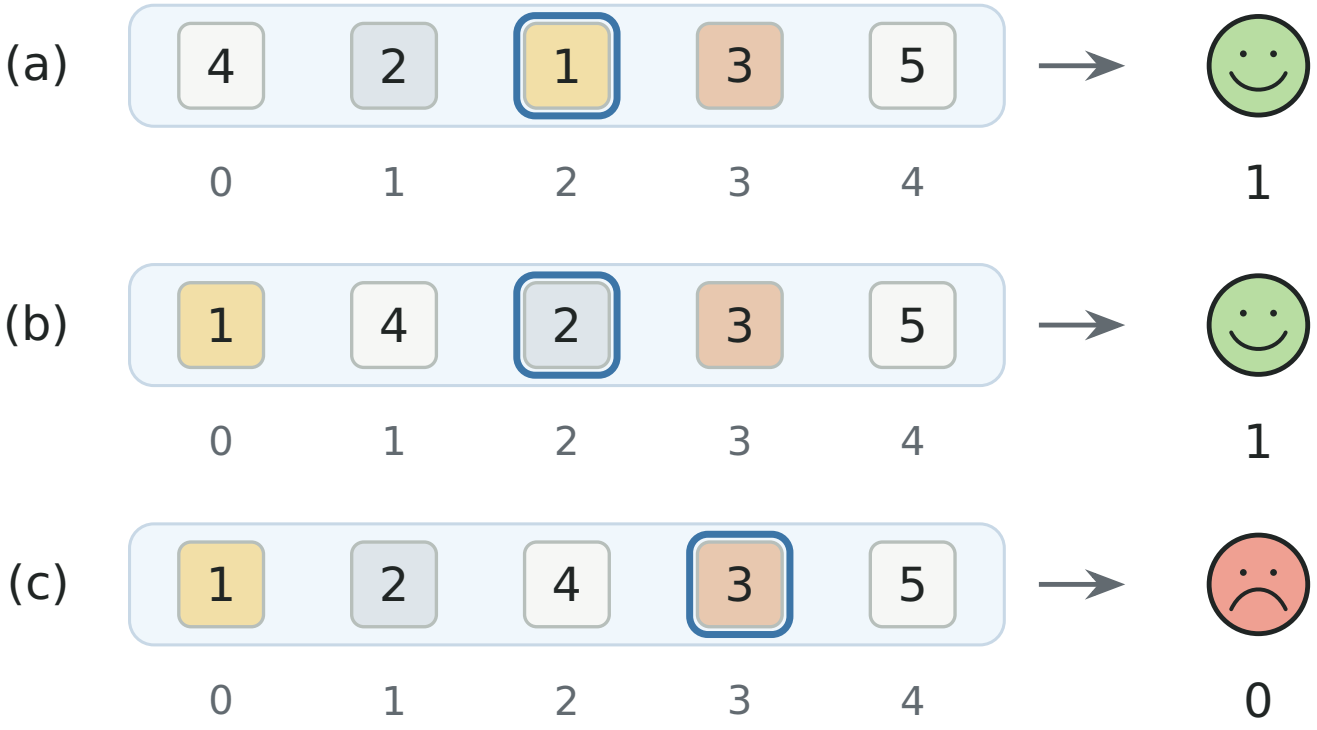}%
  }
  \caption{\textbf{How the Top-Three Rule Chooses a Reference.}
  Each row applies Eq.~\eqref{eq:top3} to a different radius-two
  window. The numbers on the tiles give the seed ranks ($1$ is
  largest), and the numbers below give positions $0$ through $4$.
  The blue outline marks the chosen seed. In (a) the rule
  selects the interior maximum. In (b) the maximum is at the
  left endpoint and the rule selects the second-largest seed.
  Both selected seeds occupy position $2$,
  giving bit $1$ and spin $+1$ (green smile). In (c) the two
  largest seeds occupy positions $0$ and $1$, so the third-largest
  seed, at position $3$, gives bit $0$ and spin $-1$ (red frown).
  Reflecting (b) and (c) gives the right-endpoint cases.}
  \label{fig:top-three-selection}
\end{figure}

Put $m=2p+1$ and number the positions in a window by
$0,\ldots,m-1$ from left to right. Let $a,b,c$ be the positions
of the largest, second-largest, and third-largest seeds,
respectively. The bit assigned to position $r$ is
\begin{equation}
 e(r):=\1\{r\text{ is even}\}.
 \label{eq:position-parity}
\end{equation}
Selecting a seed at position $r$ gives spin $2e(r)-1$. If two
neighbouring vertices select the same seed, its position is one
smaller in the window on the right. It is therefore even in one
window and odd in the other, so the edge between them is cut.

Figure~\ref{fig:top-three-selection} illustrates the choice of
reference at $p=2$. When the largest seed is in the interior,
both neighbours can see it. The vertex takes this seed as its
reference and returns $e(a)$, as in panel~(a).

Now suppose the largest seed is at the left endpoint, $a=0$.
The window one step to the right loses the seed at position $0$,
and the seed at position $1$ becomes its new leftmost seed.
A seed at any of the remaining positions $r=2,\ldots,m-1$ moves
to the interior position $r-1$ in the neighbour's window. The
vertex chooses the largest of these seeds as its reference.

If $b\ge2$, this is the second-largest seed, and the vertex
returns $e(b)$, as in panel~(b). If $b=1$, the two largest
seeds occupy positions $0$ and $1$. The vertex then chooses
the third-largest seed and returns $e(c)$, as in panel~(c).
The neighbour may choose a different reference when it ranks
its own window, which includes one new seed.

At the right endpoint we make the reflected choice. At either
endpoint, $|a-b|=1$ means that the second-largest seed lies
immediately beside the largest. The three cases are therefore
\begin{equation}
 g_m^{(3)}(a,b,c)=
 \begin{cases}
 e(a),&1\le a\le m-2,\\
 e(b),&a\in\{0,m-1\}, |a-b|>1,\\
 e(c),&a\in\{0,m-1\}, |a-b|=1.
 \end{cases}
 \label{eq:top3}
\end{equation}
The vertex outputs $X_j=2g_m^{(3)}(a,b,c)-1$, and we write
$f_p^{(3)}$ for this seed-to-spin rule. For distinct seeds, the
reference can be found in one pass using $O(p)$ comparisons.
We assign spin $+1$ if a window contains repeated seed values,
an event of probability zero under the independent uniform law.

Every vertex applies the same rule to positions in its own
window, so the rule is translation equivariant. Reversing the
window sends $r$ to $m-1-r=2p-r$. This preserves parity and
the distance $|a-b|$, and exchanges the two endpoints. The rule
therefore selects the same ranked seed and gives the same spin
under reflection.

To see where spin-flip oddness fails, consider a window whose
largest seed is at position $1$ and whose smallest is at
position $3$. Negating the seeds makes the seed at position $3$
the new maximum. Both positions are interior and odd for every
$p\ge2$, so the output spin is $-1$ before and after negation.
Such windows occur with positive probability.

The top-three rule therefore lies outside the spin-flip odd class,
whose optimal expected cut fraction is $\aqaoa$. Does it cut more
edges on average than QAOA at the same radius? To answer this,
consider two neighbouring vertices applying the rule to their
overlapping windows. The probability that they choose opposite
spins is precisely the expected cut fraction on the cycle.
The following theorem gives this probability exactly.
\begin{theorem}
\label{thm:top-three}
Let $p\ge2$ and $n\ge2p+2$ be integers. On $C_n$,
apply the rule $f_p^{(3)}$ defined by
Eq.~\eqref{eq:top3} to independent uniform seeds
in $[-1,1]$. Its expected cut fraction is
\begin{equation}
 \alpha_p(f_p^{(3)})
 =1-\frac{2p^2-p+1}{(p+1)(2p-1)(2p+1)}.
 \label{eq:C}
\end{equation}
The rule is translation equivariant and reflection
invariant, and it exceeds the optimal level-$p$ QAOA
value by
\begin{equation}
 \alpha_p(f_p^{(3)})-\aqaoa
 =\frac{2p-3}{2(p+1)(4p^2-1)}>0.
 \label{eq:top-three-gain}
\end{equation}
\end{theorem}

Appendix~\ref{app:hierarchy} proves the theorem. At radius two
the rule cuts an expected fraction $38/45$ of the edges, a gain
of $1/90$ over the QAOA value $5/6$. Together with the four-symbol
rule of Section~\ref{sec:radius-one}, this gives an explicit
classical improvement over QAOA at every radius $p\ge1$.
The next subsection isolates the contribution of the third seed
by comparing this construction with a rule that uses only the
two largest seeds.

\subsection{Why the Third-Largest Seed Improves the Cut}
\label{sec:repair}

Theorem~\ref{thm:top-three} shows that the top-three rule beats
QAOA for every $p\ge2$. How much of this gain over QAOA comes from
consulting the third-largest seed? The rule consults it only
when the largest seed is at an endpoint of the window and the
second-largest lies one position inward. We obtain the top-two
rule by changing just this case in Eq.~\eqref{eq:top3}. Here
we use the largest seed itself as the reference. Its position
is either $0$ or $2p$, both even, so the vertex returns bit $1$.

Write $a$ and $b$ for the positions of the largest and
second-largest seeds in a window of length $m=2p+1$.
The top-two rule returns the bit
\begin{equation}
 g_m^{(2)}(a,b)=
 \begin{cases}
 e(a), & 1\le a\le m-2,\\
 e(b), & a\in\{0,m-1\}, |a-b|>1,\\
 1,    & a\in\{0,m-1\}, |a-b|=1.
 \end{cases}
 \label{eq:top2}
\end{equation}
The output spin is $2g_m^{(2)}(a,b)-1$, and we denote the
resulting rule by $f_p^{(2)}$. As before, a tied window gives
spin $+1$.

Panel~(c) of Fig.~\ref{fig:top-three-selection} illustrates
the difference. The top-two rule returns bit $1$. The top-three
rule sees the third-largest seed at position $3$ and returns
$e(3)=0$. Whether this change improves the cut depends on the
spins at the two neighbouring vertices. We therefore apply both
rules to the same seed assignment and examine the edges incident
to each vertex whose spin changes. The following proposition
shows that the top-three rule cuts at least as many edges on
every assignment of distinct seeds. It also gives the expected
cut fraction of the top-two rule and the exact gain from
consulting the third-largest seed.
\begin{proposition}
\label{prop:top-two-comparison}
Let $p\ge2$ and $n\ge2p+2$ be integers. On $C_n$ with
independent uniform seeds on $[-1,1]$, the top-two rule has
expected cut fraction
\begin{equation}
 \alpha_p(f_p^{(2)})=1-\frac{p^2+1}{p(p+1)(2p+1)}.
 \label{eq:base}
\end{equation}
For every assignment of distinct seeds, the vertices where the
two rules give different outputs are nonadjacent, and the top-three
rule cuts at least as many edges as the top-two rule. Its gain in
expected cut fraction under the uniform seed law is
\begin{equation}
 \alpha_p(f_p^{(3)})-\alpha_p(f_p^{(2)})
 =\frac{p-1}{p(p+1)(4p^2-1)}.
 \label{eq:repair3}
\end{equation}
\end{proposition}

To compute the top-two cut fraction in Eq.~\eqref{eq:base},
consider the $m+1$ seeds seen by the endpoints of one edge.
The left endpoint reads the first $m$ seeds and the right
endpoint reads the last $m$. Each window therefore omits just
one seed. If it omits one of the two largest seeds in the block,
the third-largest takes its place. Knowing the positions of the
three largest seeds in the block is thus enough to determine
which two each endpoint sees and whether their outputs differ.
Appendix~\ref{app:base-count} counts these equally likely
placements. Subtracting the level-$p$ QAOA value
$\aqaoa=1-1/(2p+2)$ from Eq.~\eqref{eq:base} gives
\begin{equation}
 \alpha_p(f_p^{(2)})-\aqaoa
 =\frac{p-2}{2p(p+1)(2p+1)}.
 \label{eq:top-two-advantage}
\end{equation}
At $p=2$, the top-two rule matches QAOA, so the entire gain of the top-three
rule over QAOA at this radius comes from consulting the third-largest seed.
For $p\ge3$, the top-two rule already beats QAOA on its own.

Consider a vertex at which the two rules give different bits on
the same assignment of distinct seeds. Suppose first that the
largest seed is at the left endpoint. The two rules can differ
only if the second-largest seed is beside it, at position $1$.
The top-two rule then returns its default bit $1$, while the
top-three rule returns $e(c)$, where $c$ is the position of the
third-largest seed. Thus the left-endpoint cases in which the
central bits differ are precisely
\begin{equation}
 a=0,\qquad b=1,\qquad c\in\{3,5,\ldots,2p-1\}.
 \label{eq:three-change}
\end{equation}

What happens to the two edges incident to this vertex? Consider
the right neighbour first. Writing the central window as
$(u_0,\ldots,u_{m-1})$, the right neighbour reads
$(u_1,\ldots,u_{m-1},w)$, where $w$ is the entering seed.
The two largest seeds it retains are $u_1$ and $u_c$. Its two
largest seeds overall must therefore be among $u_1,u_c,w$, at
positions $0,c-1,m-1$, respectively.\footnote{Each vertex
numbers the positions in its own window starting from $0$.
If we continue counting from $u_0$, the entering seed $w$ is
at position $m$. The right neighbour starts counting at $u_1$,
so it sees $w$ at position $m-1$.}
All three positions are even because $c$ is odd in
Eq.~\eqref{eq:three-change} and $m-1=2p$. At $p=2$, for
example, they are $0,2,4$. The two largest seeds therefore
cannot be adjacent, so both rules select an even position and
give the right neighbour bit $1$. The right edge joins bits
$(1,1)$ under the top-two rule and $(0,1)$ under the top-three
rule. It is therefore uncut under the top-two rule and cut
under the top-three rule.

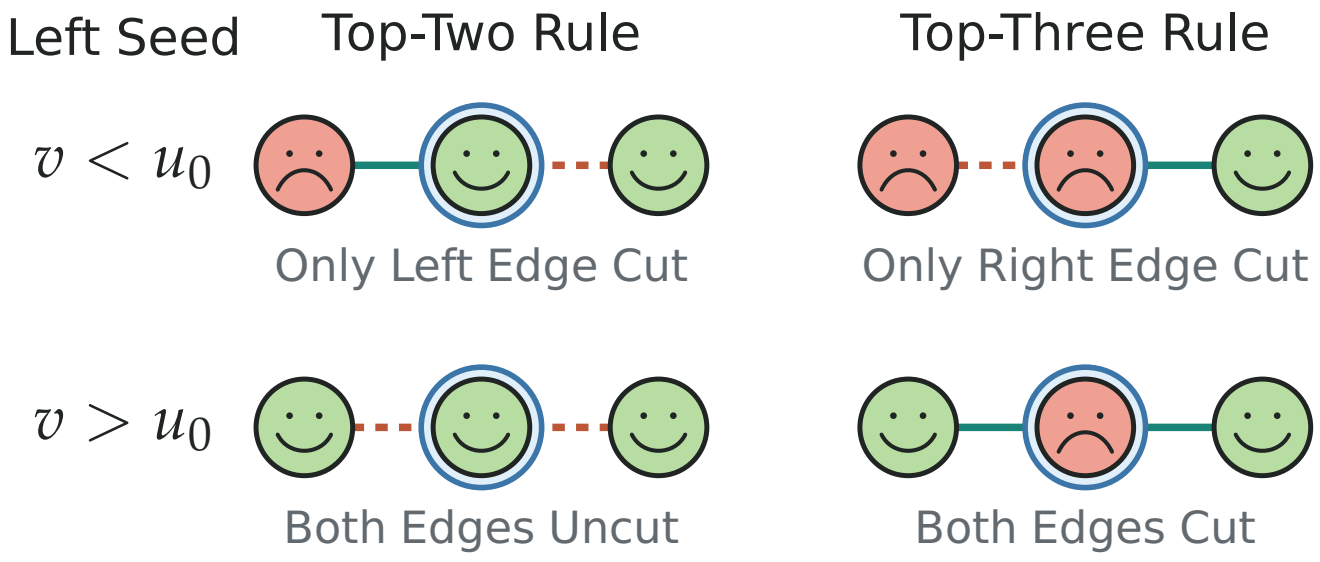
\begin{figure}[t]
  \centering
  \resizebox{\columnwidth}{!}{%
\begingroup%
\definecolor{repInk}{HTML}{202524}%
\definecolor{repGreen}{HTML}{B8DDA2}%
\definecolor{repRed}{HTML}{EFA092}%
\definecolor{repBlue}{HTML}{3C75A7}%
\definecolor{repPaleBlue}{HTML}{E0EFF9}%
\definecolor{repCut}{HTML}{198378}%
\definecolor{repDefect}{HTML}{BD5637}%
\definecolor{repMuted}{HTML}{626A70}%

\newcommand{\repFace}[1]{%
  \ifnum#1=1\relax\def\repFill{repGreen}%
  \else\def\repFill{repRed}\fi
  \path[fill=\repFill,draw=repInk,line width=0.8pt]
    (0,0) circle[radius=0.248];
  \fill[repInk] (-0.076,0.060) circle[radius=0.017];
  \fill[repInk] ( 0.076,0.060) circle[radius=0.017];
  \ifnum#1=1\relax
    \draw[repInk,line width=0.65pt,line cap=round]
      (-0.137,-0.037) .. controls (-0.083,-0.148) and
      (0.083,-0.148) .. (0.137,-0.037);
  \else
    \draw[repInk,line width=0.65pt,line cap=round]
      (-0.137,-0.125) .. controls (-0.075,0.008) and
      (0.075,0.008) .. (0.137,-0.125);
  \fi
}%

\newcommand{\repTriple}[5]{%
  \begin{scope}[shift={(#1,#2)}]
    \ifnum#3=#4\relax
      \draw[repDefect,line width=1.2pt,dash pattern=on 2pt off 1.8pt]
        (0,0)--(1,0);
    \else
      \draw[repCut,line width=1.2pt] (0,0)--(1,0);
    \fi
    \ifnum#4=#5\relax
      \draw[repDefect,line width=1.2pt,dash pattern=on 2pt off 1.8pt]
        (1,0)--(2,0);
    \else
      \draw[repCut,line width=1.2pt] (1,0)--(2,0);
    \fi
    \path[fill=repPaleBlue,draw=repBlue,line width=0.9pt]
      (1,0) circle[radius=0.34];
    \begin{scope}[scale=1.10]
      \repFace{#3}
    \end{scope}
    \begin{scope}[shift={(1,0)},scale=1.10]
      \repFace{#4}
    \end{scope}
    \begin{scope}[shift={(2,0)},scale=1.10]
      \repFace{#5}
    \end{scope}
  \end{scope}
}%

\begin{tikzpicture}[x=1cm,y=1cm,text=repInk,font=\sffamily,
  heading/.style={inner sep=0pt,font=\sffamily\mdseries\fontsize{9.4}{11}\selectfont},
  condition/.style={inner sep=0pt,font=\fontsize{10}{11}\selectfont},
  outcome/.style={inner sep=0pt,text=repMuted,font=\sffamily\fontsize{8.3}{10}\selectfont}]
  \node[heading] at (0.51,0.73) {Left Seed};
  \node[heading] at (2.53,0.73) {Top-Two Rule};
  \node[heading] at (5.94,0.73) {Top-Three Rule};

  \node[condition] at (0.51,0) {$v<u_0$};
  \repTriple{1.53}{0}{0}{1}{1}
  \repTriple{4.94}{0}{0}{0}{1}
  \node[outcome] at (2.53,-0.58) {Only Left Edge Cut};
  \node[outcome] at (5.94,-0.58) {Only Right Edge Cut};

  \node[condition] at (0.51,-1.48) {$v>u_0$};
  \repTriple{1.53}{-1.48}{1}{1}{1}
  \repTriple{4.94}{-1.48}{1}{0}{1}
  \node[outcome] at (2.53,-2.06) {Both Edges Uncut};
  \node[outcome] at (5.94,-2.06) {Both Edges Cut};
\end{tikzpicture}%
\endgroup%
%
  }
  \caption{\textbf{When does the third-largest seed improve the cut?}
    Each row compares the two rules on the same seed assignment.
    For a radius-two example of Eq.~\eqref{eq:three-change}, suppose
    the three largest seeds in the blue-ringed vertex's window occupy
    positions $(a,b,c)=(0,1,3)$ in decreasing order of value. The two
    largest seeds are adjacent at the left endpoint, so the top-two
    rule gives the central vertex its default bit $1$. The top-three
    rule uses the odd position $3$ of the third-largest seed and
    returns $0$. Both rules give the right neighbour bit $1$, so
    changing the central bit always cuts the right edge. The rows
    show what happens to the left edge when the seed $v$ just outside
    the left endpoint is smaller or larger than the window maximum
    $u_0$. If $v<u_0$ (top row), the left neighbour keeps bit $0$,
    so the cut moves from the left edge to the right. If $v>u_0$
    (bottom row), both neighbours keep bit $1$, so the change cuts
    two previously uncut edges. Green smiles denote bit $1$ and red
    frowns bit $0$. Solid edges are cut and dashed edges are uncut.}
    \label{fig:repair}
\end{figure}

The left neighbour keeps the largest seed $u_0$. Its window
is $(v,u_0,\ldots,u_{m-2})$, where $v$ enters from the left.
If $v<u_0$, the maximum is $u_0$ at position $1$, so both
rules give the left neighbour bit $0$. The top-two rule then
cuts only the left edge, and the top-three rule cuts only the
right edge. Each rule cuts one of the two edges, as in the
top row of Fig.~\ref{fig:repair}.

If $v>u_0$, the three largest seeds in the left neighbour's
window are $v,u_0,u_1$, at positions $0,1,2$. The top-two
rule returns its default bit $1$, and the top-three rule
returns $e(2)=1$. Both neighbours now have bit $1$. The
top-two rule gives the central vertex bit $1$ and leaves
both edges uncut. The top-three rule gives it bit $0$ and
cuts both edges, as in the bottom row of Fig.~\ref{fig:repair}.

For a maximum at the right endpoint, reading the window in
reverse exchanges the roles of the two neighbours. Reflection
preserves parity because position $r$ becomes $2p-r$.
In either orientation, both neighbours keep their bits when
the central vertex changes its bit. Two vertices whose bits
change therefore cannot share an edge. We can count the two
edges incident to each such vertex without counting any edge
twice. On each pair, the top-three rule cuts either the same
number of edges as the top-two rule or two more. This proves
the comparison for every assignment of distinct seeds.

How often does a vertex account for the two additional cut edges
in the bottom row of Fig.~\ref{fig:repair}? First, the two rules
must give different bits at that vertex. For a maximum at the
left endpoint, Eq.~\eqref{eq:three-change} fixes $a=0$ and $b=1$
and leaves $p-1$ odd positions for $c$. Reflection gives another
$p-1$ choices at the right endpoint. Since the three largest
seeds occupy each of the $m(m-1)(m-2)$ ordered triples of
distinct positions with equal probability, at a given vertex
\begin{equation}
 \Prob(\text{the two bits differ})
 =\frac{2(p-1)}{m(m-1)(m-2)}.
 \label{eq:top-three-change-prob}
\end{equation}

Now suppose the bits differ and the maximum is at the left
endpoint. The bottom row occurs precisely when the entering
seed $v$ exceeds the window maximum $u_0$. Whether the bits
differ depends only on the relative order of the $m$ window
seeds. Even after fixing that order, the $m+1$ places to insert
$v$ into the ranking are equally likely. Exactly one puts $v$
above $u_0$. Thus, conditional on the bits differing, the
top-three rule cuts two additional edges with probability
$1/(m+1)$. The same probability applies at the right endpoint
by reflection.

Each vertex where this occurs accounts for two additional cut
edges, and the pairs of incident edges are disjoint. Summing
over the $n$ vertices and dividing by the $n$ edges, the
increase in expected cut fraction is therefore twice the product
of the probabilities in the preceding two paragraphs. Substituting
$m=2p+1$ gives Eq.~\eqref{eq:repair3}, the rank-three case of
Lemma~\ref{lem:repair}. Adding this increase to the top-two value in Eq.~\eqref{eq:base} recovers
the top-three cut fraction in Theorem~\ref{thm:top-three}.

At $p=2$, the two rules give different bits with probability
$1/30$. Among those cases, the top-three rule cuts two additional
edges with probability $1/6$. Its expected cut fraction therefore
increases by $2(1/30)(1/6)=1/90$, from the QAOA value $5/6$
to $38/45$. At larger radii, the same question arises one rank
later. When the three largest seeds lie in consecutive positions,
in decreasing order from an endpoint, can consulting the
fourth-largest seed cut more edges within the same window?

\subsection{A Hierarchy of Top-\texorpdfstring{$k$}{k} Rules}
\label{sec:hierarchy}

In the left-endpoint case of Section~\ref{sec:repair}, the
largest seed is at position $0$ and the second-largest is
beside it at position $1$, so the top-two rule returns its
default bit $1$. The top-three rule looks one rank further
and returns $e(c)$, where $c$ is the position of the
third-largest seed. It therefore changes the default bit to
$0$ precisely when that seed skips position $2$ and lands
at an odd position, as in Eq.~\eqref{eq:three-change}.

Now suppose the third-largest seed occupies position $2$.
With the three largest seeds in order at $0,1,2$, the
top-three rule keeps the bit $e(2)=1$. To see how looking
one rank further can change that bit, consider a radius-three
window with positions $0,\ldots,6$. If the fourth-largest
seed lies at $3$, it continues the sequence, so the top-four
rule returns its default bit $1$. If it lies at $5$, it skips
the expected position $3$, so the rule uses the parity of
position $5$ and returns $e(5)=0$.

The top-three and top-four rules in the example use the same
seven seeds. More generally, at any radius $p\ge2$, we can fix
the window $(u_0,\ldots,u_{m-1})$ of $m=2p+1$ seeds and vary
how far down their ranking the vertex may look. For each
$2\le k\le m$, the top-$k$ rule may consult the $k$ largest
seeds. When the seeds are distinct, let $r_t$ be the position
of the $t$th-largest seed, numbering positions from $0$ on the
left. Thus $(r_1,r_2,r_3)=(a,b,c)$ in the notation of
Section~\ref{sec:repair}.

If the largest seed is in the interior of the window, its
position alone determines the bit. The rule returns $e(r_1)$,
where $e(r)$ is $1$ at even positions and $0$ at odd ones.
If the largest seed is at an endpoint, the rule follows the
ranked positions inward from that end. As long as they remain
consecutive, their distances from $r_1$ are $0,1,2,\ldots$,
so the seed of rank $t$ lies $t-1$ steps from $r_1$. If one
of the first $k$ seeds skips the next position, the first
such rank is
\begin{equation}
 t_*:=\min\bigl\{t\in\{2,\ldots,k\}:
                 \lvert r_t-r_1\rvert\ne t-1\bigr\}.
 \label{eq:first-departure}
\end{equation}
The rule stops at that seed and returns $e(r_{t_*})$. Counting
from the right gives the same bit because $r_{t_*}$ and
$2p-r_{t_*}$ have the same parity. If the sequence continues
through rank $k$, we set $t_*=k+1$ and the rule keeps its
default bit $1$. These cases give
\begin{equation}
 g_m^{(k)}(r_1,\ldots,r_k)=
 \begin{cases}
 e(r_1),     & 0<r_1<2p,\\
 e(r_{t_*}), & r_1\in\{0,2p\},\,t_*\le k,\\
 1,          & r_1\in\{0,2p\},\,t_*>k.
 \end{cases}
 \label{eq:topk}
\end{equation}
The corresponding spin rule $f_p^{(k)}$ returns
$2g_m^{(k)}(r_1,\ldots,r_k)-1$ on distinct seeds and,
as before, spin $+1$ on a window with a tie.

Setting $k=2$ in Eq.~\eqref{eq:topk} gives the top-two rule
in Eq.~\eqref{eq:top2}. At $k=3$, the only case that needs
a closer look is when the three largest seeds occupy
consecutive positions in order from an endpoint. The hierarchy
then returns its default bit $1$, whereas the top-three rule
in Eq.~\eqref{eq:top3} uses the position of the third-largest
seed. That seed lies two steps inward, at position $2$ or
$2p-2$. Both positions are even, so the two definitions give
the same bit, $e(r_3)=1$.

In Section~\ref{sec:repair}, we asked when consulting the
third seed changes the bit chosen by the top-two rule. Now
suppose we consult one more seed at any rank $3\le\ell\le m$.
If the top-$(\ell-1)$ rule stops at an interior maximum or
at the first seed that skips a position, the top-$\ell$ rule
stops at the same seed. The extra rank can therefore matter
only when the first $\ell-1$ seeds fill consecutive positions
in order from an endpoint. The shorter rule then returns its
default bit $1$, and the longer rule changes it to $0$ exactly
when the $\ell$th-largest seed skips the next position and
lands at an odd one.

Under the independent uniform seed law, the $\ell$ largest
seeds have $\fall{m}{\ell}=m(m-1)\cdots(m-\ell+1)$ equally
likely ordered placements in the window. Counting the
placements that satisfy the condition above tells us how often
the bit changes. What that change contributes to the cut
depends on the bits of the two neighbours. For the third seed,
Fig.~\ref{fig:repair} showed that either the cut edge moves
from one side of the vertex to the other, or two previously
uncut edges become cut. The following lemma, proved in
Appendix~\ref{app:repair}, identifies when each outcome occurs
at any rank and gives the resulting increase in expected cut
fraction.

\begin{lemma}
\label{lem:repair}
Let $p\ge2$, $m=2p+1$, $n\ge m+1$, and $3\le\ell\le m$
be integers. On any assignment of distinct seeds on $C_n$,
the vertices where the top-$(\ell-1)$ and top-$\ell$ rules
give different bits are nonadjacent. At each such vertex,
the top-$\ell$ rule cuts two more incident edges if the seed
just beyond the endpoint holding the window maximum exceeds
that maximum. Otherwise each rule cuts one incident edge.
For independent uniform seeds on $[-1,1]$, the gain in
expected cut fraction is
\begin{equation}
 \alpha_p(f_p^{(\ell)})-\alpha_p(f_p^{(\ell-1)})
 =\frac{4(p-\lfloor\ell/2\rfloor)}{\fall{m+1}{\ell+1}}.
 \label{eq:increment}
\end{equation}
\end{lemma}

At $\ell=3$, Eq.~\eqref{eq:increment} recovers the gain from
the third seed in Proposition~\ref{prop:top-two-comparison}.
To see what the next rank contributes, return to the seven-site
window at radius three. For the fourth seed to change the bit,
the three largest seeds must occupy $0,1,2$ in order, counting
from the endpoint holding the maximum. The bit stays at $1$ if
the fourth seed continues the sequence at $3$ or skips to either
even position, $4$ or $6$. Only a skip to $5$ changes the bit
to $0$. With positions numbered from the left, this happens on
just two of the $\fall{7}{4}=840$ equally likely lists,
$(0,1,2,5)$ and its reflection $(6,5,4,1)$.

Whether this change adds edges to the cut depends on the seed
just outside the window on the side of the maximum. Given
either list, that seed is equally likely to have any of the
eight ranks by value. With probability $1/8$ it exceeds the
window maximum, and the top-four rule cuts two additional
edges. Otherwise the cut edge moves to the other side of the
vertex. The expected gain per vertex is therefore
$(2/840)(1/8)\cdot 2=1/1680$. Since each affected edge has
exactly one changing endpoint and the cycle has as many edges
as vertices, this is also the increase in expected cut fraction.

The fourth seed illustrates one step of the hierarchy. To pass
from the top-two rule to any top-$k$ rule, we add one rank at a
time. By Lemma~\ref{lem:repair}, each step preserves or increases
the cut size on every assignment of distinct seeds. Summing
Eq.~\eqref{eq:increment} from $\ell=3$ to $k$ cancels the
intermediate cut fractions, leaving the total expected gain
over the top-two rule. Adding this gain to the top-two value
in Eq.~\eqref{eq:base} gives the formula in the following theorem.

\begin{theorem}
\label{thm:hierarchy}
Fix integers $p\ge2$ and $n\ge2p+2$. On $C_n$, the top-$k$
rules $f_p^{(k)}$, $2\le k\le2p+1$, are translation equivariant
and reflection invariant. Their cut size is nondecreasing in $k$
on every assignment of distinct seeds. For independent uniform
seeds on $[-1,1]$, their expected cut fraction is
\begin{equation}
 \alpha_p(f_p^{(k)})=\alpha_p(f_p^{(2)})
 +\sum_{\ell=3}^{k}
   \frac{4(p-\lfloor\ell/2\rfloor)}{\fall{2p+2}{\ell+1}},
 \label{eq:hierarchy}
\end{equation}
with an empty sum at $k=2$. The expected cut fraction increases
strictly at each step through $k=2p-1$, and the three rules
with $k\ge2p-1$ agree on every window.
\end{theorem}

To see why the gains stop at rank $2p-1$, count positions
inward from the endpoint holding the maximum. If the first
$\ell-1$ seeds have followed the sequence, the $\ell$th seed
can change the default bit only by skipping position $\ell-1$
and landing on an odd position beyond it. The factor
$p-\lfloor\ell/2\rfloor$ in Eq.~\eqref{eq:increment} counts
these positions. For every $3\le\ell\le2p-1$, the last odd
position, $2p-1$, is still available. Each of these ranks
therefore increases the expected cut fraction, including the
fourth whenever $p\ge3$.

Once the first $2p-1$ seeds have filled positions
$0,\ldots,2p-2$ in order, only $2p-1$ and $2p$ remain.
If the last two seeds occupy them in that order, the sequence
continues and the bit stays at its default value $1$. If they
occupy them in the opposite order, the first departure is at
$2p$, which also gives $1$ because it is even. Windows decided
at an earlier rank keep their bit, and all three rules give
spin $+1$ on a tied window. Thus the last three rules agree
on every window. Appendix~\ref{app:hierarchy-sum} gives the
full proof of Theorem~\ref{thm:hierarchy}.

We call their common rule $f_p^{(2p-1)}$ the \emph{full rule}.
At $p=2$ it coincides with the top-three rule. Like every rule
in the hierarchy, the full rule gives the same spin to two
windows whenever their seeds have the same ordering. Those
windows can still differ in how many seeds are negative.
Can we use that count to improve the expected cut fraction
at the same radius?

\subsection{Improving the Full Rule Using Seed Signs}
\label{sec:monotone-correction}

Consider a run of strictly increasing seeds. In every window
contained in the run, the ranked positions are consecutive
from the right endpoint, so the full rule assigns the centre
spin $+1$. Two neighbouring vertices with such windows
therefore leave their common edge uncut. If the run crosses
zero, the seed signs single out a candidate for a spin change,
namely the vertex holding the last negative seed.

A vertex can recognise this position by counting the negative
seeds in its window. In an increasing window, the negative
seeds form an initial segment. That segment ends at the centre
precisely when it contains $p+1$ seeds, one at the centre and
$p$ to its left. Reflection gives the same test in a decreasing
window, with the $p$ other negative seeds now to the right of
the centre. Let $\mathcal M_p$ be the set of strictly monotone windows
$u=(u_0,\ldots,u_{2p})$ with exactly $p+1$ negative seeds.
The corrected spin rule is
\begin{equation}
 \widehat f_p(u)=
 \begin{cases}
  -1,               & u\in\mathcal M_p,\\
  f_p^{(2p-1)}(u),   & u\notin\mathcal M_p.
 \end{cases}
 \label{eq:monotone-correction-rule}
\end{equation}

The full rule gives spin $+1$ on every window in $\mathcal M_p$,
so the correction flips the spin at each such centre. As in
Section~\ref{sec:repair}, we compare the two rules on the same
seeds by examining the two edges incident to each vertex whose
spin changes.

\begin{proposition}
\label{prop:monotone-correction}
Let $p\ge2$ and $n\ge2p+2$. On $C_n$ with independent uniform
seeds on $[-1,1]$, the radius-$p$ rule $\widehat f_p$ is
translation equivariant and reflection invariant. On the same
seeds it cuts at least as many edges as $f_p^{(2p-1)}$ almost
surely. Its gain in expected cut fraction is
\begin{equation}
 \alpha_p(\widehat f_p)-\alpha_p(f_p^{(2p-1)})
 =\frac{1}{4^p((p+1)!)^2}.
 \label{eq:monotone-correction-gain}
\end{equation}
\end{proposition}

Consider a vertex selected on an increasing run, and suppose
the seeds are distinct. Its left neighbour keeps spin $+1$,
so flipping the central spin from $+1$ to $-1$ cuts the left
edge. The net gain depends on whether the right edge was
already cut. If the seed just beyond the right end of the
window extends the run, the right neighbour sees an increasing
window with only $p$ negative seeds. It therefore keeps spin
$+1$, and the flip cuts two previously uncut edges. If the
outside seed is smaller than the window maximum, the right
neighbour sees that maximum at the odd interior position
$2p-1$. Its spin stays $-1$, so the cut moves from the right
edge to the left. Reflection gives the same two outcomes on
a decreasing run. Appendix~\ref{app:monotone-correction}
shows that the selected vertices are nonadjacent and counts
the two-edge gains in both orientations.

At $p=2$, these gains raise the expected cut fraction by
$1/576$, from $38/45$ to $2437/2880$. Here the top-three
rule is already the full rule, so the improvement comes
entirely from using the signs of the same five seeds. More
generally, once spin-flip oddness is relaxed, the positions of
the three largest seeds suffice to beat level-$p$ QAOA. For
$p\ge3$, further ranks raise the cut fraction up to the full
rule, and Eq.~\eqref{eq:monotone-correction-gain} shows that
the seed signs give a strict gain even over this value.

All of these rules use the continuous seeds only through their
ranking and, for the sign correction, their signs. This suggests
that the improvement over QAOA does not rely on unbounded private
randomness. The next subsection tests this by asking how many
fair bits per vertex are needed to beat QAOA.

\subsection{Beating QAOA with Finite Randomness}
\label{sec:finite-randomness}

Our model gives each vertex a continuous uniform seed, a convenient
way to allow arbitrarily many private random bits. How much of
that randomness is needed to beat QAOA at the same radius? We
determine the minimum number of fair bits per vertex at radii
one, two and three. For every $p\ge2$, we also show that $O(\log p)$ bits per vertex suffice for the top-three rule to keep beating QAOA.

Suppose each vertex of $C_n$, with $n\ge2p+2$, independently
draws a uniform $b$-bit label. By forwarding one label in each
direction per round, every vertex learns the labels in its
radius-$p$ window after $p$ rounds. Since a uniform $b$-bit label
can be generated from a continuous uniform seed, the bound in
Theorem~\ref{thm:upper} applies to these rules. With no random
bits, every vertex sees the same window and the common rule
leaves every edge uncut.

At radius one, two bits are necessary and sufficient. The four
symbols of Section~\ref{sec:radius-one} can be encoded as
$00,01,10,11$, so two fair bits per vertex give the cut fraction
$97/128>3/4$ computed in Appendix~\ref{app:radius-one}. With
one bit per vertex, the endpoints of an edge see four bits in
total. The $16$ possible inputs are equally likely, so the cut
probability is a multiple of $1/16$. The first such multiple
above $3/4$ is $13/16$, which exceeds the odd-cycle bound $4/5$.

At radii two and three, a single bit per vertex already suffices.
The optimal rules on five-bit and seven-bit windows attain
$27/32$ and $113/128$, exceeding the respective QAOA values
$5/6$ and $7/8$ by $1/96$ and $1/128$. Trotter and
Winkler~\cite{TrotterWinkler1998} also attained the radius-two
value with a rule on five-bit windows. Appendices~\ref{app:binary-two}
and~\ref{app:binary-three} give explicit rules and prove matching
upper bounds by counting the inputs on which an edge is cut.
At radius three the count uses the fact that $(+1,-1)$ and
$(-1,+1)$ occur equally often, so the total number of cut
inputs is even.

These binary rules are tailored to their respective radii. For
a construction that works at every $p\ge2$, return to the
top-three rule. Its decision depends only on the ranking of the
seeds. Divide $[-1,1]$ into $q$ equal intervals numbered in
increasing order, and label each seed by its interval. The
labels preserve the ranking whenever they are distinct. Let
$f_p^{(3,q)}$ apply the top-three rule on a window of distinct
labels and return spin $-1$ on a window with a repeated label.
When $q=2^b$, each vertex can sample its label directly with
$b$ fair bits.

\begin{proposition}
\label{prop:finite-bits}
Let $p\ge2$, $n\ge2p+2$, and $q\ge2$ be integers. On $C_n$
with independent uniform labels in $\{0,\ldots,q-1\}$, the
finite-label top-three rule satisfies
\begin{equation}
 \alpha_p\bigl(f_p^{(3,q)}\bigr)
 \ge \alpha_p\bigl(f_p^{(3)}\bigr)
      -\frac{1}{q}\binom{2p+2}{2}.
 \label{eq:precision-main}
\end{equation}
In particular, $\alpha_p\bigl(f_p^{(3,q)}\bigr)>\aqaoa$ whenever
\begin{equation}
 q>\binom{2p+2}{2}\,\frac{2(p+1)(4p^2-1)}{2p-3}.
 \label{eq:qchoice}
\end{equation}
One can meet this condition with $q=2^b$ and $b=O(\log p)$
independent fair bits per vertex.
\end{proposition}

\begin{proof}
Compare the two rules on the same seeds, using their interval
labels for $f_p^{(3,q)}$. The endpoints of a fixed edge together
see $2p+2$ distinct vertices. If all their labels are distinct,
the ranking in each window is preserved, so the edge has the
same cut status under both rules. The loss in cut probability
is therefore at most the probability of a repeated label.
Each pair receives the same label with probability $1/q$.
A union bound over the $\binom{2p+2}{2}$ pairs gives
Eq.~\eqref{eq:precision-main}.

By Eq.~\eqref{eq:top-three-gain}, the continuous top-three rule
gains $(2p-3)/[2(p+1)(4p^2-1)]$ over level-$p$ QAOA.
Condition~\eqref{eq:qchoice} makes the possible loss smaller
than this gain. The threshold is the ratio of the pair count,
of order $p^2$, to the gain, of order $p^{-2}$. Its leading
term is $8p^4$, so taking the smallest power of two above it
gives $b=\log_2 q=O(\log p)$.
\end{proof}

At $p=2$, the sufficient condition is $q>1350$, so $q=2048$ certifies a strict
improvement over QAOA with $11$ bits per vertex. The one-bit rule in
Appendix~\ref{app:binary-two} achieves its improvement in a different way. With just two labels, every five-site window has a repetition and $f_2^{(3,2)}$ always returns $-1$. The binary rule assigns spins directly to those five-bit words. Whether a fixed number of bits per vertex suffices at every radius remains open (Section~\ref{sec:discussion}).

Section~\ref{sec:near} returns to the sign-corrected rule
$\widehat f_p$ and asks how much more a rule with access to the
full seed values could cut at the same radius.

\section{How Close Are Our Rules to the Optimum?}
\label{sec:near}

The sign-corrected rule $\widehat f_p$ cuts more edges in
expectation than any member of the top-$k$ hierarchy. How much
more could a local rule cut using the same $2p+1$ seeds? Fix
integers $p\ge2$ and $n\ge2p+2$, and give the vertices of $C_n$
independent uniform seeds on $[-1,1]$. Let $\aunr$ be the
supremum of the expected cut fraction when every vertex applies
the same measurable function to the seed values in its window.
For each such function, the expected cut fraction equals the
probability that a given edge is cut. Its two endpoint windows
together cover $2p+2$ distinct vertices, so this probability,
and hence $\aunr$, is the same for every $n$ in the stated range.

\begin{table*}[t]
  \centering
  \begingroup
  \fontsize{9.5pt}{11.5pt}\selectfont
  \setlength{\tabcolsep}{1.5pt}
  \renewcommand{\arraystretch}{1.12}
  \newcommand{\rulesummaryref}[1]{\hspace{0.45em}{\footnotesize #1}}
  \begin{tabular*}{\textwidth}{@{\extracolsep{\fill}}l*{8}{c}@{}}
    \toprule
    Rule / Bound
      & $p=1$ & $p=2$ & $p=3$ & $p=4$ & $p=5$ & $p=7$ & $p=10$ & $p=20$ \\
    \midrule
    QAOA\rulesummaryref{\eqref{eq:qaoa-optimum}}
      & $0.750000$ & $0.833333$ & $0.875000$ & $0.900000$ & $0.916667$ & $0.937500$ & $0.954545$ & $0.976190$ \\
    \addlinespace[2pt]
    Four-Symbol\rulesummaryref{\eqref{eq:four-rule}--\eqref{eq:four-tables}}
      & $0.757813$ &  &  &  &  &  &  &  \\
    One Bit, 5 Sites\rulesummaryref{App.~\ref{app:binary-two}, Eq.~\eqref{eq:binary-positive-words}}
      &  & $0.843750$ &  &  &  &  &  &  \\
    One Bit, 7 Sites\rulesummaryref{App.~\ref{app:binary-three}, Table~\ref{tab:binary-three}}
      &  &  & $0.882813$ &  &  &  &  &  \\
    \addlinespace[2pt]
    Top-Two\rulesummaryref{\eqref{eq:top2}}
      &  & $0.833333$ & $0.880952$ & $0.905556$ & $0.921212$ & $0.940476$ & $0.956277$ & $0.976713$ \\
    Top-Three\rulesummaryref{\eqref{eq:top3}}
      &  & $0.844444$ & $0.885714$ & $0.907937$ & $0.922559$ & $0.941026$ & $0.956482$ & $0.976741$ \\
    Top-Four\rulesummaryref{\eqref{eq:topk}}
      &  & $0.844444$ & $0.886310$ & $0.908201$ & $0.922685$ & $0.941064$ & $0.956492$ & $0.976742$ \\
    Full, $k=2p-1$\rulesummaryref{\eqref{eq:topk}}
      &  & $0.844444$ & $0.886508$ & $0.908263$ & $0.922706$ & $0.941068$ & $0.956493$ & $0.976742$ \\
    Sign-Corrected\rulesummaryref{\eqref{eq:monotone-correction-rule}}
      &  & $0.846181$ & $0.886535$ & $0.908263$ & $0.922706$ & $0.941068$ & $0.956493$ & $0.976742$ \\
    \midrule
    Unrestricted Upper Bound\rulesummaryref{\cite{Flin2026}, \eqref{eq:upper}}
      & $0.761210$ & $0.857143$ & $0.888889$ & $0.909091$ & $0.923077$ & $0.941176$ & $0.956522$ & $0.976744$ \\
    \bottomrule
  \end{tabular*}
  \endgroup
  \caption{Expected cut fractions on $C_n$ with $n\ge2p+2$, rounded to
  six decimal places, for the rules of this paper and the unrestricted
  upper bound. The QAOA row is also the optimum among spin-flip-odd
  rules, attained by the cosine rule~\eqref{eq:linear} and the
  largest-magnitude rule~\eqref{eq:anchor}. The four-symbol rule uses
  two fair bits per vertex, and the one-bit rows give the optima when
  each vertex draws one fair bit and applies the same rule to its
  ordered window. The top-$k$ rules agree with the full rule for
  $k\ge2p-1$, so at $p=2$ the top-three, top-four and full rows
  coincide. Blank entries mean that the rule is not considered at that
  radius. The last row is the strict odd-cycle bound $(2p+2)/(2p+3)$
  for $p\ge2$; at $p=1$, Flin \emph{et al.}~\cite{Flin2026} give
  $0.75882<\alpha_1^{\mathrm{unr}}\le0.76121$.}
  \label{tab:rule-summary}
\end{table*}

Each explicit rule supplies a lower bound on $\aunr$.
Corollary~\ref{cor:strict-odd-cycle} places the optimum
strictly below the odd-cycle bound $\aub=(2p+2)/(2p+3)$.
Together with the gains in Theorem~\ref{thm:hierarchy} and
Proposition~\ref{prop:monotone-correction}, this gives
\begin{equation}
 \alpha_p(f_p^{(3)})\le\alpha_p(f_p^{(2p-1)})
 <\alpha_p(\widehat f_p)\le\aunr<\aub .
 \label{eq:hierarchy-sandwich}
\end{equation}
The interval from $\alpha_p(\widehat f_p)$ to $\aub$ is the
narrowest one supplied by these rules. Its width bounds the
additional fraction of edges any rule at the same radius could
cut on average. The following corollary gives this width exactly,
and Table~\ref{tab:rule-summary} shows it numerically at several
radii.

\begin{corollary}
\label{cor:hierarchy-gap}
For every $p\ge2$, the gap from the sign-corrected rule to the
unrestricted optimum satisfies
\[
 0\le\aunr-\alpha_p(\widehat f_p)
 <\aub-\alpha_p(\widehat f_p),
\]
where
\begin{equation}
 \begin{aligned}
 \aub-\alpha_p(\widehat f_p)
 &=\frac{4}{(p+1)(4p^2-1)(2p+3)}\\
 &\quad-\sum_{\ell=4}^{2p-1}
   \frac{4(p-\lfloor\ell/2\rfloor)}
        {\fall{2p+2}{\ell+1}}\\
 &\quad-\frac{1}{4^p((p+1)!)^2}.
 \end{aligned}
 \label{eq:sign-corrected-gap}
\end{equation}
The gap from the full rule to $\aunr$ is larger by exactly
$1/[4^p((p+1)!)^2]$. Both gaps are $O(p^{-4})$ as
$p\to\infty$.
\end{corollary}

\begin{proof}
Start with the distance from the top-three rule to the
odd-cycle bound. Using Eq.~\eqref{eq:C} and
$\aub=1-1/(2p+3)$ gives
\begin{equation}
 \begin{aligned}
 \aub-\alpha_p(f_p^{(3)})
 &=\frac{2p^2-p+1}{(p+1)(4p^2-1)}-\frac{1}{2p+3}\\
 &=\frac{4}{(p+1)(4p^2-1)(2p+3)}.
 \end{aligned}
 \label{eq:gap}
\end{equation}
Each additional rank reduces this distance by exactly the gain
in Eq.~\eqref{eq:increment}. Summing from rank four to the
last useful rank gives
\begin{equation}
 \begin{aligned}
 \aub-\alpha_p(f_p^{(2p-1)})
 &=\aub-\alpha_p(f_p^{(3)})\\
 &\quad-\sum_{\ell=4}^{2p-1}
   \frac{4(p-\lfloor\ell/2\rfloor)}
        {\fall{2p+2}{\ell+1}} .
 \end{aligned}
 \label{eq:hierarchy-gap}
\end{equation}
At $p=2$ the sum is empty because the top-three rule is already
the full rule. For $p\ge3$ it is positive. The sign correction
gains a further $1/[4^p((p+1)!)^2]$ at every radius.
Subtracting this gain gives Eq.~\eqref{eq:sign-corrected-gap}
and reduces the gap to $\aunr$ by the same amount. The
distances from both rules to $\aub$ are at most the distance
in Eq.~\eqref{eq:gap}, which is $O(p^{-4})$. Their gaps to
$\aunr$ are smaller still by Eq.~\eqref{eq:hierarchy-sandwich}.
\end{proof}

Table~\ref{tab:rule-summary} shows what
Corollary~\ref{cor:hierarchy-gap} means at fixed radius. It
collects the expected cut fractions of all the rules in this paper
at several radii: the QAOA value and the finite-randomness rules of
Section~\ref{sec:finite-randomness} in the upper rows, then the
top-$k$ rules and the sign-corrected rule, whose values never
decrease from the top-two row down, and finally the upper bound.
The last two rows give the cut fraction attained by $\widehat f_p$
and the odd-cycle upper bound. Any further gain using the same
window is therefore strictly smaller than the difference between
their unrounded values, given by
Eq.~\eqref{eq:sign-corrected-gap}.

Take the seven-seed window at $p=3$. The full rule attains
$1117/1260$ (Appendix~\ref{app:hierarchy-sum}), and the sign
correction adds $1/36864$. Since the odd-cycle bound is $8/9$,
the exact values behind the last two entries of the $p=3$ column
of Table~\ref{tab:rule-summary} give
\begin{equation}
 \frac{1117}{1260}+\frac{1}{36864}
 \le \alpha_3^{\mathrm{unr}} < \frac89 .
 \label{eq:p3}
\end{equation}
The full rule lies $1/420$ below $8/9$, so the width of this
interval is $1/420-1/36864$, about $0.2354$ percentage points.
From $p=4$ onward the gain from the signs is too small to appear
at six decimals, and at $p=20$ Eq.~\eqref{eq:sign-corrected-gap}
puts the remaining width below $0.000205$ percentage points.

As $p$ grows, Corollary~\ref{cor:hierarchy-gap} bounds this
width by $O(p^{-4})$. The upper endpoint $\aub=1-1/(2p+3)$
lies below one by a quantity of order $p^{-1}$. The interval
is therefore narrow enough that every value in it agrees
with $\aub$ through order $p^{-3}$, which fixes the first terms
of the optimum itself. The following corollary states this
precisely.

\begin{corollary}
\label{cor:near-optimal}
As $p\to\infty$, the unrestricted optimum satisfies
\[
 \aunr
 =1-\frac{1}{2p}+\frac{3}{4p^2}
   -\frac{9}{8p^3}+O(p^{-4}).
\]
\end{corollary}

\begin{proof}
By Eq.~\eqref{eq:hierarchy-sandwich} and
Corollary~\ref{cor:hierarchy-gap},
\[
 0<\aub-\aunr
 \le \aub-\alpha_p(\widehat f_p)=O(p^{-4}).
\]
Thus $\aunr$ agrees with $\aub=1-1/(2p+3)$ through order
$p^{-3}$. Expanding $1/(2p+3)=(2p)^{-1}(1+3/(2p))^{-1}$
gives the stated coefficients.
\end{proof}

To compare this optimum with level-$p$ QAOA, consider the
fraction of edges left uncut. QAOA leaves $1/(2p+2)$ uncut
in expectation, and Corollary~\ref{cor:near-optimal} gives
$1-\aunr=1/(2p+3)+O(p^{-4})$. The leading terms $1/(2p)$
cancel, giving
\begin{equation}
 \begin{aligned}
 \aunr-\aqaoa
 &=\frac{1}{(2p+2)(2p+3)}+O(p^{-4})\\
 &=\frac{1}{4p^2}-\frac{5}{8p^3}+O(p^{-4}).
 \end{aligned}
 \label{eq:asymptotic}
\end{equation}
Both the full rule and its sign correction attain these first
two terms of the optimal gain, since each lies within
$O(p^{-4})$ of $\aunr$.

\section{Discussion}
\label{sec:discussion}

On the ring, the QAOA value $(2p+1)/(2p+2)$ [Eq.~\eqref{eq:qaoa-optimum}]
is not the limit of what a local rule of radius $p$ can achieve. It is exactly
the best that a classical rule can do if it is spin-flip odd, but the
four-symbol rule at radius one and the top-three rule at larger radii cut more
edges from the same neighbourhoods once oddness is dropped. What is it about
oddness that limits the cut, and how much can dropping it buy?

Both limits come from the same parity argument, run on different auxiliary
cycles. Following a window through the $2p+2$ one-vertex shifts of
Theorem~\ref{thm:symmetric}, an odd rule meets the negated window and so must
end with the opposite spin. Cutting every edge along the way would flip the
spin an even number of times and restore it, so at least one of these $2p+2$
edges is uncut. Without oddness, the window instead returns to itself after
$2p+3$ shifts on an odd cycle (Theorem~\ref{thm:upper}), which again forces an
uncut edge, but now among $2p+3$ edges. Oddness therefore costs at most
$\aub-\aqaoa=1/[(2p+2)(2p+3)]$ in cut fraction. This limit is never attained
(Corollary~\ref{cor:strict-odd-cycle}), but our rules come close: to order
$p^{-3}$, the best gain over QAOA equals it
(Corollary~\ref{cor:near-optimal}).

The top-three rule escapes the parity obstruction by breaking oddness. The
largest-magnitude rule is odd because negating all seeds keeps its reference
seed in place and reverses its sign. The top-three rule instead ranks seeds by
value, so negation reverses the ranking and can change which seed is the
reference. The cost of this is quantified by Proposition~\ref{prop:approxodd}:
a rule that beats the QAOA value by $\delta>0$ must give the same spin to a
random window $V$ and to $-V$ with probability at least $(2p+2)\delta$. Such
violations need not cost edges. In the top-$k$ hierarchy, each extra rank
changes a spin only where the leading ranks line up from a window endpoint,
and the change either moves a cut edge to the other side of the vertex or cuts
two previously uncut edges. Since the changing vertices are nonadjacent, these
gains accumulate.

Oddness has a second reading as a symmetry of the output. An odd rule produces
the spin vector $X$ and its negative $-X$ with equal probability, and the same
holds for QAOA (Section~\ref{sec:symmetry-definition}). This symmetry of the
output law is weaker than oddness of the rule, and it can always be imposed
without changing the cut by multiplying all spins by a single independent fair
sign $S$. Every vertex would then need to know $S$, which our private-seed
model does not allow. Our comparison is therefore between optimal cut fractions, not between output distributions. It also concerns QAOA specifically. Bravyi \emph{et al.}~\cite{Bravyi2020} show that $\mathbb Z_2$-symmetric quantum circuits of range $p$ obey the weaker bound $(2p+1/2)/(2p+1)$ for $p<n/4$ and attain it on rings whose length is an even multiple of $2p+1$, using circuits that tile the ring with blocks and so are not invariant under shifting by one site. Whether translation-invariant quantum local algorithms with a product initial state can cut more than QAOA remains open.

The private-seed model raises a further question about randomness. Continuous
seeds supply unboundedly many private bits, but far fewer suffice: two fair
bits per vertex are necessary and sufficient to beat QAOA at radius one, one
bit suffices at radii two and three, and our general construction uses
$O(\log p)$ bits per vertex (Proposition~\ref{prop:finite-bits} and
Section~\ref{sec:finite-randomness}). Can a fixed number of bits, independent
of $p$, beat QAOA at every radius, perhaps two?

A second question is how much room is left above our rules. At radius three,
the full rule falls $1/420$ below the odd-cycle bound $8/9$ and the sign
correction recovers $1/36864$ of that, so any further gain over $\widehat f_3$
is strictly less than $1/420-1/36864$, about $0.24$ percentage points
[Eq.~\eqref{eq:p3}]. For general $p$, the exact value of $\aunr$ remains open,
as does whether the expansion in Corollary~\ref{cor:near-optimal} has a
$p^{-4}$ term.

One route to sharper bounds on $\aunr$ is to reduce it to a finite
optimisation problem. At radius one, Flin \emph{et al.}~\cite{Flin2026}
obtained $\alpha_1^{\mathrm{unr}}\le0.76121<4/5$ by applying a semidefinite
bound to a finite graph of overlapping windows, and a finite-label analogue
works at every radius. Label each seed by one of $q\ge2p+2$ values, take the
words of length $2p+1$ as the vertices of a graph, and join the first and last
windows of each word of length $2p+2$ by an edge. A cut of this graph is an
attainable $q$-label rule, so its maximum cut fraction bounds $\aunr$ from
below. For an upper bound, keep only the edges whose words have distinct
labels and give each label an independent continuous seed. Any local rule then
induces a random cut of this smaller graph whose expected cut fraction is the
rule's cut probability on the ring, so the maximum cut fraction of the smaller
graph bounds $\aunr$ from above. The two bounds differ by at most
$\binom{2p+2}{2}/q$, the largest possible fraction of discarded edges, but the
graph has $q^{2p+1}$ vertices, so this route is practical only at small radii.

Finally, one can ask whether these constructions extend beyond the ring. The
cosine and largest-magnitude rules can also be defined on radius-$p$ balls of
high-girth regular graphs, where classical local algorithms have been compared
with QAOA~\cite{Marwaha2021,BarakMarwaha2022}, but their agreement with QAOA
is established here only on cycles. Can either be improved there by a
correction that uses the same neighbourhood, as the rank and sign corrections
do on the ring? The ring makes such a correction easy to analyse: the
vertices that change are nonadjacent and each has just two incident edges, so
their gains add. At a vertex of degree $d$ with $c$ incident edges cut,
flipping its spin alone changes the cut size by $d-2c$, and if two adjacent
vertices both flip, their shared edge keeps its cut status. A proof of
positive expected gain on graphs with branching must therefore account for
which vertices flip together, not only for their incident edges, and this is
where extending the ring constructions becomes difficult.

\section{Conclusion}
\label{sec:conclusion}

We compared optimally tuned level-$p$ QAOA on the ring of disagrees with
classical local rules of the same radius. In our model, every vertex applies
a common function to the independent seeds within radius $p$, and no vertex
has an identifier. Among spin-flip-odd rules, a parity argument bounds the
expected cut fraction by $(2p+1)/(2p+2)$ for every $p\ge1$ and $n\ge2p+2$.
This is exactly the QAOA value, and two classical rules attain it: a
cosine-weighted linear rule and a nonlinear rule based on the
largest-magnitude seed. Hastings's local updates reproduce the cosine rule at
odd depth and approach it at even depth.

Dropping oddness permits a strict improvement at every radius using the same
neighbourhoods. At radius one, the four-symbol rule attains $97/128>3/4$. For
every $p\ge2$, the top-three rule beats QAOA by an amount of order $p^{-2}$.
It uses only the positions of the three largest seeds, takes $O(p)$
comparisons per vertex, and needs no parameter optimisation. Consulting
further ranks never decreases the cut on any assignment of distinct seeds, and
the full rule is strictly better than the top-three rule for every $p\ge3$.
The seed signs distinguish windows with the same ordering, and a sign-based
correction improves the full rule again for every $p\ge2$.

All of these rules use continuous seeds, which supply an unbounded amount of
private randomness. Beating QAOA does not require this. Two fair bits per
vertex are necessary and sufficient at radius one, and one bit suffices at
radii two and three. For every $p\ge2$, a finite-label version of the
top-three rule retains its strict gain over QAOA with only $O(\log p)$ bits
per vertex.

Finally, a universal odd-cycle bound places every measurable local rule below
$(2p+2)/(2p+3)$, and this bound is strict for every fixed $p$. Our
sign-corrected rule lies within $O(p^{-4})$ of it. As $p\to\infty$, the
optimal gain over QAOA is therefore
\[
 \aunr-\aqaoa
 =\frac{1}{4p^2}-\frac{5}{8p^3}+O(p^{-4}).
\]
These results are specific to the ring and to QAOA with optimal angles at the
same radius. They show that classical local rules beat QAOA there at every
radius, and by how much to within $O(p^{-4})$. How well more general quantum
local algorithms can do at the same radius, and whether corrections like ours
carry over to graphs beyond the ring, are natural next questions.

\section*{Author Contributions}

V.V.\ initiated the project after reading Marwaha's paper~\cite{Marwaha2026},
with the aim of determining whether Hastings's bounded-depth local
updates~\cite{Hastings2019} could match QAOA's expected cut fraction on the
ring of disagrees. ChatGPT~5.6 (OpenAI) identified the spin-flip oddness of
the linear Hastings rule and suggested using Fourier analysis to study its
updates on the cycle. S.M.A.\ checked the performance of the updates
numerically and helped interpret the results. Building on the oddness
condition, V.V.\ developed the cosine-weighted and largest-magnitude rules
that attain the optimum among spin-flip-odd rules. D.E.K.\ asked whether
relaxing oddness would allow a classical rule to beat QAOA at the same radius,
and gave further suggestions. While exploring this question with ChatGPT,
V.V.\ found the work of Flin \emph{et al.}~\cite{Flin2026}, who had shown that
a radius-one classical rule can beat level-one QAOA. With ChatGPT's
assistance, V.V.\ developed the radius-one and radius-two constructions,
followed by the top-two and top-three rules and their extension to the top-$k$
hierarchy. Several proofs were first generated by ChatGPT, and V.V.\ completely rewrote and simplified a number of them for clarity. V.V.\ wrote the manuscript, with ChatGPT assisting with drafting and Claude (Anthropic)
assisting with improving the writing style and presentation. D.E.K.\ and
S.M.A.\ supervised the project. S.M.A.\ additionally reviewed successive
drafts of the manuscript, providing detailed feedback, suggestions and
alternative interpretations of the results. All authors approved the final
manuscript and take responsibility for its contents.

\section*{Acknowledgements}

V.V.\ is supported by the National Research Foundation, Singapore, through the National Quantum Office, hosted in A*STAR, under its National Quantum Scholarship Scheme (NQSS) Funding Initiative (PhD). D.E.K.\ is supported by the National Research Foundation, Singapore through the National Quantum Office, hosted in A*STAR, under the Advanced Quantum Algorithms and Solutions (AQAS) Funding Initiative (S25Q9DA001).

\clearpage
\onecolumngrid
\appendix

\begingroup
\makeatletter
\onecolumn@grid@setup
\let\set@footnotewidth\set@footnotewidth@one
\let\compose@footnotes\compose@footnotes@one
\count\footins=1000\relax 
\makeatother

\appendixtableofcontents
\clearpage

\section{Sharp Bound and Matching Rules under Spin-Flip Oddness}
\label{app:symmetric}

We prove the upper bound of Section~\ref{sec:symmetric} and show that the
cosine-weighted and largest-magnitude rules attain it. The first two proofs
follow a rule along an auxiliary seed sequence whose signs reverse after
$2p+2$ positions. Appendix~\ref{app:odd-bound} shows that an odd rule must leave at least one of the $2p+2$ edges along this sequence uncut, and
Appendix~\ref{app:linear} shows that the cosine rule leaves exactly one.
Appendix~\ref{app:anchor} reaches the same count for the largest-magnitude rule by a direct argument on the two windows at a single edge. Throughout the
appendices, we use the convention $\sgn(0)=+1$.

\subsection{The Oddness Bound}
\label{app:odd-bound}

Theorem~\ref{thm:symmetric} asserts that no spin-flip-odd rule can cut more than a fraction $(2p+1)/(2p+2)$ of the edges. The idea is to follow a rule along a seed sequence whose sign flips after $2p+2$ positions. An odd rule then returns the opposite of its starting spin, which is impossible if it cuts every edge along the way, because an even number of spin reversals would restore the starting spin. At least one of these $2p+2$ edges is therefore uncut. Each of them has the same cut probability as an edge of $C_n$, so this single uncut edge bounds the expected cut fraction. We prove the bound for a general symmetric seed law $\mu$, which shows that it does not depend on the uniform distribution.

\begin{proof}[Proof of Theorem~\ref{thm:symmetric}]
Set $M=2p+2$, which is even. We prove the bound more generally
for independent cycle seeds $\sigma_j$ with a symmetric law
$\mu$ satisfying $\mu(\{0\})=0$. Let
$f_p:\R^{M-1}\to\{-1,+1\}$ be measurable and satisfy
\[
 \mu^{\otimes(M-1)}
 \bigl(\{u\in\R^{M-1}:f_p(-u)\ne-f_p(u)\}\bigr)=0.
\]
Thus oddness may fail only on a set of input windows having
probability zero. Since $n\ge M$, the windows of adjacent
vertices jointly contain $M$ distinct independent seeds.
Their common disagreement probability is $\alpha_p(f_p)$.

We construct an auxiliary sequence that forces opposite
outputs after $M$ shifts while preserving the input
distribution seen by each edge. We use $\xi_j$ for the
auxiliary seeds to distinguish them from the actual cycle
seeds $\sigma_j$. Draw $\xi_0,\ldots,\xi_{M-1}$ independently
from $\mu$ and extend them to all integer indices by
\begin{equation}
 \xi_{j+M}=-\xi_j.
 \label{eq:twist}
\end{equation}
Only the initial $M$ seeds are sampled independently;
the remaining values are determined by this extension.

Indexing the auxiliary windows by their left endpoints,
define
\[
 Y_j=f_p(\xi_j,\ldots,\xi_{j+M-2}).
\]
This simply shifts the window indices from the centred
representation. The initial window
$(\xi_0,\ldots,\xi_{M-2})$ has law $\mu^{\otimes(M-1)}$,
so it encounters the exceptional set in the oddness
assumption with probability zero. Outside this event,
Eq.~\eqref{eq:twist} gives
\[
 \begin{aligned}
 Y_M
 &=f_p(-\xi_0,\ldots,-\xi_{M-2})\\
 &=-f_p(\xi_0,\ldots,\xi_{M-2})
 =-Y_0.
 \end{aligned}
\]
Consequently,
\begin{equation*}
    \Prob(Y_M=-Y_0)=1.
\end{equation*}

If all $M$ successive pairs $(Y_j,Y_{j+1})$, for
$j=0,\ldots,M-1$, disagreed, the outputs would alternate
at every step. Since $M$ is even, this would give
$Y_M=(-1)^M Y_0=Y_0$. Thus, whenever $Y_M=-Y_0$,
at least one auxiliary edge must be uncut. Consequently,
the number of cut auxiliary edges satisfies
\begin{equation}
 S:=\sum_{j=0}^{M-1}\1\{Y_j\ne Y_{j+1}\},
 \qquad
 \Prob(S\le M-1)=1.
\end{equation}

We now compare an auxiliary edge with an actual cycle edge.
For $0\le j<M$, the combined input to $(Y_j,Y_{j+1})$
consists of $M$ consecutive seeds. After reaching the end
of the initial block, these continue through negated seeds
from its beginning:
\begin{equation*}
    (\xi_j,\ldots,\xi_{j+M-1})=
 (\xi_j,\ldots,\xi_{M-1},
  -\xi_0,\ldots,-\xi_{j-1}),
\end{equation*}
where the negated part is empty when $j=0$.
Each base seed appears exactly once, possibly with its sign
reversed. The entries therefore remain independent, and
symmetry of $\mu$ ensures that each still has distribution
$\mu$. Thus this input has exactly the same joint
distribution as the $M$ independent seeds seen by an actual
cycle edge. In both cases, the endpoint outputs are obtained
by applying $f_p$ to the first and last $M-1$ entries.
Their disagreement probabilities therefore agree:
\[
 \Prob(Y_j\ne Y_{j+1})=\alpha_p(f_p).
\]
By linearity of expectation,
\begin{equation}
 M\alpha_p(f_p)
 =\sum_{j=0}^{M-1}\Prob(Y_j\ne Y_{j+1})
 =\E S
 \le M-1.
 \label{eq:odd-proof}
\end{equation}
Dividing by $M$ gives
\[
 \alpha_p(f_p)\le\frac{M-1}{M}
 =\frac{2p+1}{2p+2}.
\]
Since every actual cycle edge has this cut probability,
the expected cut fraction satisfies the same bound.
Taking $\mu$ uniform on $[-1,1]$ proves the stated theorem.
\end{proof}

Oddness enters the proof only through the relation $Y_M=-Y_0$. Appendix~\ref{app:approxodd} uses the same auxiliary sequence for rules that
violate oddness with some probability, and that probability then appears as a
correction to the bound.

\subsection{Saturation by the Cosine-Weighted Rule}
\label{app:linear}

Theorem~\ref{thm:symmetric} shows that at least one of the
$M=2p+2$ auxiliary edges must remain uncut. We now show that
the cosine-weighted rule leaves exactly one uncut and
therefore attains the bound.

The proof has three steps. First, we write the score of the cosine rule as the
real part of a complex sum $W_j$ over $M$ consecutive seeds. Second, we show that shifting the window by one vertex rotates this sum by a fixed angle, so along the anti-periodic sequence the scores trace out a cosine with random amplitude and phase. Third, this cosine passes through exactly one zero during the $M$ shifts, so relative to perfect alternation the output changes sign at exactly one step. That step is the single uncut edge.

\begin{proof}[Proof of Proposition~\ref{prop:linear}]
Set $M=2p+2$, $\vartheta_0=\pi/M$, and
$\omega=\pi-\vartheta_0$. Since $r$ is an integer,
$\cos(r\pi-r\vartheta_0)=(-1)^r\cos(r\vartheta_0)$.
Thus the coefficients in Eq.~\eqref{eq:linear} satisfy
\begin{equation}
 a_r=(-1)^r\cos(r\vartheta_0)=\cos(r\omega),
 \qquad -p\le r\le p.
\end{equation}
As in the proof of Theorem~\ref{thm:symmetric}, draw
$\xi_0,\ldots,\xi_{M-1}$ independently and uniformly from
$[-1,1]$ and extend them by $\xi_{j+M}=-\xi_j$ as in
Eq.~\eqref{eq:twist}. On this auxiliary sequence, the
cosine rule assigns vertex $j$ the score and output
\[
 L_j=\sum_{r=-p}^{p}a_r\xi_{j+r},
 \qquad
 Y_j=\sgn(L_j).
\]

To track how $L_j$ changes when the window shifts, we write
it as the real part of a complex sum. Define
\begin{equation}
 W_j=\sum_{r=-p}^{p+1}\xi_{j+r}e^{ir\omega}.
 \label{eq:complex}
\end{equation}
The extra term at $r=p+1$ gives the sum exactly $M$ terms,
matching the length of the anti-periodic block. Its real
part vanishes because
\[
 (p+1)\omega
 =(p+1)\pi-\frac{(p+1)\pi}{2p+2}
 =(p+1)\pi-\frac{\pi}{2}
 =p\pi+\frac{\pi}{2}.
\]
This is an odd multiple of $\pi/2$, so
\[
 \cos((p+1)\omega)
 =\cos\left(p\pi+\frac{\pi}{2}\right)
 =(-1)^p\cos\frac{\pi}{2}
 =0.
\]
The real part of $W_j$ is therefore precisely the original
radius-$p$ score,
\[
 \operatorname{Re}(W_j)
 =\sum_{r=-p}^{p}\xi_{j+r}\cos(r\omega)
 =L_j.
\]

We now shift the window by one vertex. Setting $s=r+1$
gives $r=s-1$, and the limits $r=-p,\ldots,p+1$ become
$s=-p+1,\ldots,p+2$. Hence
\[
 \begin{aligned}
 W_{j+1}
 &=\sum_{r=-p}^{p+1}\xi_{j+1+r}e^{ir\omega}\\
 &=\sum_{s=-p+1}^{p+2}\xi_{j+s}e^{i(s-1)\omega}\\
 &=e^{-i\omega}\sum_{s=-p+1}^{p+2}\xi_{j+s}e^{is\omega}\\
 &=e^{-i\omega}\left[
     W_j-\xi_{j-p}e^{-ip\omega}
        +\xi_{j+p+2}e^{i(p+2)\omega}
   \right].
 \end{aligned}
\]
The last line writes the shifted sum as $W_j$ with its first
term removed and a new final term added. These two terms are
equal. Indeed, $j+p+2=(j-p)+M$, so
$\xi_{j+p+2}=-\xi_{j-p}$ by Eq.~\eqref{eq:twist}. Also,
$M\omega=(M-1)\pi$ with $M-1$ odd, so $e^{iM\omega}=-1$.
Therefore
\[
 \begin{aligned}
 \xi_{j+p+2}e^{i(p+2)\omega}
 &=(-\xi_{j-p})e^{-ip\omega}e^{iM\omega}\\
 &=\xi_{j-p}e^{-ip\omega}.
 \end{aligned}
\]
The subtracted and added terms cancel, leaving the rotation
identity
\begin{equation}
 W_{j+1}=e^{-i\omega}W_j.
 \label{eq:rotation}
\end{equation}

Before taking signs, consider the possibility of a zero score.
Each entry in the window for $L_j$ comes from a different
independent base seed, possibly negated. The central seed
$\xi_j$ is therefore uniform and independent of the other
$2p$ seeds in its window. Since $a_0=1$, conditioning on
those other seeds gives $L_j=\xi_j+c$ for a fixed number
$c$. A uniform seed equals $-c$ with probability zero, so
$\Prob(L_j=0)=0$. Since only finitely many scores are
involved, $L_0,\ldots,L_M$ are all nonzero with probability
one.

Fix any choice of the base seeds for which these scores are
nonzero. Since $\operatorname{Re}(W_0)=L_0\ne0$, we can
write the initial sum in polar form as
\[
 W_0=\sum_{r=-p}^{p+1}\xi_r e^{ir\omega}
    =R e^{i\phi},
 \qquad R=|W_0|>0,\quad \phi=\arg(W_0).
\]
The sampled seeds determine both the magnitude $R$ and the
starting angle $\phi$. By Eq.~\eqref{eq:rotation}, each
shift rotates this same complex number through a further
angle $-\omega$, giving $W_j=e^{-ij\omega}W_0$. Taking
its real part gives a second expression for the score:
\[
 \begin{aligned}
 L_j
 &=\sum_{r=-p}^{p}a_r\xi_{j+r}
   =\operatorname{Re}\!\left(e^{-ij\omega}W_0\right)\\
 &=R\cos(\phi-j\omega)\\
 &=R\cos(\phi+j\vartheta_0-j\pi)
   =R(-1)^j\cos(\phi+j\vartheta_0).
 \end{aligned}
\]
The positive magnitude $R$ drops out when we take the sign.
Since $\sgn(-x)=-\sgn(x)$ for $x\ne0$, we obtain
\begin{equation}
 Y_j
 =\sgn\!\left(\operatorname{Re}(e^{-ij\omega}W_0)\right)
 =(-1)^j\,\sgn\!\left(\cos(\phi+j\vartheta_0)\right).
 \label{eq:halfturn}
\end{equation}

As $j$ increases from $0$ to $M$, the sampled angles run
from $\phi$ to $\phi+M\vartheta_0=\phi+\pi$. Successive
zeros of cosine are $\pi$ apart. Since none of the sampled
angles is a zero, exactly one zero lies in this interval,
strictly between two successive samples. At that step, both
the cosine sign and $(-1)^j$ reverse, so their product stays
the same and the edge is uncut. At each of the other $M-1$
steps, only $(-1)^j$ reverses, so the edge is cut. Thus,
with probability one,
\begin{equation}
 \sum_{j=0}^{M-1}\1\{Y_j\ne Y_{j+1}\}=M-1.
 \label{eq:linear-saturation}
\end{equation}

Finally, the two scores at an auxiliary edge use the $M$
consecutive seeds $\xi_{j-p},\ldots,\xi_{j+p+1}$. As in
the proof of Theorem~\ref{thm:symmetric}, this block
contains each base seed exactly once, possibly negated.
By symmetry of the uniform law, it has the same joint
distribution as the $M$ independent seeds seen by an edge
of $C_n$ when $n\ge M$. Applying the cosine rule to the
same two overlapping windows therefore gives
$\Prob(Y_j\ne Y_{j+1})=\alpha_p(f_p^{\mathrm{lin}})$.
Taking expectations in Eq.~\eqref{eq:linear-saturation}
yields
\begin{equation}
 M\alpha_p(f_p^{\mathrm{lin}})
 =\E\!\left[\sum_{j=0}^{M-1}\1\{Y_j\ne Y_{j+1}\}\right]
 =M-1.
\end{equation}
Dividing by $M=2p+2$ gives
$\alpha_p(f_p^{\mathrm{lin}})=(2p+1)/(2p+2)$.
By Eq.~\eqref{eq:cycle}, this is the expected cut fraction
on every cycle with $n\ge2p+2$, proving
Eq.~\eqref{eq:linear-value}.
\end{proof}

The sign count holds for every phase $\phi$ avoiding zero
scores, so no uniformity of the phase is assumed.
The proof also applies to any symmetric atomless seed law,
meaning one that assigns probability zero to every
individual value. Symmetry preserves each edge's input
distribution, and atomlessness excludes zero scores by
the same conditioning argument.

The cosine rule attains the bound through a computation along the whole
auxiliary sequence. The largest-magnitude rule attains it more directly, by
asking which of the $2p+2$ seeds at an edge is selected as the reference.

\subsection{Saturation by the Largest-Magnitude Rule}
\label{app:anchor}

Under the rule in Eq.~\eqref{eq:anchor}, each vertex takes the sign
of the seed of largest magnitude in its window and reverses that
sign if the seed is in an odd position, counting from $0$ on the
left. If several seeds tie for largest magnitude, we assign spin
$+1$.

\begin{proof}[Proof of Proposition~\ref{prop:anchor}]
Set $M=2p+2$ and consider the edge between vertices $p$ and $p+1$.
The windows at its two endpoints are
\[
 (\sigma_0,\ldots,\sigma_{M-2})
 \qquad\text{and}\qquad
 (\sigma_1,\ldots,\sigma_{M-1}).
\]
Since $n\ge M$, the $M$ seeds come from distinct vertices and are
independent uniform draws from $[-1,1]$. Their magnitudes are all
distinct with probability one. Let $J$ be the index of the largest
magnitude among these $M$ seeds. Each index is equally likely to
be $J$.

If $1\le J\le M-2$, both vertices select $\sigma_J$. Its position
is $J$ in the first window and $J-1$ in the second. These positions
have opposite parity, so one vertex returns $\sgn(\sigma_J)$ and
the other returns $-\sgn(\sigma_J)$. The edge is therefore cut.

If $J=0$, the first vertex selects $\sigma_0$, and the second
vertex does not see it. Given $|\sigma_0|$ and all the other
seeds, either sign of $\sigma_0$ is equally likely. Switching
its sign preserves the choice of seed and flips only the first
spin. Exactly one of the two signs therefore leaves the edge
uncut. The same argument applies when $J=M-1$, with the roles
of the two vertices exchanged.

Thus the edge can be uncut only when $J$ is one of the two
outermost positions, and then it is uncut with probability $1/2$.
It follows that
\begin{equation}
 \alpha_p(f_p^\star)
 =1-\frac{2}{M}\cdot\frac12
 =\frac{M-1}{M}
 =\frac{2p+1}{2p+2}.
 \label{eq:anchor-count}
\end{equation}
Every edge has the same cut probability, so Eq.~\eqref{eq:cycle}
gives this value for the expected cut fraction on $C_n$.

To check the symmetries, suppose the selected seed is at position
$\kappa$. Reflecting the window moves that seed to $2p-\kappa$,
which has the same parity as $\kappa$. The output is therefore
unchanged, and a tie gives $+1$ in either order. Hence the rule
is reflection invariant on every input. Negating all the seeds
preserves the selected position and reverses its sign whenever
the largest magnitude is unique and nonzero. This event has
probability one, giving the stated spin-flip oddness.
\end{proof}

The same calculation applies to independent seeds drawn from any
common symmetric atomless law. Their magnitudes are distinct with
probability one, and either sign of a seed is equally likely given
its magnitude.

In Appendix~\ref{app:hastings}, we return to the cosine-weighted
rule and show how to build its weighted sum through successive
nearest-neighbour updates.

\section{Implementing the Cosine Rule with Hastings's Local Updates}
\label{app:hastings}

Hastings's local tensor algorithms~\cite{Hastings2019} are a simple family of
classical local algorithms. Each vertex starts from a random real score and,
for a bounded number of rounds, updates its score using the scores of its
neighbours. At the end, each vertex outputs the sign of its score. The name
comes from the update, which contracts the tensor of couplings with the vector
of scores; for MaxCut this tensor is, up to sign, the adjacency matrix. The
family contains the threshold algorithm of Hirvonen \emph{et
al.}~\cite{Hirvonen2017} and simulated annealing, and a single step of it
outperforms level-one QAOA on triangle-free graphs of every degree
$d>2$~\cite{Hastings2019,ThompsonParekhMarwaha2022}. On the ring, where $d=2$,
Hastings reports that the two tie at level one, both cutting a fraction $3/4$ of
the edges. Does this tie persist at higher depth?

To see why the neighbours enter the update, consider the cut objective
$\Cut_G(x)$ in Eq.~\eqref{eq:cut-general}. If vertex $j$ changes its label from
$+1$ to $-1$, it gains one cut edge for each $+1$ neighbour and loses one for
each $-1$ neighbour. The net gain is $(Ax)_j$, the sum of the neighbours'
labels, where $A$ is the adjacency matrix of $G$. Hastings calls this the
\emph{force} on vertex $j$. Each vertex starts with a score
$\sigma_j^{(0)}=\sigma_j$, where the seeds are independent draws from a common
distribution. Hastings considers uniform seeds on $\{-1,+1\}$ or on $[-1,1]$;
we use the latter, which is the seed law of our model. Write $\sigma^{(t)}$ for
the vector of scores after $t$ rounds. In round $t$, vertex $j$ receives its
neighbours' current scores, forms their sum $(A\sigma^{(t-1)})_j$, and all
vertices update simultaneously according to
\[
 \sigma_j^{(t)}
 =g_t\!\left(\sigma_j^{(t-1)}
       -\theta_t(A\sigma^{(t-1)})_j\right),
 \qquad t=1,\ldots,p.
\]
For $\theta_t>0$, a positive neighbour sum lowers the input to $g_t$ at $j$, so
each vertex is pushed to disagree with its neighbours' scores, which is what a
cut rewards. The parameter $\theta_t$ and the scalar function $g_t$ are common to
all vertices. Hastings allows a general $g_t$, which may also use independent
randomness at each vertex, but we need only the linear case $g_t(x)=x$. After
$p$ rounds each vertex assigns the final label $X_j=\sgn(\sigma_j^{(p)})$. Since
information travels at most one edge per round, this decision has radius at
most $p$, so it is a rule of the form in Eq.~\eqref{eq:block}.

On the ring, the cosine rule of Eq.~\eqref{eq:linear} already matches level-$p$
QAOA by assigning a weight to each seed in a radius-$p$ window. Can $p$ linear
rounds, with $g_t(x)=x$, generate those weights when each vertex sends just its
current score to its two neighbours?

\subsection{Adjacency Polynomials for the Hastings and Cosine Rules}

We first check the smallest case. At $p=1$, the cosine score in
Eq.~\eqref{eq:linear} is
\[
 L_j=\sigma_j-\frac{\sigma_{j-1}+\sigma_{j+1}}{\sqrt{2}},
\]
and one linear Hastings update with $\theta_1=1/\sqrt{2}$ gives exactly this
score at every vertex, so the two rules coincide at level one. For larger $p$,
the relation is less direct, but both rules are built from the same two
operations: forming linear combinations of seeds and summing over neighbours.
We can therefore compare them by writing each score vector as a polynomial in
the adjacency matrix of the cycle applied to the seeds. Composing Hastings
rounds multiplies factors of the form $1-\theta_tA$, and the cosine score is
also a polynomial in $A$ because its weights are symmetric about the vertex.

Let $p\ge1$ and $n\ge2p+2$, and write $A$ for the adjacency matrix of $C_n$,
so that $(A\sigma)_j=\sigma_{j-1}+\sigma_{j+1}$ with indices taken modulo $n$.
We use the linear updates $g_t(x)=x$ with independent uniform seeds
$\sigma^{(0)}=\sigma$ on $[-1,1]$. For real parameters
$\bm\theta=(\theta_1,\ldots,\theta_p)$, the updates and final labels are
\begin{equation}
 \sigma^{(t)}=(I-\theta_t A)\sigma^{(t-1)},\quad t=1,\ldots,p,
 \qquad X_j=\sgn\!\bigl(\sigma_j^{(p)}\bigr).
 \label{eq:hastings}
\end{equation}
Composing the $p$ rounds gives $\sigma^{(p)}=q_{\bm\theta}(A)\sigma$ with
$q_{\bm\theta}(\lambda)=\prod_{t=1}^{p}(1-\theta_t\lambda)$, a polynomial of
degree at most $p$ whose roots are the numbers $1/\theta_t$. The cosine scores
are likewise $L=q_p^\star(A)\sigma$ for a polynomial $q_p^\star$ of degree $p$,
which we compute from the cosine weights below. The following lemma shows that
comparing the two rules reduces to comparing these two polynomials: if they are
proportional, the rules cut the same edges. Along the way, it also shows that
every finite schedule defines a spin-flip-odd rule, so
Theorem~\ref{thm:symmetric} caps its cut fraction at $\aqaoa$.

\begin{lemma}
\label{lem:score-polynomials}
Let $L$ be the vector of cosine scores in Eq.~\eqref{eq:linear}
before taking signs. For every seed vector $\sigma$,
\[
 \sigma^{(p)}=q_{\bm\theta}(A)\sigma,
 \qquad
 L=q_p^\star(A)\sigma.
\]
The update parameters determine $q_{\bm\theta}$ in
Eq.~\eqref{eq:product}, and the cosine weights determine
$q_p^\star$ in Eq.~\eqref{eq:chebyshev}. If $q_{\bm\theta}$ is
a nonzero multiple of $q_p^\star$, the two rules applied to the
same random seeds cut the same edges with probability one.
\end{lemma}

The proof has three steps. Composing the update rounds expresses the Hastings
scores as a polynomial in $A$, and the same step shows that every finite
schedule defines a spin-flip-odd rule. We then diagonalise the cycle with its
Fourier modes to find the polynomial $q_p^\star$ that produces the cosine
scores. Finally, we compare the two polynomials: proportional polynomials give
proportional scores, and hence the same cut.

\begin{proof}
To record the product of the update matrices, let $\lambda$ be a
real scalar variable. For a polynomial
$q(\lambda)=c_0+c_1\lambda+\cdots+c_d\lambda^d$, evaluating it
at $A$ gives the matrix
\[
 q(A)=c_0I+c_1A+\cdots+c_dA^d.
\]
In particular, evaluating $1-\theta_t\lambda$ at $A$ gives the
update matrix $I-\theta_t A$. Composing the $p$ rounds gives
\begin{equation}
 \begin{aligned}
 q_{\bm\theta}(\lambda)
   &=\prod_{t=1}^{p}(1-\theta_t\lambda),\\
 \sigma^{(p)}
   &=(I-\theta_p A)\cdots(I-\theta_1 A)\sigma\\
   &=q_{\bm\theta}(A)\sigma.
 \end{aligned}
 \label{eq:product}
\end{equation}
The factors commute because they are all polynomials in $A$.

Write $\alpha_p(q)$ for the expected cut fraction obtained by
taking the signs of $q(A)\sigma$. Each round uses only the
current scores at a vertex and its two neighbours, so after $p$
rounds every vertex applies the same radius-$p$ rule. For any
finite choice of parameters, $q_{\bm\theta}(0)=1$. Thus
$q_{\bm\theta}$ is a nonzero polynomial of degree at most $p$,
and each score vanishes with probability zero.\footnote{If $q$
has degree $d\le p$ and leading coefficient $c_d\ne0$, the seed
$\sigma_{j+d}$ enters $(q(A)\sigma)_j$ with coefficient $c_d$.
Indeed, $(A^m)_{j,j+d}$ counts walks of length $m$ from $j$ to
$j+d$. Since $n>2d$, the only such walk of at most $d$ steps
takes $d$ steps to the right. Conditional on the other seeds,
the score is $c_d\sigma_{j+d}$ plus a constant.}
Negating the seeds negates each score by linearity. Since zero
scores have probability zero, the resulting sign rule is odd for
almost every input window. Theorem~\ref{thm:symmetric} therefore
gives
\[
 \alpha_p(q_{\bm\theta})\le\aqaoa.
\]

Proposition~\ref{prop:linear} shows that the cosine rule attains
this bound. With $\vartheta_0=\pi/(2p+2)$, its score at vertex
$j$ is
\[
 L_j=\sum_{r=-p}^{p}a_r\sigma_{j+r},
 \qquad a_r=(-1)^r\cos(r\vartheta_0).
\]
To find the polynomial that produces these scores, we use the
Fourier modes of the cycle. A shift acts on each mode by
multiplication by a scalar, so we can see directly how both the
adjacency matrix and the cosine weights act on it. The modes have
entries
\[
 v_j^{(k)}=e^{ij\varphi_k},\qquad
 \varphi_k=\frac{2\pi k}{n},\qquad k=0,\ldots,n-1.
\]
A shift by $r$ vertices gives
$v_{j+r}^{(k)}=e^{ir\varphi_k}v_j^{(k)}$. Hence
\[
 \begin{aligned}
 (Av^{(k)})_j
 &=v_{j-1}^{(k)}+v_{j+1}^{(k)}\\
 &=\bigl(e^{-i\varphi_k}+e^{i\varphi_k}\bigr)v_j^{(k)}\\
 &=(2\cos\varphi_k)v_j^{(k)}.
 \end{aligned}
\]
Thus $v^{(k)}$ is an eigenvector of $A$ with eigenvalue
$2\cos\varphi_k$. Each power $A^m$ multiplies this mode by
$(2\cos\varphi_k)^m$, so for any polynomial $q$,
\[
 q(A)v^{(k)}=q(2\cos\varphi_k)v^{(k)}.
\]

Now apply the cosine weights to the same mode. At vertex $j$,
the weighted sum is
\[
 \begin{aligned}
 \sum_{r=-p}^{p}a_r v_{j+r}^{(k)}
 &=\sum_{r=-p}^{p}a_r e^{i(j+r)\varphi_k}\\
 &=v_j^{(k)}\sum_{r=-p}^{p}a_r e^{ir\varphi_k}.
 \end{aligned}
\]
The scalar multiplying $v_j^{(k)}$ is the Fourier multiplier
$Q_p(\varphi_k)$. We can write this sum for any real angle
$\vartheta$. The central term has weight $a_0=1$, and the
remaining terms pair up because $a_{-r}=a_r$. Thus
\[
 \begin{aligned}
 Q_p(\vartheta)
 &=\sum_{r=-p}^{p}a_r e^{ir\vartheta}\\
 &=1+\sum_{r=1}^{p}a_r
        \bigl(e^{ir\vartheta}+e^{-ir\vartheta}\bigr)\\
 &=1+2\sum_{r=1}^{p}a_r\cos(r\vartheta).
 \end{aligned}
\]

We want to express this same multiplier in terms of the adjacency
eigenvalue $\lambda=2\cos\vartheta$. The Chebyshev polynomial
$T_r$ of the first kind satisfies
\[
 T_r(\lambda/2)=T_r(\cos\vartheta)=\cos(r\vartheta).
\]
Substituting into the last sum gives the polynomial determined by
the cosine weights,
\begin{equation}
 q_p^\star(\lambda)=1+2\sum_{r=1}^{p}a_rT_r(\lambda/2).
 \label{eq:chebyshev}
\end{equation}
Thus $Q_p$ gives the multiplier as a function of the angle, and
$q_p^\star$ gives it as a polynomial in the eigenvalue. For every
real $\vartheta$,
\begin{equation}
 q_p^\star(2\cos\vartheta)=Q_p(\vartheta).
\end{equation}

We can now check what $q_p^\star(A)$ does to the seeds. On a
single Fourier mode,
\[
 q_p^\star(A)v^{(k)}
 =q_p^\star(2\cos\varphi_k)v^{(k)}
 =Q_p(\varphi_k)v^{(k)}.
\]
The first equality uses the eigenvalue of $A$ on this mode.
The second gives exactly the multiplier we obtained by applying
the cosine weights. Since the Fourier modes form a basis, we can
write any seed vector as $\sigma=\sum_{k=0}^{n-1}b_kv^{(k)}$.
Both score calculations are linear, so summing the contributions
of the modes gives
\[
 q_p^\star(A)\sigma
 =\sum_{k=0}^{n-1}b_k Q_p(\varphi_k)v^{(k)}
 =L.
\]

Equation~\eqref{eq:product} gave the Hastings scores as
$q_{\bm\theta}(A)\sigma$. If the parameters make $q_{\bm\theta}$
a nonzero multiple of $q_p^\star$, every Hastings score is that
same multiple of the corresponding cosine score. Since $a_0=1$,
conditioning on the other seeds leaves $L_j$ equal to $\sigma_j$
plus a constant. Thus all $n$ cosine scores are nonzero with
probability one. On this event a positive multiple preserves every
label, and a negative multiple reverses them all together. In
either case, the same edges are cut.
\end{proof}

The cosine weights fix the target polynomial $q_p^\star$, while
each Hastings round lets us choose one factor $1-\theta_t\lambda$
of $q_{\bm\theta}$. To give this factor a prescribed nonzero
root $\lambda_t$, we choose its parameter so that
\[
 1-\theta_t\lambda_t=0,
 \qquad\text{which gives}\qquad
 \theta_t=\frac{1}{\lambda_t}.
\]
We therefore need the roots of the polynomial determined by the
cosine weights.

\begin{lemma}
\label{lem:roots}
The polynomial $q_p^\star$ has degree $p$ and its $p$ distinct real
roots are
\begin{equation}
 \lambda_t=2\cos\!\left(\frac{(2t-1)\pi}{2p+2}\right),
 \qquad t=1,\ldots,p.
 \label{eq:roots}
\end{equation}
\end{lemma}

\begin{proof}[Proof of Lemma~\ref{lem:roots}]
Since $p\vartheta_0=\pi/2-\vartheta_0$, the outermost weight is
$a_p=(-1)^p\cos(p\vartheta_0)=(-1)^p\sin\vartheta_0\ne0$.
Thus $2a_pT_p(\lambda/2)$ is the only term of degree $p$ in
Eq.~\eqref{eq:chebyshev}, and $q_p^\star$ has degree $p$.

We find the roots using $Q_p(\vartheta)=q_p^\star(2\cos\vartheta)$.
The weights $a_r=(-1)^r\cos(r\vartheta_0)$ extend to
$a_{-(p+1)}=a_{p+1}=0$ since $(p+1)\vartheta_0=\pi/2$.
For $-p\le s\le p$, the cosine addition formula gives
\[
 \begin{aligned}
 a_{s-1}+a_{s+1}
 &=(-1)^{s+1}\bigl[\cos((s-1)\vartheta_0)
                   +\cos((s+1)\vartheta_0)\bigr]\\
 &=-2\cos\vartheta_0\,a_s.
 \end{aligned}
\]

To bring these two neighbouring weights together in
$Q_p(\vartheta)=\sum_{r=-p}^{p}a_re^{ir\vartheta}$, multiply by
$2\cos\vartheta=e^{i\vartheta}+e^{-i\vartheta}$. The first
exponential shifts each index up by one and the second shifts it
down by one. Collecting terms gives
\[
 \begin{aligned}
 2\cos\vartheta\,Q_p(\vartheta)
 &=\sum_{s=-p}^{p}(a_{s-1}+a_{s+1})e^{is\vartheta}
   +a_{-p}e^{-i(p+1)\vartheta}+a_pe^{i(p+1)\vartheta}\\
 &=-2\cos\vartheta_0\,Q_p(\vartheta)
   +2a_p\cos((p+1)\vartheta).
 \end{aligned}
\]
In the second line, the recurrence gives the first term, and
$a_{-p}=a_p$ lets us combine the two endpoint terms into a cosine.
Collecting the $Q_p$ terms, dividing by two and substituting for
$a_p$ yields
\begin{equation}
 (\cos\vartheta+\cos\vartheta_0)Q_p(\vartheta)
 =(-1)^p\sin\vartheta_0\cos((p+1)\vartheta).
 \label{eq:telescoping}
\end{equation}

The right-hand side vanishes at the $p+1$ angles
\[
 \vartheta_t=(2t-1)\vartheta_0,\qquad t=1,\ldots,p+1,
\]
because $(p+1)\vartheta_t=(2t-1)\pi/2$. In $(0,\pi)$, the
factor $\cos\vartheta+\cos\vartheta_0$ vanishes only at the last
angle, $\vartheta_{p+1}=\pi-\vartheta_0$. At the first $p$ angles,
Eq.~\eqref{eq:telescoping} therefore gives
\[
 q_p^\star(2\cos\vartheta_t)=Q_p(\vartheta_t)=0,
 \qquad t=1,\ldots,p.
\]
Cosine is strictly decreasing on $(0,\pi)$, so the values
$2\cos\vartheta_t$ are distinct. Since $q_p^\star$ has degree $p$,
Eq.~\eqref{eq:roots} accounts for all its roots.
\end{proof}

\subsection{Choosing the Update Parameters at Odd and Even Depth}

Lemma~\ref{lem:roots} now gives a finite parameter for each
nonzero root. In Eq.~\eqref{eq:roots}, a root is zero precisely
when its angle is $\pi/2$, or equivalently when $2t-1=p+1$.
At odd depth this never happens, so the roots determine all $p$
rounds. At even depth the nonzero roots still determine $p-1$
rounds. Every finite update factor $1-\theta_t\lambda$ equals one at
zero, so the remaining round needs separate treatment. We compare
using the negative neighbour sum directly with approaching it by
increasing the parameter of an ordinary round.

\begin{proposition}
\label{prop:schedules}
Let $p\ge1$ and $n\ge2p+2$ be integers. Consider the linear
Hastings updates~\eqref{eq:hastings} on $C_n$ with independent
uniform seeds on $[-1,1]$. For odd $p$, the parameters
\begin{equation}
 \theta_t^\star=\frac{1}{\lambda_t}
 =\frac{1}{2\cos\!\left(\dfrac{(2t-1)\pi}{2p+2}\right)},
 \qquad t=1,\ldots,p,
 \label{eq:odd-schedule}
\end{equation}
reproduce the cosine scores up to a common nonzero factor and
attain the expected cut fraction $\aqaoa$.

For even $p$, let $t_0=(p+2)/2$. Set $\theta_t=1/\lambda_t$
for $t\ne t_0$ and $\theta_{t_0}=T>0$. The resulting polynomial
\begin{equation}
 q_T(\lambda)=(1-T\lambda)
 \prod_{\substack{1\le t\le p\\t\ne t_0}}
 \left(1-\frac{\lambda}{\lambda_t}\right)
 \label{eq:even-schedule}
\end{equation}
satisfies $\alpha_p(q_T)\to\aqaoa$ as $T\to\infty$. If round
$t_0$ instead uses only the negative neighbour sum,
$\sigma^{(t_0)}=-A\sigma^{(t_0-1)}$, the resulting polynomial
is proportional to $q_p^\star$ and the expected cut fraction is
exactly $\aqaoa$.

In both cases the rounds may be performed in any order. Over
all finite schedules of the form~\eqref{eq:hastings}, the
supremum is
\begin{equation}
 \sup_{\bm\theta\in\R^p}\alpha_p(q_{\bm\theta})
 =\aqaoa=\frac{2p+1}{2p+2}.
 \label{eq:hastings-opt}
\end{equation}
\end{proposition}

\begin{proof}
Suppose first that $p$ is odd. All the roots in Lemma~\ref{lem:roots}
are nonzero, so we can take $\theta_t^\star=1/\lambda_t$ in
Eq.~\eqref{eq:product}. The Hastings polynomial becomes
\begin{equation}
 q_{\bm\theta^\star}(\lambda)
 =\prod_{t=1}^{p}\left(1-\frac{\lambda}{\lambda_t}\right).
 \label{eq:odd-factorisation}
\end{equation}
The $t$th factor vanishes at $\lambda=\lambda_t$. Thus
$q_{\bm\theta^\star}$ and $q_p^\star$ have degree $p$ and the
same $p$ distinct roots, so they differ by a nonzero constant
factor. The same factor relates the Hastings scores
$q_{\bm\theta^\star}(A)\sigma$ to the cosine scores $L=q_p^\star(A)\sigma$.

At any depth, the central weight $a_0=1$ means that, conditional on
the other seeds, $L_j$ is the uniform seed $\sigma_j$ plus a constant.
Hence all $n$ cosine scores are nonzero almost surely. A common
positive factor preserves all labels, and a negative factor reverses
both labels on every edge. The odd-depth schedule therefore gives
the same cut as the cosine rule and attains $\aqaoa$ by
Proposition~\ref{prop:linear}.

Now suppose that $p$ is even, so $\lambda_{t_0}=0$ for
$t_0=(p+2)/2$. For each of the $p-1$ nonzero roots, take
$\theta_t=1/\lambda_t$ as before. These rounds give the polynomial
\[
 R(\lambda)=\prod_{t\ne t_0}
 \left(1-\frac{\lambda}{\lambda_t}\right).
\]
Every factor equals one at $\lambda=0$, so $R(0)=1$.
Multiplying $R(\lambda)$ by $\lambda$ supplies the remaining
root at zero and preserves the other $p-1$ roots. Thus
$\lambda R(\lambda)$ and $q_p^\star$ have degree $p$ and the
same $p$ distinct roots, so they are proportional.

Let $u=R(A)\sigma$ be the scores after these $p-1$ rounds.
We may take them first because all the round matrices are
polynomials in $A$ and commute. A final negative neighbour sum
sends $u$ to $-Au=-A R(A)\sigma$. The full schedule therefore
has polynomial $-\lambda R(\lambda)$, a nonzero multiple of
$q_p^\star$, and gives the cosine cut exactly.

An ordinary final round with parameter $T>0$ supplies the factor
\[
 1-T\lambda=-T\left(\lambda-\frac1T\right).
\]
Its root $1/T$ approaches zero as $T$ grows. Dividing this factor
by $T$ gives $1/T-\lambda$, which tends to $-\lambda$. The same
positive rescaling preserves all signs of the final scores and gives
\begin{equation}
 \frac{q_T(A)\sigma}{T}
 =\frac{u-TAu}{T}
 =\frac{u}{T}-Au \longrightarrow -Au .
 \label{eq:score-convergence}
\end{equation}
Almost surely every entry of $-Au$ is nonzero. For such a seed
draw, $|u_j|/T<|(Au)_j|$ eventually holds at every vertex, since
there are only finitely many vertices. The signs then agree with
those of $-Au$. The cut fraction lies in $[0,1]$, so bounded
convergence gives
\begin{equation}
 \lim_{T\to\infty}\alpha_p(q_T)
 =\alpha_p(f_p^{\mathrm{lin}})=\aqaoa .
 \label{eq:even-cut-limit}
\end{equation}

Every finite schedule defines a radius-$p$ rule that is odd almost
everywhere, as shown in the preceding subsection. Theorem~\ref{thm:symmetric}
therefore bounds its expected cut fraction by $\aqaoa$. The finite
schedules above attain this bound at odd depth and approach it at
even depth, proving Eq.~\eqref{eq:hastings-opt}.
\end{proof}

At $p=1$, the schedule recovers the single update with
$\theta_1=1/\sqrt{2}$. At $p=2$, the roots are $\sqrt{3}$ and
$0$. One ordinary round with $\theta=1/\sqrt{3}$ followed by
the negative neighbour sum gives
\[
 (-\lambda)\left(1-\frac{\lambda}{\sqrt{3}}\right)
 =\frac{\lambda^2-\sqrt{3}\,\lambda}{\sqrt{3}}
 =\frac{2}{\sqrt{3}}\,q_2^\star(\lambda).
\]

At even depth, the zero root rules out reproducing $q_p^\star$
up to scale with finite parameters in Eq.~\eqref{eq:hastings}.
Whether a different finite choice of parameters attains $\aqaoa$
after sign rounding is a separate question. We next return to
general local rules and examine how the upper bound changes when
spin-flip oddness is relaxed.

\section{The Odd-Cycle Bound and Approximate Spin-Flip Oddness}
\label{app:unrestricted}

How much can a radius-$p$ rule gain over level-$p$ QAOA once
spin-flip oddness is relaxed? To prove the bounds in
Section~\ref{sec:breaking}, we begin with one edge of $C_n$.
For $n\ge2p+2$, its endpoints read the first and last $2p+1$
entries of a block of $2p+2$ independent seeds. If the ordered
block at an edge of an auxiliary sequence has the same joint
distribution, applying $f_p$ to the two windows gives the same
cut probability $\alpha_p(f_p)$.

We first use the odd cycle $C_{2p+3}$, on which every spin
assignment leaves at least one edge uncut. This gives the upper
bound $\aub=(2p+2)/(2p+3)$ in Theorem~\ref{thm:upper}. Looking
at three consecutive spins on the same cycle gives a stronger
conclusion. At each fixed radius, the probability of leaving at
least three edges uncut has a positive lower bound common to
all rules. It follows that the supremum over radius-$p$ rules
satisfies $\aunr<\aub$ (Corollary~\ref{cor:strict-odd-cycle}). Finally,
Proposition~\ref{prop:approxodd} bounds an individual rule's
gain over QAOA in terms of how often negating all the seeds in
its window leaves its output unchanged.

\subsection{A Universal Bound from an Auxiliary Odd Cycle}
\label{app:unrestricted-bound}

Suppose we try to alternate spins all the way around an odd cycle.
After an odd number of steps we would reach the starting vertex
with the opposite spin, so at least one edge must be uncut. To
turn this fact into a bound on a rule running on $C_n$, we need
an odd cycle long enough for the two windows at an edge to cover
$2p+2$ distinct seed positions.

\begin{proof}[Proof of Theorem~\ref{thm:upper}]
Let the vertex seeds on $C_n$ be independent with common law
$\mu$, and let $f_p$ be a measurable rule on their radius-$p$
windows. Write $M=2p+2$ and fix an edge $\{u,u+1\}$ of $C_n$,
with indices taken modulo $n$. The two endpoint windows together
span the block $(\sigma_{u-p},\ldots,\sigma_{u+p+1})$. Since
$n\ge M$, these $M$ positions are distinct. Vertex $u$ reads
the first $M-1$ entries and vertex $u+1$ reads the last $M-1$,
so
\begin{equation}
 \alpha_p(f_p)
 =\Prob(X_u\ne X_{u+1})
 =\Prob\!\left(
     f_p(\sigma_{u-p},\ldots,\sigma_{u+p})
     \ne f_p(\sigma_{u-p+1},\ldots,\sigma_{u+p+1})\right).
 \label{eq:unrestricted-edge-law}
\end{equation}

Choose $N=M+1=2p+3$, the smallest odd cycle length for which
the $M$ seed positions at an edge are distinct. On a longer
odd cycle, one uncut edge would account for a smaller fraction
of the edges. Figure~\ref{fig:odd-cycle-obstruction} illustrates
the choice for $p=2$. Draw auxiliary seeds
$\xi_0,\ldots,\xi_{N-1}$ independently from $\mu$ and repeat
them periodically, so $\xi_{j+N}=\xi_j$ for all $j\in\Z$.
Indexing each auxiliary window by its first seed, write
\begin{equation}
 Y_j=f_p(\xi_j,\ldots,\xi_{j+M-2}),\qquad j\in\Z.
 \label{eq:periodic-outputs}
\end{equation}
This is the centred rule at vertex $j+p$ of $C_N$. After $N$
shifts the entire window repeats, so $Y_N=Y_0$.

Let $S=\sum_{j=0}^{N-1}\1\{Y_j\ne Y_{j+1}\}$ count the cut
edges on $C_N$. Going once around the cycle changes the spin
sign once for each cut edge. Hence
\begin{equation}
 Y_N=(-1)^S Y_0,\qquad (-1)^S=Y_0Y_N=1.
 \label{eq:periodic-parity}
\end{equation}
Thus $S$ is even. Since $N$ is odd, every assignment satisfies
\begin{equation}
 S\le N-1.
 \label{eq:periodic-defect}
\end{equation}

To relate this count to $C_n$, consider the spins $(Y_j,Y_{j+1})$
at an auxiliary edge. Their two windows use the block
$(\xi_j,\ldots,\xi_{j+M-1})$. Its $M=N-1$ positions are
distinct modulo $N$, even when the block wraps around the cycle.
It therefore has the same joint law as
$(\sigma_{u-p},\ldots,\sigma_{u+p+1})$. Applying $f_p$ to its first
and last $M-1$ entries, as in Eq.~\eqref{eq:unrestricted-edge-law},
gives
\begin{equation}
 \Prob(Y_j\ne Y_{j+1})=\alpha_p(f_p)
 \qquad (j=0,\ldots,N-1).
 \label{eq:periodic-edge-identity}
\end{equation}
By linearity of expectation and Eq.~\eqref{eq:periodic-defect},
\begin{equation}
 N\alpha_p(f_p)
 =\sum_{j=0}^{N-1}\Prob(Y_j\ne Y_{j+1})
 =\E[S]\le N-1.
\end{equation}
Dividing by $N$ and using Eq.~\eqref{eq:cycle} on $C_n$ gives
\[
 \frac{\E[\Cut(X)]}{n}
 =\alpha_p(f_p)
 \le \frac{N-1}{N}
 =\frac{2p+2}{2p+3}=\aub.
\]
Taking $\mu$ uniform on $[-1,1]$ proves the stated theorem.
\end{proof}

On an even input ring, a perfectly alternating assignment cuts
every edge. The bound still applies because the pair of windows
at an edge has the same joint distribution as on $C_{2p+3}$.
The argument also covers discrete seed laws, since it requires
independent draws at distinct vertices and allows their values
to coincide.

The counting step $S\le N-1$ used only the fact that the
auxiliary cycle is odd. To learn how often $S$ reaches $N-1$,
we can also use the way $f_p$ produces neighbouring spins from
overlapping windows of the same seeds.

\subsection{Why the Unrestricted Optimum Lies Below the Odd-Cycle Bound}
\label{app:strict-odd-cycle}

What would it take for a local rule to reach the bound in
Theorem~\ref{thm:upper}? On the auxiliary cycle $C_{2p+3}$,
the best possible assignment leaves exactly one edge uncut,
as Fig.~\ref{fig:odd-cycle-obstruction}(b) illustrates for
$p=2$. To attain the bound in expectation, a rule would have
to produce such an assignment with probability one. Every draw
that leaves more edges uncut lowers the average, since even the
best draw still leaves one uncut. We therefore ask whether, at
a fixed radius $p$, we can choose rules that make these less
favourable draws arbitrarily rare.

To answer this question, consider three consecutive vertices
of the auxiliary cycle. Whenever their spins agree, the two
edges between them are both uncut. The total number of uncut
edges on an odd cycle is odd, so at least three edges must be
uncut on that draw\footnote{Fix any spin assignment and walk once around the cycle.
The spin changes each time a cut edge is crossed and stays the
same across an uncut edge. Since the walk returns to the starting
vertex with its original spin, the number of changes is even.
The number of uncut edges is therefore the odd total number of
edges minus an even number. Once two edges are known to be uncut,
there must be at least one more.}. This costs the rule at least two cut edges
relative to the best assignment. The following result of Alon
and Feldheim gives a positive lower bound on the probability
that the three spins agree. Crucially, the same lower bound
applies to every rule at radius $p$, so every such rule incurs
a positive loss in expectation.

\medskip
\noindent
\textbf{Sliding-Window Bound of Alon and Feldheim}
\cite[Corollary~1.2]{AlonFeldheim2014}.
Fix a window length $m\ge1$ and a number $\ell\ge1$ of
successive windows. Let $U_0,U_1,\ldots$ be independent
real-valued seeds with a common distribution. For a measurable
function $h$ taking values in $\{-1,+1\}$, write
\[
 Z_j=h(U_j,\ldots,U_{j+m-1}).
\]
There is a constant $c_{m,\ell}>0$, depending only on $m$ and
$\ell$, such that every such $h$ satisfies
\[
 \Prob(Z_0=Z_1=\cdots=Z_{\ell-1})\ge c_{m,\ell}.
\]
Alon and Feldheim write their outputs as bits. We read $0$ as
spin $-1$ and $1$ as spin $+1$. Thus all $\ell$ spins agree
exactly when all $\ell$ bits agree, and their probability bound
applies directly to our spins.

\medskip
\begin{proof}[Proof of Corollary~\ref{cor:strict-odd-cycle}]
Fix $p\ge1$ and a radius-$p$ rule $f_p$. On the auxiliary
cycle of length $N=2p+3$, draw independent uniform seeds
$\xi_0,\ldots,\xi_{N-1}$ as in
Appendix~\ref{app:unrestricted-bound}. Indexing each window
by its first seed, the first three output spins are
\[
 \begin{aligned}
 Y_0 &= f_p(\xi_0,\ldots,\xi_{2p}),\\
 Y_1 &= f_p(\xi_1,\ldots,\xi_{2p+1}),\\
 Y_2 &= f_p(\xi_2,\ldots,\xi_{2p+2}).
 \end{aligned}
\]
Each window starts one position after the preceding one.
Together they use the seeds from $\xi_0$ to $\xi_{2p+2}$,
each drawn at a distinct vertex of $C_N$. These are precisely
three successive windows of length $2p+1$ on a block of
independent seeds. Applying the sliding-window bound with
$m=2p+1$ and $\ell=3$ gives
\[
 \Prob(E)\ge c_p,\qquad
 E=\{Y_0=Y_1=Y_2\},\qquad c_p:=c_{2p+1,3}>0.
\]

We now count uncut edges. As in the proof of
Theorem~\ref{thm:upper}, let $S$ be the number of cut edges
on $C_N$, so that $N-S$ edges are uncut. Each cut edge
reverses the spin, and one circuit returns to the starting
spin. Thus $S$ is even. Since $N$ is odd, the number $N-S$
of uncut edges is odd on every draw.

On $E$, the edge from $Y_0$ to $Y_1$ and the edge from $Y_1$
to $Y_2$ are both uncut. The smallest odd count consistent
with these two uncut edges is three. On the complementary
event, we still have at least one uncut edge. Averaging these
two lower bounds gives
\[
 \begin{aligned}
 \E[N-S]
 &\ge 3\Prob(E)+1\bigl(1-\Prob(E)\bigr)\\
 &=1+2\Prob(E)\\
 &\ge 1+2c_p.
 \end{aligned}
\]

To translate this count back to the original cycle, recall
from Eq.~\eqref{eq:periodic-edge-identity} that each auxiliary
edge is cut with probability $\alpha_p(f_p)$. Summing the
probability of an uncut edge over the $N$ edges gives
\[
 N\bigl(1-\alpha_p(f_p)\bigr)=\E[N-S]\ge1+2c_p.
\]
The same $c_p$ works for every rule at radius $p$. Dividing
by $N$ and taking the supremum over $f_p$ therefore yields
\[
 \begin{aligned}
 \aunr
 &\le 1-\frac{1+2c_p}{2p+3}\\
 &=\aub-\frac{2c_p}{2p+3}<\aub .
 \end{aligned}
\]
\end{proof}

\subsection{How Often Oddness Must Fail to Improve the Cut}
\label{app:approxodd}

Corollary~\ref{cor:strict-odd-cycle} gives a gap below $\aub$
that depends only on the radius. We now fix a rule $f_p$ and
ask how much it can gain over the odd optimum $\aqaoa$ if it
usually reverses its output when the seeds are negated.

On the auxiliary odd cycle, one circuit brings the starting
window $V$ back to itself. To compare $f_p(V)$ with $f_p(-V)$,
we return to the anti-periodic seed sequence from the proof of
Theorem~\ref{thm:symmetric}. Here $2p+2$ one-vertex shifts take
$V$ to $-V$. Cutting every edge along this path would reverse
the spin an even number of times, giving equal endpoint spins.
All $2p+2$ edges can therefore be cut only when
$f_p(-V)=f_p(V)$. Proposition~\ref{prop:approxodd} uses the
probability $\varepsilon_f$ of this event to bound the gain.

\begin{proof}[Proof of Proposition~\ref{prop:approxodd}]
Let the vertex seeds be independent with common law $\mu$
symmetric about zero, and let $f_p$ be a measurable spin-valued
rule on their radius-$p$ windows. The proposition takes $\mu$
uniform on $[-1,1]$. Put $M=2p+2$, draw $\xi_0,\ldots,\xi_{M-1}$
independently from $\mu$, and extend them by
$\xi_{j+M}=-\xi_j$ as in Eq.~\eqref{eq:twist}.
Index each auxiliary window by its first seed and write
\begin{equation}
 Y_j=f_p(\xi_j,\ldots,\xi_{j+M-2}),\qquad
 S=\sum_{j=0}^{M-1}\1\{Y_j\ne Y_{j+1}\}.
 \label{eq:approxodd-auxiliary}
\end{equation}
Thus $S$ counts the edges cut during the $M$ shifts from $Y_0$
to $Y_M$.

Let $V=(\xi_0,\ldots,\xi_{M-2})$ be the starting window.
After $M$ shifts the window is
$(\xi_M,\ldots,\xi_{2M-2})=-V$, so the endpoint spins are
$Y_0=f_p(V)$ and $Y_M=f_p(-V)$. Each cut edge reverses the
spin, giving
\begin{equation}
 Y_M=(-1)^S Y_0,\qquad
 (-1)^S=Y_0Y_M=f_p(V)f_p(-V).
 \label{eq:approxodd-parity}
\end{equation}

The entries of $V$ are independent with law $\mu$, so the
endpoint spins agree with probability
$\varepsilon_f=\Prob(f_p(-V)=f_p(V))$, as in
Eq.~\eqref{eq:oddness-failure}. When the spins are opposite,
$S$ is odd by Eq.~\eqref{eq:approxodd-parity}. Since $M$ is
even, at most $M-1$ edges can then be cut. When the spins
agree, $S$ is even. Both $S=M$ and smaller even counts are
consistent with those endpoints. Averaging the two upper
bounds gives
\begin{equation}
 \E[S]\le (1-\varepsilon_f)(M-1)+\varepsilon_f M
       = M-1+\varepsilon_f.
 \label{eq:approxodd-count}
\end{equation}

To relate $S$ to the original cycle, consider the block
$(\xi_j,\ldots,\xi_{j+M-1})$ used by $(Y_j,Y_{j+1})$.
Its $M$ consecutive indices run through all positions modulo
$M$, so each base seed appears exactly once. For example, the
block starting at $j=1$ is $(\xi_1,\ldots,\xi_{M-1},-\xi_0)$.
The sign attached to each seed is fixed by its index. The
entries are therefore independent, and symmetry of $\mu$
ensures that each still has law $\mu$.

For $n\ge M$, this is exactly the joint law of
$(\sigma_{u-p},\ldots,\sigma_{u+p+1})$ at an edge $\{u,u+1\}$
of $C_n$. In both blocks the endpoint rules read the first and
last $M-1$ entries, respectively, so
Eq.~\eqref{eq:unrestricted-edge-law} gives
$\Prob(Y_j\ne Y_{j+1})=\alpha_p(f_p)$. By linearity of expectation,
\[
 \E[S]=\sum_{j=0}^{M-1}\Prob(Y_j\ne Y_{j+1})
      =M\alpha_p(f_p).
\]
Dividing Eq.~\eqref{eq:approxodd-count} by $M$ now yields
\begin{equation}
 \alpha_p(f_p)\le\frac{M-1+\varepsilon_f}{M}
 =\aqaoa+\frac{\varepsilon_f}{2p+2}.
\end{equation}
The unrestricted bound $\alpha_p(f_p)\le\aub$ from
Appendix~\ref{app:unrestricted-bound} also applies. Taking the
smaller of the two bounds gives Eq.~\eqref{eq:approxodd}, and
Eq.~\eqref{eq:cycle} identifies $\alpha_p(f_p)$ with the
expected cut fraction on $C_n$.
\end{proof}

When oddness fails at the starting window, parity allows at most
one additional cut among the $2p+2$ edges. A gain of $\delta>0$
over $\aqaoa$ therefore requires $\varepsilon_f\ge(2p+2)\delta$.
At radius one, the four-symbol rule gains $97/128-3/4=1/128$,
so it must give $V$ and $-V$ the same spin with probability at
least $1/32$.

Appendix~\ref{app:small} derives the value $97/128$ by counting
the equally likely inputs at one edge. At radius two, counting
also sharpens the bound when each vertex receives one fair bit.
An edge then sees six bits, so its cut probability is a multiple
of $1/64$. The largest such multiple allowed by the bound $6/7$
is $54/64=27/32$.

\section{Counting Cuts for Rules with Finitely Many Seed Labels}
\label{app:small}

Every edge of the ring has the same probability of being cut,
so we can find the expected cut fraction by looking at a single
edge. For the rules considered here, each vertex draws its label
independently from a finite set of equally likely values. We can
therefore list the possible assignments to the vertices seen by
the two endpoints. The fraction of those assignments that give
opposite spins is the expected cut fraction on the ring.

We first count the cuts made by the four-symbol radius-one rule
from Section~\ref{sec:radius-one}. We then ask how well a vertex
can do if it keeps only the sign of its seed but can look farther
along the ring. At radii two and three, we give an explicit rule
and prove that it attains the largest possible expected cut
fraction with one independent fair bit per vertex.

\subsection{The Expected Cut Fraction of the Four-Symbol Rule}
\label{app:radius-one}

The example in Section~\ref{sec:radius-one} follows the four labels
$(0,1,2,2)$ through the two endpoint lookups. To extend that
example, keep the middle labels $1,2$ fixed and let the two outer
labels vary. We can then count all sixteen inputs of the form
$(a,1,2,d)$ together. The same calculation works for every choice
of the middle pair.

\begin{proof}[Proof of Proposition~\ref{prop:radius-one}]
Fix an edge $\{u,u+1\}$ and write $(a,b,c,d)$ for the labels
$(C_{u-1},C_u,C_{u+1},C_{u+2})$, with indices taken modulo $n$.
Since $n\ge4$, these four vertices are distinct, so all $4^4=256$
ordered quadruples are equally likely. The endpoint spins are
\[
 X_u=G_a(b,c),\qquad X_{u+1}=G_b(c,d).
\]

Fix the shared labels $(b,c)$. The left spin now depends only on
$a$, and the right spin only on $d$. Let $L_{bc}$ and $R_{bc}$
count the choices giving a positive spin at the respective ends,
\[
 \begin{aligned}
 L_{bc}&=\#\{a\in\{0,1,2,3\}\mid G_a(b,c)=+1\},\\
 R_{bc}&=\#\{d\in\{0,1,2,3\}\mid G_b(c,d)=+1\}.
 \end{aligned}
\]
To obtain the spin pair $(+1,-1)$, we can pair any of the
$L_{bc}$ choices of $a$ with any of the $4-R_{bc}$ choices of
$d$. The reverse spin pair $(-1,+1)$ accounts for a further
$(4-L_{bc})R_{bc}$ choices. Thus the number of cut inputs with
middle labels $(b,c)$ is
\begin{equation}
 D_{bc}=L_{bc}(4-R_{bc})+(4-L_{bc})R_{bc}.
 \label{eq:four-count-formula}
\end{equation}

For $(b,c)=(1,2)$, the only choices giving $G_a(1,2)=+1$ in
Eq.~\eqref{eq:four-tables} are $a=1,2$. On the right,
$G_1(2,d)=+1$ only for $d=2$. Hence $L_{12}=2$, $R_{12}=1$, and
$D_{12}=2\cdot3+2\cdot1=8$.

We arrange the counts for all sixteen pairs in a matrix $D$.
From top to bottom, the rows correspond to the left endpoint
labels $b=0,1,2,3$. From left to right, the columns correspond
to the right endpoint labels $c=0,1,2,3$.
\begin{equation}
 D=
 \begin{pmatrix}
  8&16&16& 8\\
 16& 8& 8&10\\
 16&12& 8&16\\
 12&16&16& 8
 \end{pmatrix}.
 \label{eq:four-counts}
\end{equation}
The $8$ in the second row and third column is the count just
computed for $(b,c)=(1,2)$. The row sums are $48$, $42$, $52$,
and $52$, giving $194$ quadruples that cut the edge. By linearity
of expectation over the $n$ edges,
\[
 \frac{\E[\Cut(X)]}{n}
 =\alpha_1(f_1^{\mathrm{four}})
 =\frac{194}{256}=\frac{97}{128}.
\]
The level-one QAOA value is $3/4=192/256$, so the gain is
$2/256=1/128$.
\end{proof}

The lookup tables determine the numerator $194$ in this calculation.
The denominator $256$ comes from the labels visible at an edge, so
every radius-one rule on these labels has a cut fraction that is a
multiple of $1/256$. In the next example, this spacing between
possible values lets us round the locality bound down to a whole
number of cut inputs.

\subsection{The Best Radius-Two Cut Fraction with One Fair Bit per Vertex}
\label{app:binary-two}

Can a radius-two rule beat the level-two QAOA value of $5/6$ if
each vertex keeps only the sign of its seed? Let vertex $j$ record
$B_j=\1\{\sigma_j\ge0\}$. Since the seeds are independent and
uniform on $[-1,1]$, each vertex contributes one independent fair
bit before it communicates with its neighbours.

The preceding radius-one rule records which quarter of $[-1,1]$
contains $\sigma_j$. Write its four equally likely labels
$0,1,2,3$ as $\mathtt{00},\mathtt{01},\mathtt{10},\mathtt{11}$.
The first bit is $B_j$, which tells us which half contains the
seed. The second distinguishes the two quarters within that half.
Each vertex therefore supplies a two-bit label, and a radius-one
window contains three such labels.

After two rounds of communication, vertex $j$ has one sign bit
from each of the four other vertices within radius two.
Together with its own bit, these form the ordered five-bit word
\[
 (B_{j-2},B_{j-1},B_j,B_{j+1},B_{j+2}).
\]
There are $2^5=32$ possible words. Define
$f_2^{\mathrm{bin}}$ by assigning spin $+1$ to the words in
\begin{equation}
 \begin{aligned}
 \mathcal S=\{&
 \mathtt{00001},\,\mathtt{00100},\,\mathtt{00101},\,\mathtt{00111},\,\mathtt{01100},\\
 &\mathtt{01101},\,\mathtt{10000},\,\mathtt{10001},\,\mathtt{10011},\,\mathtt{10100},\\
 &\mathtt{10101},\,\mathtt{10111},\,\mathtt{11100},\,\mathtt{11101},\,\mathtt{11111}\}
 \end{aligned}
 \label{eq:binary-positive-words}
\end{equation}
and spin $-1$ to the remaining $17$ words.

\begin{proposition}
\label{prop:binary-two}
Give each vertex of an oriented cycle $C_n$, with $n\ge6$, one
independent fair bit. Among rules that apply the same deterministic
function to the ordered five-bit window at every vertex, the
maximum expected cut fraction is $27/32$. The rule
$f_2^{\mathrm{bin}}$ attains this value.
\end{proposition}

There are $2^{32}$ possible tables, since each of the $32$ words
can receive either spin. Theorem~\ref{thm:upper} applies to all
these tables at once. We use it to bound how many edge inputs any
table can cut, then check whether the rule defined by $\mathcal S$
reaches that count.

\begin{proof}[Proof of Proposition~\ref{prop:binary-two}]
Fix an edge $\{u,u+1\}$ and read the bits from $u-2$ to $u+3$
as one six-bit word, taking indices modulo $n$. Vertex $u$ sees
the first five bits and vertex $u+1$ sees the last five. Since
$n\ge6$, the six positions are distinct, so each of the $64$
words has probability $1/64$.

For any rule in the proposition, let $K$ count the six-bit words
for which the two outputs differ. Every edge is cut with
probability $K/64$, so this is also the expected cut fraction.
Any such rule can be run on the original uniform seeds by first
converting each seed to its bit. Theorem~\ref{thm:upper} at $p=2$
therefore gives
\[
 \frac{K}{64}\le\frac67,\qquad
 K\le64\cdot\frac67=54+\frac67.
\]
Since $K$ is an integer, at most $54$ words can give a cut edge.
To attain this count, $f_2^{\mathrm{bin}}$ must leave exactly
$64-54=10$ words uncut.

For example, the word $\mathtt{100001}$ gives $\mathtt{10000}$
at $u$ and $\mathtt{00001}$ at $u+1$. Both belong to $\mathcal S$,
so both spins are $+1$ and the edge is uncut. To check all inputs,
append each possible final bit to each of the $32$ five-bit words
and compare the two endpoint spins. The table lists all the uncut
words, grouped by the common spin of the endpoints.
\begin{equation}
 \begin{array}{c@{\quad}l}
 \text{Common Spin} & \text{Six-Bit Words}\\[2pt]
 +1 & \mathtt{100001},\,\mathtt{100111},\,\mathtt{111111}\\[2pt]
 -1 & \mathtt{000000},\,\mathtt{000110},\,\mathtt{010010},\,\mathtt{010110},\\
    & \mathtt{011110},\,\mathtt{110010},\,\mathtt{110110}
 \end{array}
\end{equation}
There are $3+7=10$ uncut words. The rule therefore cuts $54$ of
the $64$ inputs and attains the one-bit optimum $54/64=27/32$.
\end{proof}

One fair bit per vertex thus suffices to beat level-two QAOA by
$27/32-5/6=1/96$. The failure of spin-flip oddness is visible
in Eq.~\eqref{eq:binary-positive-words}. Negating the seeds
complements their bits almost surely, and the complementary words
$\mathtt{01100}$ and $\mathtt{10011}$ both give spin $+1$.

Trotter and Winkler~\cite[Theorem~4.2]{TrotterWinkler1998} gave a
different five-bit rule attaining the same cut fraction. They
counted $27$ of the $64$ edge inputs in one direction of
disagreement. The two endpoint spins have the same distribution,
so the reverse direction contributes another $27$.

At the same radius, the top-three rule on continuous seeds
achieves $38/45$, exceeding the one-bit optimum by
$38/45-27/32=1/1440$.

\subsection{The Best Radius-Three Cut Fraction with One Fair Bit per Vertex}
\label{app:binary-three}

With one fair bit per vertex, the best radius-two rule cuts an
expected fraction $27/32$ of the edges
(Appendix~\ref{app:binary-two}). A third round of communication
brings vertex $j$ the bits $B_{j-3}$ and $B_{j+3}$, one just
beyond each end of its five-bit window. How much does access to
these two extra bits improve the best expected cut fraction?

\begin{proposition}
\label{prop:binary-three}
Fix a cyclic orientation of $C_n$, where $n\ge8$, and give
each vertex one independent fair bit. Among rules that apply
the same deterministic function to the ordered seven-bit window
at every vertex, the maximum expected cut fraction is $113/128$.
The rule $f_3^{\mathrm{bin}}$ in Table~\ref{tab:binary-three}
attains this value.
\end{proposition}

\begin{table}[htbp]
 \centering
 \setlength{\arraycolsep}{3pt}
 \(\begin{array}{c@{\quad}*{8}{c}@{\quad}r}
 \hline\hline
 \text{Prefix}
 &\mathtt{000}&\mathtt{001}&\mathtt{010}&\mathtt{011}
 &\mathtt{100}&\mathtt{101}&\mathtt{110}&\mathtt{111}
 &\text{Uncut}\\
 \hline
 \mathtt{0000} & - & + & - & - & + & + & - & + & 2\\
 \mathtt{0001} & - & - & - & - & + & + & - & - & 2\\
 \mathtt{0010} & + & + & + & + & + & + & - & + & 0\\
 \mathtt{0011} & - & - & - & - & + & + & - & + & 0\\
 \mathtt{0100} & - & - & - & - & - & - & - & - & 4\\
 \mathtt{0101} & - & - & - & - & + & + & - & - & 1\\
 \mathtt{0110} & + & + & + & + & + & + & + & + & 3\\
 \mathtt{0111} & - & - & - & - & + & + & - & - & 1\\
 \mathtt{1000} & + & + & - & + & + & + & + & + & 4\\
 \mathtt{1001} & - & - & - & + & + & + & + & + & 4\\
 \mathtt{1010} & + & + & + & + & + & + & + & + & 2\\
 \mathtt{1011} & - & - & - & - & + & + & - & + & 0\\
 \mathtt{1100} & - & - & - & - & + & - & - & - & 2\\
 \mathtt{1101} & - & - & - & - & + & + & - & - & 1\\
 \mathtt{1110} & + & + & + & + & + & + & + & + & 3\\
 \mathtt{1111} & - & - & - & - & + & + & - & + & 1\\
 \hline
 \multicolumn{9}{r}{\text{Total uncut}} & 30\\
 \hline\hline
 \end{array}\)
 \caption{An optimal radius-three rule with one fair bit per vertex.
 For a seven-bit window, the first four bits select the row and
 the last three select the column. The entry gives the spin at
 the centre. The final column counts the eight-bit words with
 that row's prefix for which the two endpoint spins agree.}
 \label{tab:binary-three}
\end{table}

\begin{proof}[Proof of Proposition~\ref{prop:binary-three}]
Fix an edge $\{u,u+1\}$ and write the bits from $u-3$ to $u+4$
in cyclic order as $b_0,\ldots,b_7$. Since $n\ge8$, these bits
come from eight distinct vertices, so all $256$ words are equally
likely. Vertex $u$ reads $b_0\cdots b_6$, and vertex $u+1$ reads
$b_1\cdots b_7$. Let $K$ count the words on which the two spins
differ. Every edge has cut probability $K/256$, so this is also
the expected cut fraction on the cycle.

\vspace{0.5cm}
\noindent \textbf{Upper Bound.} A vertex can obtain its fair bit by
recording whether its uniform seed on $[-1,1]$ is nonnegative.
Theorem~\ref{thm:upper} therefore applies to every rule in the
proposition and gives
\[
 \frac{K}{256}\le\frac{8}{9},\qquad
 K\le\left\lfloor 256\cdot\frac{8}{9}\right\rfloor=227.
\]
If $227$ words were cut, one direction of disagreement would
have to occur more often than the other. To see why the two
counts are equal, consider any seven-bit window assigned spin
$+1$. It occurs twice as a left window, once for each bit that
can follow it, and twice as a right window, once for each bit
that can precede it. Summing over these windows gives the same
number of $+1$ outputs on the left and on the right. Removing
the $(+1,+1)$ words from both counts leaves equally many
$(+1,-1)$ and $(-1,+1)$ words. Their total $K$ is therefore
even, so every rule cuts at most $226$ words and leaves at
least $30$ uncut.

\vspace{0.5cm}
\noindent \textbf{Attaining the Bound.} Each row of
Table~\ref{tab:binary-three} accounts for $16$ eight-bit words.
There are eight ways to complete its four-bit prefix to a left
window and two choices for the final bit. For example, the left
window $\mathtt{1000000}$ gives spin $+1$. Appending $0$ gives
the right window $\mathtt{0000000}$ with spin $-1$, so the edge
is cut. Appending $1$ gives $\mathtt{0000001}$ with spin $+1$,
so this word contributes to the uncut count in row
$\mathtt{1000}$. The last column counts the uncut words in this
way. Its entries sum to $30$, so the rule attains
$(256-30)/256=113/128$.
\end{proof}

The third communication round thus raises the one-bit optimum by
$113/128-27/32=5/128$. At radius three this optimum exceeds
the level-three QAOA value of $7/8$ by $1/128$. The top-three
rule on continuous seeds reaches $31/35$, a further $13/4480$
at the same radius. Appendix~\ref{app:hierarchy} derives the
general cut fraction for that rule.

\section{Exact Cut Fractions for the Top-\texorpdfstring{$k$}{k} Rules}
\label{app:hierarchy}

How much does a vertex gain by looking at one more seed in its
window? To answer this, we first need the cut fraction of the
top-two rule. We obtain it by counting the possible positions
of the largest seeds at a single edge. We then run the top-two
and top-three rules on the same seeds and identify exactly which
edges change. This proves Proposition~\ref{prop:top-two-comparison}
and gives the top-three value in Theorem~\ref{thm:top-three}.
The proof of Theorem~\ref{thm:hierarchy} uses the same comparison
when a vertex consults the fourth-largest seed or any later rank.
Only the probability that the extra seed changes a decision
depends on the rank.

\subsection{Seed Positions and Symmetries}
\label{app:hierarchy-definition}

Fix $p\ge2$ and $n\ge2p+2$. We use the top-$k$ rule of
Section~\ref{sec:hierarchy} on $C_n$, with $m=2p+1$ and
$2\le k\le m$. Each vertex numbers the positions in its window
from $0$ on the left to $m-1$ on the right. For distinct seeds,
$r_t$ denotes the position of the $t$th-largest seed.

\begin{lemma}[Spatial symmetries of the top-$k$ rules]
\label{lem:hierarchy-symmetries}
For every $2\le k\le m$, the top-$k$ rule on $C_n$ is
translation equivariant and reflection invariant. In particular,
for every window of $m$ seeds,
\begin{equation}
 f_p^{(k)}(u_0,\ldots,u_{m-1})
 =f_p^{(k)}(u_{m-1},\ldots,u_0).
 \label{eq:hierarchy-reflection}
\end{equation}
\end{lemma}

\begin{proof}
Shifting the seeds by one vertex shifts each input window by
one vertex. Since every vertex applies the same rule, the
output spins shift by one vertex as well.

To check reflection invariance, first consider a window of
distinct seeds. If the largest seed is at an interior position
$r$, reversing the window moves it to position $2p-r$. These
positions have the same parity, so they give the same bit.

If the largest seed is at an endpoint, the rule counts steps
inward from that endpoint. A seed three steps inward from the
left endpoint, for example, becomes a seed three steps inward
from the right endpoint. Reversal therefore preserves the
distance of every ranked seed from the maximum. If a seed is
the first to skip the next position, it does so at the same
rank and lands at the same distance in both readings. The rule
therefore returns the same parity bit. If all $k$ ranks occupy
consecutive positions in order, both readings give the default
bit $1$. Finally, a window with ties gives spin $+1$ in either
orientation.
\end{proof}

The example in Section~\ref{sec:top-three} shows why spin-flip
oddness fails for every $k$. Suppose the seeds are distinct,
with the largest at position $1$ and the smallest at position
$3$. Negating the seeds moves the maximum from $1$ to $3$.
Both positions are odd and interior for every $p\ge2$, so
every rule in the hierarchy returns spin $-1$ before and
after negation.

For independent seeds drawn from a common atomless law, ties
have probability zero and all orderings are equally likely.
In particular, the largest and smallest seeds occupy positions
$1$ and $3$, respectively, with probability $1/[m(m-1)]$.
Appendix~\ref{app:base-count} uses the same counting principle
for the $m+1$ seeds seen across an edge.

\subsection{Counting Uncut Edges for the Top-Two Rule}
\label{app:base-count}

To obtain the top-two cut fraction in
Proposition~\ref{prop:top-two-comparison}, we count when the two
endpoints of a fixed edge return the same bit. Their windows
together contain $m+1$ seeds, and each window omits just one.
If an endpoint cannot see one of the two largest seeds in the
combined block, it uses the third-largest in its place. Thus the
positions of the three largest seeds determine both endpoint bits.

\begin{lemma}
\label{lem:top-two-uncut}
Let $p\ge2$, $m=2p+1$, and $n\ge m+1$. Fix an edge of $C_n$
and suppose the $m+1$ seeds in its combined block are distinct.
Of the $\fall{m+1}{3}=(m+1)m(m-1)$ ordered placements of the
three largest seeds, exactly $m^2-2m+5$ leave the edge uncut
under the top-two rule.
\end{lemma}

\begin{proof}
For the edge $\{u,u+1\}$, number the $m+1$ positions in the
combined block from $0$ to $m$, starting at vertex $u-p$.
Write $s_t$ for the position of the $t$th-largest seed in
the block and $r_t$ for the local position of the $t$th-largest
seed in an endpoint's window. To obtain $(r_1,r_2)$ on the
left, take the first two entries of $(s_1,s_2,s_3)$ that lie
in $0,\ldots,m-1$. On the right, take the first two entries
in $1,\ldots,m$ and subtract one from each, since the right
window starts at block position $1$. The edge is uncut exactly
when the resulting bits agree.

\emph{Reduction to two cases.}
If $2\le s_1\le m-2$, the maximum is interior to both windows.
The bits $e(s_1)$ and $e(s_1-1)$ differ because consecutive
positions have opposite parity. An uncut edge therefore requires
$s_1\in\{0,1,m-1,m\}$. Reflecting the block sends $s_t$ to
$m-s_t$ and exchanges the endpoint bits by
Lemma~\ref{lem:hierarchy-symmetries}. Since this preserves
agreement, we count $s_1=1$ and $s_1=0$ and double the counts
to include $s_1=m-1$ and $s_1=m$, respectively.

\begin{enumerate}
\item \textbf{Both Windows See the Maximum ($s_1=1$).}
The left endpoint sees the maximum at interior position $1$
and returns $0$. The right endpoint sees it at local position
$0$, so the edge is uncut precisely when the right bit is also
$0$. Let $r_2$ be the local position of the second-largest
seed visible on the right. If $r_2=1$, the rule returns its
default bit $1$. Otherwise it returns $e(r_2)$, which is $0$
at odd positions. The allowed positions for this seed are therefore
\begin{equation}
 \underbrace{3,5,\ldots,2p-1}_{\text{right window}}
 \quad\xrightarrow{\ +1\ }\quad
 \underbrace{4,6,\ldots,2p}_{\text{combined block}} .
 \label{eq:base-parity-sets}
\end{equation}
There are $p$ odd local positions. Excluding position $1$
leaves $p-1=(m-3)/2$ choices. Which block rank occupies one
of these positions depends on whether the right window sees
the block's second-largest seed.

\begin{enumerate}
\item \emph{$s_2\ne0$.} The right window sees that seed, so
$s_2$ must be one of the $(m-3)/2$ block positions in
Eq.~\eqref{eq:base-parity-sets}. For each such choice, $s_1$
and $s_2$ occupy two of the $m+1$ positions. Any of the
remaining $m-1$ positions can hold $s_3$, since both endpoint
bits are already determined.
This gives $(m-3)(m-1)/2$ triples.

\item \emph{$s_2=0$.} The right window omits that seed, so
the block's third-largest seed is second-largest on the right.
Now $s_1=1$ and $s_2=0$ are both fixed. We need only choose
$s_3$ from the $(m-3)/2$ allowed block positions, giving
$(m-3)/2$ triples.
\end{enumerate}

For example, at $p=2$ the only allowed block position is $4$.
The first subcase gives the four triples $(1,4,s_3)$ with
$s_3\in\{0,2,3,5\}$. The second gives the single triple
$(1,0,4)$. In all five, the right endpoint sees its two
largest seeds at local positions $(0,3)$.

\item \textbf{Only the Left Window Sees the Maximum ($s_1=0$).}
The right window omits the largest seed, so its maximum is
at block position $s_2$. If $2\le s_2\le m-1$, this seed
is visible on the left and is at least two positions from the
maximum at $0$. The left bit is therefore $e(s_2)$. The right
endpoint sees the same seed as an interior maximum and returns
$e(s_2-1)$. These bits differ. Only $s_2=1$ and $s_2=m$ can
therefore leave the edge uncut.

\begin{enumerate}
\item \emph{$s_2=1$.} The left endpoint returns its default
bit $1$. The right endpoint sees its two largest seeds at
local positions $0$ and $s_3-1$. It also returns $1$ precisely if
$s_3=2$, which gives its default, or if $s_3$ is odd, which
makes $s_3-1$ even. The default gives one choice, $s_3=2$.
Since $0$ and $1$ are occupied, the available odd positions
are $3,5,\ldots,m$, giving another $(m-1)/2$ choices. The
total is $1+(m-1)/2=(m+1)/2$ triples.

\item \emph{$s_2=m$.} The maxima are at the outer endpoints
of the two windows. The seed at $s_3$ is second-largest in
both, at local positions $s_3$ and $s_3-1$. These have
opposite parity, so the bits can agree only if one window
uses its default. At $s_3=1$, the left endpoint uses its
default $1$, and the right returns $e(0)=1$. At $s_3=m-1$,
the right endpoint uses its default $1$, and the left returns
$e(m-1)=1$. These are the only positions adjacent to either
maximum within its window, giving exactly two triples.
\end{enumerate}
\end{enumerate}

\noindent\begin{minipage}{\linewidth}
Table~\ref{tab:base} gives the counts before and after reflection.
\par\smallskip
\centering\small
\begin{ruledtabular}
\begin{tabular}{c l l c c}
$s_1$ & $s_2$ & $s_3$ & One Orientation & Both Orientations\\[2pt]
$1$ & Even, $4$ to $m-1$ & Any unused position
    & $(m-3)(m-1)/2$ & $(m-3)(m-1)$\\
$1$ & $0$ & Even, $4$ to $m-1$
    & $(m-3)/2$ & $m-3$\\
$0$ & $1$ & $2$ or odd from $3$ to $m$
    & $(m+1)/2$ & $m+1$\\
$0$ & $m$ & $1$ or $m-1$ & $2$ & $4$
\end{tabular}
\end{ruledtabular}
\captionof{table}{Ordered placements of the three largest seeds
that leave a fixed edge uncut under the top-two rule. The first
three columns give positions in the combined block. The last
column includes each listed placement and its reflection
$s_t\mapsto m-s_t$.}
\label{tab:base}
\end{minipage}
\par\smallskip

The four subcases are disjoint. Each reflected triple has
$s_1=m-1$ or $s_1=m$, and reflecting it again recovers its
unique partner in the table. This accounts for the factor of
two in the last column. Adding that column gives
\[
 (m-3)(m-1)+(m-3)+(m+1)+4=m^2-2m+5 .
\]
\end{proof}

Since $n\ge m+1$, the combined block contains $m+1$ distinct
vertices. Under the independent uniform seed law, ties have
probability zero and all $\fall{m+1}{3}$ ordered placements
are equally likely. Dividing the count in
Lemma~\ref{lem:top-two-uncut} by $\fall{m+1}{3}$ gives the
probability that a fixed edge is uncut. Every edge has the same
cut probability, so its complement is the expected cut fraction,
\begin{equation}
 \alpha_p(f_p^{(2)})
 =1-\frac{m^2-2m+5}{(m+1)m(m-1)}
 =1-\frac{p^2+1}{p(p+1)(2p+1)}.
 \label{eq:base-count}
\end{equation}
Subtracting $\aqaoa=1-1/(2p+2)$ gives
\[
 \alpha_p(f_p^{(2)})-\aqaoa
 =\frac{p-2}{2p(p+1)(2p+1)}.
\]
At $p=2$, the four rows count $8+2+6+4=20$ uncut triples out
of $120$, giving the level-two QAOA value $5/6$. For $p\ge3$,
the top-two rule already beats QAOA.
Appendix~\ref{app:top-three-comparison} compares the two rules
on the same seeds to determine how many more edges the
top-three rule cuts.

\subsection{The Gain from the Third-Largest Seed}
\label{app:top-three-comparison}

Appendix~\ref{app:base-count} gives the expected cut fraction
when each vertex uses only the two largest seeds in its window.
To isolate the effect of the third-largest seed, we apply the
top-two and top-three rules to the same seeds, as in
Section~\ref{sec:repair}. At each vertex where their bits
differ, we show that either each rule cuts one incident edge
or the top-three rule cuts both edges that the top-two rule
left uncut. Counting how often the second outcome occurs gives
the expected increase in Proposition~\ref{prop:top-two-comparison}
and, together with the top-two value, the cut fraction in
Theorem~\ref{thm:top-three}.

\begin{proof}[Proof of Proposition~\ref{prop:top-two-comparison}]
The top-two cut fraction is given by Eq.~\eqref{eq:base-count}.
For the comparison, fix an assignment of distinct seeds.
In the central window $(u_0,\ldots,u_{m-1})$, with $m=2p+1$,
let $r_t$ be the local position of the $t$th-largest seed.

\begin{enumerate}
\item \textbf{Central Vertex.}
By Eq.~\eqref{eq:three-change} in Section~\ref{sec:repair},
the central bit changes with the maximum on the left precisely
when $(r_1,r_2,r_3)=(0,1,c)$ with $c\in\{3,5,\ldots,2p-1\}$.
The top-two rule then returns $1$ and the top-three rule
returns $e(c)=0$. Lemma~\ref{lem:hierarchy-symmetries} gives
the right-endpoint cases by reflection, so we take $r_1=0$
below.

\item \textbf{Right Neighbour.}
Its window $(u_1,\ldots,u_{m-1},w)$ omits $u_0$. Since
$r_2=1$ and $r_3=c$, the two largest seeds it shares with the
central window are $u_1$ and $u_c$. Its own two largest seeds
must therefore be among $u_1,u_c,w$, at local positions
$0,c-1,m-1$. These positions are distinct and even, so the two
largest seeds cannot be adjacent. Both rules therefore select
an even position and return $1$ for every $w$.

\item \textbf{Left Neighbour.}
Its window is $(v,u_0,\ldots,u_{m-2})$, where $v$ is the seed
just outside the central window on the left. When $n=m+1$,
$v=w$, and the right neighbour still returns $1$ for every
value of this seed.
\begin{enumerate}
\item \emph{$v<u_0$.} The maximum is $u_0$ at local position
$1$, so both rules return $e(1)=0$. The top-two rule cuts only
the left edge, and the top-three rule cuts only the right edge.

\item \emph{$v>u_0$.} The three largest seeds are $v,u_0,u_1$,
at local positions $0,1,2$. The top-two default bit and the
top-three bit $e(2)$ are both $1$. The top-three rule cuts
both edges that the top-two rule left uncut.
\end{enumerate}
\end{enumerate}

Reading the three vertices from left to right, the change
from the top-two rule to the top-three rule in
Fig.~\ref{fig:repair} is
\begin{equation}
 \begin{aligned}
 (0,1,1)&\longrightarrow(0,0,1) &&\text{if }v<u_0,\\
 (1,1,1)&\longrightarrow(1,0,1) &&\text{if }v>u_0.
 \end{aligned}
 \label{eq:hierarchy-local-changes}
\end{equation}
In either orientation both neighbours keep their bits. Thus
changing vertices are nonadjacent and their pairs of incident
edges are disjoint. All other edges keep their cut status, so
the top-three rule cuts at least as many edges on every
assignment of distinct seeds.

\vspace{0.5cm}
\noindent \textbf{Counting the Triples that Change the Bit.}
Under the independent uniform seed law, all
$\fall{m}{3}=m(m-1)(m-2)$ ordered triples of positions are
equally likely. Either endpoint can hold the maximum. Once
that endpoint is chosen, $r_2$ must be the adjacent odd
position. Any of the $p-1$ other odd positions can be $r_3$.
This gives $2(p-1)$ changing triples, as in
Eq.~\eqref{eq:top-three-change-prob}. At $p=2$ these are
$(0,1,3)$ and $(4,3,1)$ out of $60$ triples.

\vspace{0.5cm}
\noindent \textbf{Probability of Cutting Two More Edges.}
For a change with $r_1=0$, Eq.~\eqref{eq:hierarchy-local-changes}
shows that the top-three rule cuts two more edges exactly when
$v$ exceeds the central maximum $u_0$.

Knowing $(r_1,\ldots,r_m)$ tells us how the central seed
values compare, while their numerical values remain random.
For example, at $p=2$, the tuple $(0,1,3,2,4)$ means
$u_0>u_1>u_3>u_2>u_4$. If exactly two of these values exceed
$v$, they must be $u_0$ and $u_1$.

In general, the number of central values that exceed $v$ can
be any of $0,1,\ldots,m$. Once the central comparisons are
known, each count determines exactly one ranking of all $m+1$
seeds by value. These rankings are equally likely because the
seeds are independent draws from the same continuous
distribution. Only the count $0$ makes $v$ larger than every
central seed. Hence
\begin{equation}
 \Prob\!\left(v>\max_{0\le i<m}u_i
        \,\middle|\,r_1,\ldots,r_m\right)=\frac{1}{m+1}.
 \label{eq:entering-seed-largest}
\end{equation}
This holds for every central ranking that gives a bit change
with $r_1=0$. When the maximum is on the right, reflection
gives the same probability for the seed just outside the right
endpoint. Thus, given a bit change in either orientation, the
top-three rule cuts two additional incident edges with
probability $1/(m+1)$. Otherwise each rule cuts one incident
edge, so the mean increase given a change is $2/(m+1)$.

Multiplying by $2(p-1)/\fall{m}{3}$, the probability that a
given vertex changes bit, gives the expected contribution of
one vertex. Since changing vertices have disjoint pairs of
incident edges, the expected number of additional cut edges
on the cycle is $n$ times this contribution. Dividing by the
$n$ edges gives the increase in expected cut fraction. With
$m=2p+1$, we obtain
\[
 \begin{aligned}
 \alpha_p(f_p^{(3)})-\alpha_p(f_p^{(2)})
 &=\frac{2(p-1)}{\fall{m}{3}}\cdot\frac{1}{m+1}\cdot 2\\
 &=\frac{4(p-1)}{(2p+2)(2p+1)(2p)(2p-1)}\\
 &=\frac{p-1}{p(p+1)(4p^2-1)},
 \end{aligned}
\]
which is Eq.~\eqref{eq:repair3}.
\end{proof}

At $p=2$ the top-two rule matches level-two QAOA at $5/6$.
A vertex changes bit with probability $1/30$, and the mean
increase given a change is $1/3$. The top-three cut fraction
is therefore $5/6+(1/30)(1/3)=38/45$. Here the third seed
accounts for the entire gain of $1/90$ over QAOA. For
$p\ge3$ its contribution adds to the gain over QAOA that the
top-two rule already has.

\begin{proof}[Proof of Theorem~\ref{thm:top-three}]
For independent uniform seeds on $[-1,1]$, the expected cut
fraction of the top-three rule is the top-two value in
Eq.~\eqref{eq:base-count} plus the increase in
Eq.~\eqref{eq:repair3}. Putting these terms over a common
denominator gives
\[
 \begin{aligned}
 \alpha_p(f_p^{(3)})
 &=1-\frac{p^2+1}{p(p+1)(2p+1)}
     +\frac{p-1}{p(p+1)(2p-1)(2p+1)}\\
 &=1-\frac{(p^2+1)(2p-1)-(p-1)}
             {p(p+1)(2p-1)(2p+1)}\\
 &=1-\frac{2p^2-p+1}{(p+1)(2p-1)(2p+1)}.
 \end{aligned}
\]
This proves Eq.~\eqref{eq:C}. To compare with optimal
level-$p$ QAOA, subtract $\aqaoa=1-1/(2p+2)$ from this
cut fraction. Using $(2p-1)(2p+1)=4p^2-1$ gives
\[
 \begin{aligned}
 \alpha_p(f_p^{(3)})-\aqaoa
 &=\frac{1}{2(p+1)}
   -\frac{2p^2-p+1}{(p+1)(4p^2-1)}\\
 &=\frac{2p-3}{2(p+1)(4p^2-1)}.
 \end{aligned}
\]
For $p\ge2$ the denominator is positive and $2p-3\ge1$, so the gain in
expected cut fraction over QAOA is strictly positive.

Translation equivariance and reflection invariance follow from
Lemma~\ref{lem:hierarchy-symmetries} in
Appendix~\ref{app:hierarchy-definition} with $k=3$. Translating
the seeds shifts each window and its output spin by the same
amount. Reversing a window exchanges the endpoint tests and
sends each local position $r$ to $2p-r$, preserving the parity
used to choose the bit.
\end{proof}

To see where a fourth seed could matter at the same radius,
return to a window whose two largest seeds occupy positions
$0,1$ in rank order, counting inward from an endpoint. If the
third-largest seed is at position $2$, the top-three rule
returns $1$. For $p\ge3$, the top-four rule changes this bit
to $0$ exactly when the fourth-largest seed lies at an odd
position beyond $3$. Appendix~\ref{app:repair} extends this
comparison to the top-$(\ell-1)$ and top-$\ell$ rules and
determines how much each additional rank contributes to the
expected cut fraction.

\subsection{The Gain from One Additional Ranked Seed}
\label{app:repair}

Appendix~\ref{app:top-three-comparison} showed when the third
seed cuts two additional edges. To prove Lemma~\ref{lem:repair}
from Section~\ref{sec:hierarchy}, we compare the top-$(\ell-1)$
and top-$\ell$ rules on the same seeds. We first identify the
windows on which their bits differ, then count how often both
incident edges become cut.

\begin{proof}[Proof of Lemma~\ref{lem:repair}]
Fix an assignment of distinct seeds. In the central window
$(u_0,\ldots,u_{m-1})$, let $r_t$ be the local position of
the $t$th-largest seed.

\begin{enumerate}
\item \textbf{Central Vertex.}
An interior maximum gives the same bit under both rules.
Suppose the maximum is at the left endpoint. If one of the
first $\ell-1$ ranked seeds skips the next position in the
sequence $0,1,\ldots$, both rules stop at that seed. Otherwise
the first $\ell-1$ ranks occupy $0,\ldots,\ell-2$ in order,
and the top-$(\ell-1)$ rule returns its default bit $1$.
If $r_\ell=\ell-1$, the sequence continues and the top-$\ell$
rule also returns $1$. Every other available position lies
beyond $\ell-1$, and there the rule returns $e(r_\ell)$.
Thus the central bit changes from $1$ to $0$ precisely when
\begin{equation}
 (r_1,\ldots,r_{\ell-1})=(0,1,\ldots,\ell-2),\qquad
 r_\ell=c,\quad c>\ell-1,\quad c\text{ odd}.
 \label{eq:changed}
\end{equation}
For $\ell=3$ this is Eq.~\eqref{eq:three-change}.
Lemma~\ref{lem:hierarchy-symmetries} gives the right-endpoint
cases by reflection, so we take $r_1=0$ below.

\item \textbf{Right Neighbour.}
Its window is $(u_1,\ldots,u_{m-1},w)$. By
Eq.~\eqref{eq:changed}, omitting $u_0$ leaves
$u_1,\ldots,u_{\ell-2},u_c$ as the $\ell-1$ largest shared
seeds, in decreasing order of value. Counting from the left,
$u_1,\ldots,u_{\ell-2}$ occupy positions $0,\ldots,\ell-3$,
$u_c$ is at $c-1$, and $w$ is at the right endpoint
$m-1=2p$. The value of $w$ determines which seed first
skips the next position in the sequence.

\begin{enumerate}
\item \emph{$w>u_1$.} The maximum is $w$ at the right endpoint,
and the second-largest seed is $u_1$ at the opposite endpoint.
Counting inward from $w$, their positions are $(0,m-1)$.
The sequence would continue only if the second-largest seed
were at position $1$. Both rules therefore stop at rank two
and use the even position $m-1=2p$ of $u_1$, giving
$e(m-1)=1$. In the left-to-right numbering, this same seed
$u_1$ is at position $0$, giving $e(0)=1$.

\item \emph{$u_c<w<u_1$.} The maximum is $u_1$, so both rules
count from the left. Since $w>u_c$, only
$u_1,\ldots,u_{\ell-2}$ can be larger than $w$. Those that
are larger occupy consecutive positions starting at $0$,
because these seeds are already in decreasing order. At most
$\ell-2$ seeds therefore precede $w$, so both rules reach it
by rank $\ell-1$. The next expected position is at most
$\ell-2$, and $w$ is at the far endpoint $m-1>\ell-2$.
Thus both rules stop at $w$ and return $e(m-1)=1$ because
$m-1$ is even.

\item \emph{$w<u_c$.} All $\ell-1$ shared seeds listed above
rank higher than $w$. Starting from $u_1$ on the left, both
rules first read positions $0,\ldots,\ell-3$. At rank
$\ell-1$ they expect position $\ell-2$ and find $u_c$ at
$c-1>\ell-2$. Both rules therefore stop at $u_c$ before
reaching $w$. Since $c$ is odd, $c-1$ is even and both
return $e(c-1)=1$.
\end{enumerate}

Since the right bit stays $1$, the central change from $1$
to $0$ cuts the previously uncut right edge. Whether this
increases the number of cut edges incident to the central
vertex depends on what happens to the left edge.

\item \textbf{Left Neighbour.}
Its window is $(v,u_0,\ldots,u_{m-2})$, where $v$ is the
seed just outside the central window on the left.
\begin{enumerate}
\item \emph{$v<u_0$.} The maximum is $u_0$ at local position
$1$, so both rules give the left neighbour bit $0$. The
top-$(\ell-1)$ rule cuts only the left edge, and the top-$\ell$
rule cuts only the right edge.

\item \emph{$v>u_0$.} The first $\ell$ ranked seeds are
$v,u_0,\ldots,u_{\ell-2}$, at positions $0,\ldots,\ell-1$
in order. Both rules give the left neighbour their default
bit $1$. The top-$(\ell-1)$ rule leaves both edges uncut, and
the top-$\ell$ rule cuts both.
\end{enumerate}
When $n=m+1$, we have $v=w$. These cases still apply because
the right neighbour returns $1$ for every value of $w$.
\end{enumerate}

These are the two rows of Eq.~\eqref{eq:hierarchy-local-changes},
with the arrow now comparing ranks $\ell-1$ and $\ell$.
Reflection exchanges the neighbours when the central maximum is
on the right. In either orientation both neighbours keep their
bits, so two changing vertices cannot share an edge.

\vspace{0.5cm}
\noindent \textbf{Counting the Placements that Change the Bit.}
Let $F$ be the event that the bit changes at a fixed vertex.
Under the independent uniform seed law, all $\fall{m}{\ell}$
ordered placements of the $\ell$ largest seeds are equally
likely. If the maximum is on the left, Eq.~\eqref{eq:changed}
fixes the first $\ell-1$ positions. The only choice is the
odd position $c>\ell-1$. There are $p$ odd positions in the
window. Of these, $\lfloor\ell/2\rfloor$ lie in
$0,\ldots,\ell-1$, one in each complete pair
$(0,1),(2,3),\ldots$. This leaves $p-\lfloor\ell/2\rfloor$
placements with the maximum on the left. Reflection gives the
same number with the maximum on the right, so
\begin{equation}
 \Prob(F)=\frac{2(p-\lfloor\ell/2\rfloor)}{\fall{m}{\ell}}.
 \label{eq:changeprob}
\end{equation}
For $\ell=m-1$ and $\ell=m$ there is no eligible odd position.
The two rules then agree on every window of distinct seeds,
and Eq.~\eqref{eq:increment} holds with both sides zero.

\vspace{0.5cm}
\noindent \textbf{Probability of Cutting Two More Edges.}
For $3\le\ell\le m-2$, a bit change is possible. When it
occurs with $r_1=0$, the top-$\ell$ rule cuts two additional
edges exactly when $v>u_0$. By Eq.~\eqref{eq:entering-seed-largest},
this event has probability $1/(m+1)$ for every ranking of the
central seeds by value, including every ranking allowed by
Eq.~\eqref{eq:changed}. For a right-endpoint change, reflection
gives the same probability for the seed just outside the right
endpoint. Thus, given $F$, two additional edges are cut with
probability $1/(m+1)$, and the mean increase is $2/(m+1)$.

Write $X^{(k)}$ for the spins produced by the top-$k$ rule.
If vertex $j$ changes bit, let $\Delta_j$ be the increase in
the number of cut edges incident to $j$, and otherwise set
$\Delta_j=0$. Thus $\Delta_j$ is either $0$ or $2$. Each edge
whose cut status changes has exactly one changing endpoint, so
\begin{equation}
 \Cut(X^{(\ell)})-\Cut(X^{(\ell-1)})
 =\sum_{j=0}^{n-1}\Delta_j.
 \label{eq:hierarchy-gain-sum}
\end{equation}
Every vertex has the same expected contribution. Summing over
the $n$ vertices and dividing by the $n$ edges gives this same
mean as the increase in expected cut fraction. For ranks at
which a change is possible, it is the probability in
Eq.~\eqref{eq:changeprob} times the mean increase given a
change. Thus
\[
 \begin{aligned}
 \alpha_p(f_p^{(\ell)})-\alpha_p(f_p^{(\ell-1)})
 &=\frac{2(p-\lfloor\ell/2\rfloor)}{\fall{m}{\ell}}
   \cdot\frac{2}{m+1}\\
 &=\frac{4(p-\lfloor\ell/2\rfloor)}{\fall{m+1}{\ell+1}},
 \end{aligned}
\]
where $\fall{m+1}{\ell+1}=(m+1)\fall{m}{\ell}$.
\end{proof}

At $\ell=3$, Eq.~\eqref{eq:increment} recovers the increase
in Eq.~\eqref{eq:repair3}. For the step from three to four
ranks, return to the radius-three example in
Section~\ref{sec:hierarchy}. If the three largest seeds occupy
$0,1,2$ in order, the fourth can lie at $3,4,5$, or $6$.
Position $3$ continues the sequence. Positions $4$ and $6$
skip position $3$ but still give bit $1$. Only position $5$
changes the bit to $0$. Thus $(0,1,2,5)$ and its reflection
$(6,5,4,1)$ are the only two of the $\fall{7}{4}=840$ ordered
lists on which the central bit changes.

For either list, the top-four rule cuts two additional edges
exactly when the seed just beyond the endpoint holding the
maximum exceeds all seven window seeds. Given the list, this
has probability $1/8$. Otherwise each rule cuts one incident
edge. The increase in expected cut fraction is therefore
$(2/840)(1/8)\cdot 2=1/1680$. Appendix~\ref{app:hierarchy-sum}
adds the successive increases to the top-two value to obtain
the cut fraction of the top-$k$ rule.

\subsection{Summing the Gains and Finding the Last Useful Rank}
\label{app:hierarchy-sum}

Lemma~\ref{lem:repair}, stated in Section~\ref{sec:hierarchy}
and proved in Appendix~\ref{app:repair}, gives the gain from
one additional rank. Adding these gains to the top-two value
gives the expected cut fraction in Theorem~\ref{thm:hierarchy}.
To identify the last useful rank, we examine the two smallest
seeds in a window of length $m=2p+1$.

\begin{proof}[Proof of Theorem~\ref{thm:hierarchy}]
Lemma~\ref{lem:hierarchy-symmetries} gives translation
equivariance and reflection invariance for every $k$.
Fix an assignment of distinct seeds and compare the
top-$(\ell-1)$ and top-$\ell$ rules. By Lemma~\ref{lem:repair},
each vertex whose bit changes accounts for either zero or two
additional cut edges. These vertices are nonadjacent,
so their pairs of incident edges are disjoint. Their gains add
as in Eq.~\eqref{eq:hierarchy-gain-sum}, proving that the cut
size is nondecreasing in $k$ on this assignment.

For independent uniform seeds on $[-1,1]$, sum the expected
increases in Eq.~\eqref{eq:increment} from rank $3$ through
rank $k$. Each intermediate cut fraction appears once with a
plus sign and once with a minus sign. Since $m+1=2p+2$, we
obtain
\[
 \begin{aligned}
 \alpha_p(f_p^{(k)})-\alpha_p(f_p^{(2)})
 &=\sum_{\ell=3}^{k}
   \bigl[\alpha_p(f_p^{(\ell)})-\alpha_p(f_p^{(\ell-1)})\bigr]\\
 &=\sum_{\ell=3}^{k}
   \frac{4(p-\lfloor\ell/2\rfloor)}{\fall{2p+2}{\ell+1}}.
 \end{aligned}
\]
Adding the top-two value from Eq.~\eqref{eq:base-count}
gives Eq.~\eqref{eq:hierarchy}, with an empty sum at $k=2$.
For $3\le\ell\le2p-1$, we have $\lfloor\ell/2\rfloor\le p-1$,
so each of these ranks strictly increases the expected cut
fraction. At ranks $2p$ and $2p+1$, the numerator is zero.

To prove that the last three rules agree on every window,
first suppose the seeds are distinct. If the maximum is
interior or a departure occurs by rank $m-2$, all three rules
use the same seed in Eq.~\eqref{eq:topk}. Otherwise, number
the positions inward from the endpoint holding the maximum.
The first $m-2$ ranked seeds occupy $0,\ldots,m-3$ in order,
so the top-$(m-2)$ rule returns its default bit $1$. Only
positions $m-2$ and $m-1$ remain.
\begin{enumerate}
\item If the seed of rank $m-1$ occupies position $m-2$,
the last seed must occupy $m-1$. The sequence continues to
the end, so both longer rules return the default bit $1$.

\item If the seed of rank $m-1$ occupies position $m-1=2p$,
it skips position $m-2$. Both longer rules stop at that seed
and return $e(2p)=1$.
\end{enumerate}
On a tied window, all three rules give spin $+1$ by convention.
Since $m-2=2p-1$, this proves
\begin{equation}
 f_p^{(2p-1)}=f_p^{(2p)}=f_p^{(2p+1)}.
 \label{eq:hierarchy-stopping}
\end{equation}
\end{proof}

\vspace{0.25cm}
\noindent\textbf{Evaluating the Rule.} Suppose the seeds are distinct. First find the window maximum. If it is interior, the bit is $e(r_1)$. Otherwise, number the positions inward from the endpoint holding the maximum. Once the first $i$ ranks have filled $0,\ldots,i-1$ in order, the
seed of rank $i+1$ is the largest among positions
$i,\ldots,m-1$. A single scan from $m-1$ back to $1$ finds
all these maxima by recording, at each $i$, the position of
the largest seed seen so far.

Read the records in order for $i=1,\ldots,k-1$. A record
pointing to $i$ means that the next seed continues the
sequence. The first record pointing to a position $j>i$
therefore gives the first departure, and the bit is $e(j)$.
If every record points to its own position, the bit is $1$.
Each scan visits at most $m=2p+1$ positions, so $O(p)$
comparisons per vertex suffice for every $k$, including
the full rule.

\vspace{0.5cm}
\noindent\textbf{Cut Fraction at Radius Three.}
The full rule uses $2p-1=5$ ranks. At radius three, the last useful rank is five. The top-two
value $37/42$ rises by $1/210$ to $31/35$ at rank three.
The fourth rank adds $1/1680$, as computed in
Section~\ref{sec:hierarchy}, bringing the cut fraction to
$1489/1680$. Substituting $\ell=5$ in Eq.~\eqref{eq:increment}
gives the final gain, $4/\fall{8}{6}=1/5040$. Thus the full
rule has expected cut fraction
\[
 \alpha_3(f_3^{(5)})
 =\frac{1489}{1680}+\frac{1}{5040}
 =\frac{1117}{1260}.
\]

The sign correction in Proposition~\ref{prop:monotone-correction}
improves on this value using the same seven seeds.
Appendix~\ref{app:monotone-correction} proves the gain for
general $p$ by examining the strictly monotone windows with
exactly $p+1$ negative seeds, on which the correction changes
the full rule's spin from $+1$ to $-1$.

\subsection{The Gain from Using the Signs of the Seeds}
\label{app:monotone-correction}

At $p=2$, take an increasing window with signs $(-,-,-,+,+)$.
Its middle vertex receives spin $+1$ from the full rule and
$-1$ from $\widehat f_p$. To see what this gains, we need
the spins of its two neighbours. We show that the left edge
always becomes cut. Whether the right edge also becomes cut
depends on the next seed beyond the right end of the window.

\begin{proof}[Proof of Proposition~\ref{prop:monotone-correction}]
Every vertex applies the same test within its radius-$p$
window, so the correction is translation equivariant.
Reversing a window exchanges increasing and decreasing order
and preserves the number of negative seeds. The full rule is
reflection invariant by Lemma~\ref{lem:hierarchy-symmetries},
so $\widehat f_p$ is reflection invariant as well.

Put $m=2p+1$. With probability one, all seeds are distinct
and nonzero. Fix such an assignment. By reflection it suffices
to examine a vertex that changes spin on an increasing window.

\begin{enumerate}
\item \textbf{Central Vertex.}
Write its window as $(u_0,\ldots,u_{m-1})$ in left-to-right
order. The condition for a change is
\[
 u_0<\cdots<u_p<0<u_{p+1}<\cdots<u_{m-1}.
\]
The full rule returns its default spin $+1$, and the correction
changes it to $-1$. Each neighbour shares $m-1$ increasing
seeds with this window, so if its own window is monotone, it
must also be increasing. At the left neighbour, the central
seed $u_{p-1}$ and the seed $u_p$ immediately to its right
are both negative. At the right neighbour, the central seed
$u_{p+1}$ is already positive. Thus both neighbours keep their
full-rule spins. We now determine those spins.

\item \textbf{Left Neighbour.}
Its window is $(v,u_0,\ldots,u_{m-2})$, where $v$ enters
from the left. The last three rules agree on every window
by Eq.~\eqref{eq:hierarchy-stopping}, so we may follow all
$m$ ranks when evaluating the full rule.
\begin{enumerate}
\item If $v>u_{m-2}$, the maximum is $v$ at the left
endpoint. The second-largest seed, $u_{m-2}$, is at the
opposite endpoint. The expected distance at rank two is $1$.
Here the distance from $v$ is $m-1=2p$, so the rule stops
at $u_{m-2}$ and returns bit $e(2p)=1$.

\item If $v<u_{m-2}$, the maximum is $u_{m-2}$ at the
right endpoint. In decreasing order of value, the retained
seeds are $u_{m-2},u_{m-3},\ldots,u_0$, at distances
$0,1,\ldots,m-2$ from that endpoint. If $v$ ranks last, it
completes the sequence at distance $m-1$ and the default
bit is $1$. Otherwise $v$ ranks ahead of a seed closer to
the maximum. The first departure is then at $v$, whose even
distance $m-1=2p$ again gives bit $1$.
\end{enumerate}
The left neighbour thus has spin $+1$ for every $v$.
Flipping the centre always cuts the previously uncut left edge.

\item \textbf{Right Neighbour.}
Its window is $(u_1,\ldots,u_{m-1},w)$, where $w$ enters
from the right.
\begin{enumerate}
\item \emph{The run ends, $w<u_{m-1}$.}
The maximum is $u_{m-1}$ at local position $m-2=2p-1$,
an odd interior position. The right neighbour therefore has
spin $-1$. The full rule cuts only the right edge, and
$\widehat f_p$ cuts only the left edge. The gain is zero.

\item \emph{The run continues, $w>u_{m-1}$.}
The right window is strictly increasing, so its full-rule
spin is $+1$. Both neighbours now have spin $+1$. The full
rule leaves both incident edges uncut, and $\widehat f_p$
cuts both. The gain is two.
\end{enumerate}
\end{enumerate}

Reflection gives the same two gains for a decreasing window,
with left and right exchanged. This comparison also applies
when $n=m+1$ and $v=w$, since the left-neighbour calculation
holds for every $v$. Both neighbours of each changing vertex
keep their spins, so the changing vertices are nonadjacent.
Their pairs of incident edges are disjoint. Adding their
gains proves the almost-sure comparison on the cycle.

\vspace{0.5cm}
\noindent \textbf{Counting the Two-Edge Gains.}
For an increasing window the two-edge gain occurs exactly when
\[
 u_0<\cdots<u_p<0<u_{p+1}<\cdots<u_{m-1}<w .
\]
These $m+1=2p+2$ seeds belong to distinct vertices because
$n\ge m+1$. The first $p+1$ sites must have negative seeds
and the last $p+1$ positive seeds. Their signs are independent
and equally likely, so this pattern has probability
$2^{-(2p+2)}$. Given the pattern, the negative values are
independent draws from the negative half of the interval.
Their $(p+1)!$ orders are equally likely, and exactly one
puts them in increasing order from left to right. The same
holds independently for the positive values. Every negative
value is below every positive one, so ordering each group
suffices to order the whole block. The probability of a
two-edge gain in this orientation is therefore
$1/[2^{2p+2}((p+1)!)^2]$.

At a fixed vertex the reflected event is disjoint and has
the same probability. There are thus two orientations, and
each gives two additional cut edges. Since each affected
edge is counted at one changing vertex, summing over the
$n$ vertices and dividing by the $n$ edges gives
\[
 \begin{aligned}
 \alpha_p(\widehat f_p)-\alpha_p(f_p^{(2p-1)})
 &=2\cdot 2\cdot
   \frac{1}{2^{2p+2}((p+1)!)^2}\\
 &=\frac{1}{4^p((p+1)!)^2}.
 \end{aligned}
\]
\end{proof}

\clearpage
\twocolumngrid
\endgroup
\bibliography{references}

\begin{thebibliography}{43}%
\makeatletter
\providecommand \@ifxundefined [1]{%
 \@ifx{#1\undefined}
}%
\providecommand \@ifnum [1]{%
 \ifnum #1\expandafter \@firstoftwo
 \else \expandafter \@secondoftwo
 \fi
}%
\providecommand \@ifx [1]{%
 \ifx #1\expandafter \@firstoftwo
 \else \expandafter \@secondoftwo
 \fi
}%
\providecommand \natexlab [1]{#1}%
\providecommand \enquote  [1]{``#1''}%
\providecommand \bibnamefont  [1]{#1}%
\providecommand \bibfnamefont [1]{#1}%
\providecommand \citenamefont [1]{#1}%
\providecommand \href@noop [0]{\@secondoftwo}%
\providecommand \href [0]{\begingroup \@sanitize@url \@href}%
\providecommand \@href[1]{\@@startlink{#1}\@@href}%
\providecommand \@@href[1]{\endgroup#1\@@endlink}%
\providecommand \@sanitize@url [0]{\catcode `\\12\catcode `\$12\catcode `\&12\catcode `\#12\catcode `\^12\catcode `\_12\catcode `\%12\relax}%
\providecommand \@@startlink[1]{}%
\providecommand \@@endlink[0]{}%
\providecommand \url  [0]{\begingroup\@sanitize@url \@url }%
\providecommand \@url [1]{\endgroup\@href {#1}{\urlprefix }}%
\providecommand \urlprefix  [0]{URL }%
\providecommand \Eprint [0]{\href }%
\providecommand \doibase [0]{http://dx.doi.org/}%
\providecommand \selectlanguage [0]{\@gobble}%
\providecommand \bibinfo  [0]{\@secondoftwo}%
\providecommand \bibfield  [0]{\@secondoftwo}%
\providecommand \translation [1]{[#1]}%
\providecommand \BibitemOpen [0]{}%
\providecommand \bibitemStop [0]{}%
\providecommand \bibitemNoStop [0]{.\EOS\space}%
\providecommand \EOS [0]{\spacefactor3000\relax}%
\providecommand \BibitemShut  [1]{\csname bibitem#1\endcsname}%
\let\auto@bib@innerbib\@empty
\bibitem [{\citenamefont {Cerezo}\ \emph {et~al.}(2021)\citenamefont {Cerezo}, \citenamefont {Arrasmith}, \citenamefont {Babbush}, \citenamefont {Benjamin}, \citenamefont {Endo}, \citenamefont {Fujii}, \citenamefont {McClean}, \citenamefont {Mitarai}, \citenamefont {Yuan}, \citenamefont {Cincio},\ and\ \citenamefont {Coles}}]{cerezo2021variational}%
  \BibitemOpen
  \bibfield  {author} {\bibinfo {author} {\bibfnamefont {M.}~\bibnamefont {Cerezo}}, \bibinfo {author} {\bibfnamefont {Andrew}\ \bibnamefont {Arrasmith}}, \bibinfo {author} {\bibfnamefont {Ryan}\ \bibnamefont {Babbush}}, \bibinfo {author} {\bibfnamefont {Simon~C.}\ \bibnamefont {Benjamin}}, \bibinfo {author} {\bibfnamefont {Suguru}\ \bibnamefont {Endo}}, \bibinfo {author} {\bibfnamefont {Keisuke}\ \bibnamefont {Fujii}}, \bibinfo {author} {\bibfnamefont {Jarrod~R.}\ \bibnamefont {McClean}}, \bibinfo {author} {\bibfnamefont {Kosuke}\ \bibnamefont {Mitarai}}, \bibinfo {author} {\bibfnamefont {Xiao}\ \bibnamefont {Yuan}}, \bibinfo {author} {\bibfnamefont {Lukasz}\ \bibnamefont {Cincio}}, \ and\ \bibinfo {author} {\bibfnamefont {Patrick~J.}\ \bibnamefont {Coles}},\ }\bibfield  {title} {\enquote {\bibinfo {title} {Variational quantum algorithms},}\ }\href {\doibase 10.1038/s42254-021-00348-9} {\bibfield  {journal} {\bibinfo  {journal} {Nature Reviews Physics}\ }\textbf {\bibinfo {volume} {3}},\ \bibinfo {pages}
  {625--644} (\bibinfo {year} {2021})}\BibitemShut {NoStop}%
\bibitem [{\citenamefont {Bharti}\ \emph {et~al.}(2022)\citenamefont {Bharti}, \citenamefont {Cervera-Lierta}, \citenamefont {Kyaw}, \citenamefont {Haug}, \citenamefont {Alperin-Lea}, \citenamefont {Anand}, \citenamefont {Degroote}, \citenamefont {Heimonen}, \citenamefont {Kottmann}, \citenamefont {Menke}, \citenamefont {Mok}, \citenamefont {Sim}, \citenamefont {Kwek},\ and\ \citenamefont {Aspuru-Guzik}}]{bharti2022noisy}%
  \BibitemOpen
  \bibfield  {author} {\bibinfo {author} {\bibfnamefont {Kishor}\ \bibnamefont {Bharti}}, \bibinfo {author} {\bibfnamefont {Alba}\ \bibnamefont {Cervera-Lierta}}, \bibinfo {author} {\bibfnamefont {Thi~Ha}\ \bibnamefont {Kyaw}}, \bibinfo {author} {\bibfnamefont {Tobias}\ \bibnamefont {Haug}}, \bibinfo {author} {\bibfnamefont {Sumner}\ \bibnamefont {Alperin-Lea}}, \bibinfo {author} {\bibfnamefont {Abhinav}\ \bibnamefont {Anand}}, \bibinfo {author} {\bibfnamefont {Matthias}\ \bibnamefont {Degroote}}, \bibinfo {author} {\bibfnamefont {Hermanni}\ \bibnamefont {Heimonen}}, \bibinfo {author} {\bibfnamefont {Jakob~S.}\ \bibnamefont {Kottmann}}, \bibinfo {author} {\bibfnamefont {Tim}\ \bibnamefont {Menke}}, \bibinfo {author} {\bibfnamefont {Wai-Keong}\ \bibnamefont {Mok}}, \bibinfo {author} {\bibfnamefont {Sukin}\ \bibnamefont {Sim}}, \bibinfo {author} {\bibfnamefont {Leong-Chuan}\ \bibnamefont {Kwek}}, \ and\ \bibinfo {author} {\bibfnamefont {Al{\'a}n}\ \bibnamefont {Aspuru-Guzik}},\ }\bibfield  {title} {\enquote
  {\bibinfo {title} {Noisy intermediate-scale quantum algorithms},}\ }\href {\doibase 10.1103/RevModPhys.94.015004} {\bibfield  {journal} {\bibinfo  {journal} {Rev. Mod. Phys.}\ }\textbf {\bibinfo {volume} {94}},\ \bibinfo {pages} {015004} (\bibinfo {year} {2022})}\BibitemShut {NoStop}%
\bibitem [{\citenamefont {McClean}\ \emph {et~al.}(2016)\citenamefont {McClean}, \citenamefont {Romero}, \citenamefont {Babbush},\ and\ \citenamefont {Aspuru-Guzik}}]{mcClean2016theory}%
  \BibitemOpen
  \bibfield  {author} {\bibinfo {author} {\bibfnamefont {Jarrod~R}\ \bibnamefont {McClean}}, \bibinfo {author} {\bibfnamefont {Jonathan}\ \bibnamefont {Romero}}, \bibinfo {author} {\bibfnamefont {Ryan}\ \bibnamefont {Babbush}}, \ and\ \bibinfo {author} {\bibfnamefont {Alán}\ \bibnamefont {Aspuru-Guzik}},\ }\bibfield  {title} {\enquote {\bibinfo {title} {The theory of variational hybrid quantum-classical algorithms},}\ }\href {\doibase 10.1088/1367-2630/18/2/023023} {\bibfield  {journal} {\bibinfo  {journal} {New Journal of Physics}\ }\textbf {\bibinfo {volume} {18}},\ \bibinfo {pages} {023023} (\bibinfo {year} {2016})}\BibitemShut {NoStop}%
\bibitem [{\citenamefont {Farhi}\ \emph {et~al.}(2014{\natexlab{a}})\citenamefont {Farhi}, \citenamefont {Goldstone},\ and\ \citenamefont {Gutmann}}]{Farhi2014}%
  \BibitemOpen
  \bibfield  {author} {\bibinfo {author} {\bibfnamefont {Edward}\ \bibnamefont {Farhi}}, \bibinfo {author} {\bibfnamefont {Jeffrey}\ \bibnamefont {Goldstone}}, \ and\ \bibinfo {author} {\bibfnamefont {Sam}\ \bibnamefont {Gutmann}},\ }\href {\doibase 10.48550/arXiv.1411.4028} {\enquote {\bibinfo {title} {A quantum approximate optimization algorithm},}\ } (\bibinfo {year} {2014}{\natexlab{a}}),\ \Eprint {http://arxiv.org/abs/1411.4028} {arXiv:1411.4028 [quant-ph]} \BibitemShut {NoStop}%
\bibitem [{\citenamefont {Farhi}\ \emph {et~al.}(2020{\natexlab{a}})\citenamefont {Farhi}, \citenamefont {Gamarnik},\ and\ \citenamefont {Gutmann}}]{FGG2020typical}%
  \BibitemOpen
  \bibfield  {author} {\bibinfo {author} {\bibfnamefont {Edward}\ \bibnamefont {Farhi}}, \bibinfo {author} {\bibfnamefont {David}\ \bibnamefont {Gamarnik}}, \ and\ \bibinfo {author} {\bibfnamefont {Sam}\ \bibnamefont {Gutmann}},\ }\href@noop {} {\enquote {\bibinfo {title} {The quantum approximate optimization algorithm needs to see the whole graph: A typical case},}\ } (\bibinfo {year} {2020}{\natexlab{a}}),\ \Eprint {http://arxiv.org/abs/2004.09002} {arXiv:2004.09002 [quant-ph]} \BibitemShut {NoStop}%
\bibitem [{\citenamefont {Farhi}\ \emph {et~al.}(2020{\natexlab{b}})\citenamefont {Farhi}, \citenamefont {Gamarnik},\ and\ \citenamefont {Gutmann}}]{FGG2020worst}%
  \BibitemOpen
  \bibfield  {author} {\bibinfo {author} {\bibfnamefont {Edward}\ \bibnamefont {Farhi}}, \bibinfo {author} {\bibfnamefont {David}\ \bibnamefont {Gamarnik}}, \ and\ \bibinfo {author} {\bibfnamefont {Sam}\ \bibnamefont {Gutmann}},\ }\href@noop {} {\enquote {\bibinfo {title} {The quantum approximate optimization algorithm needs to see the whole graph: Worst case examples},}\ } (\bibinfo {year} {2020}{\natexlab{b}}),\ \Eprint {http://arxiv.org/abs/2005.08747} {arXiv:2005.08747 [quant-ph]} \BibitemShut {NoStop}%
\bibitem [{\citenamefont {Wang}\ \emph {et~al.}(2018)\citenamefont {Wang}, \citenamefont {Hadfield}, \citenamefont {Jiang},\ and\ \citenamefont {Rieffel}}]{wang2018quantum}%
  \BibitemOpen
  \bibfield  {author} {\bibinfo {author} {\bibfnamefont {Zhihui}\ \bibnamefont {Wang}}, \bibinfo {author} {\bibfnamefont {Stuart}\ \bibnamefont {Hadfield}}, \bibinfo {author} {\bibfnamefont {Zhang}\ \bibnamefont {Jiang}}, \ and\ \bibinfo {author} {\bibfnamefont {Eleanor~G.}\ \bibnamefont {Rieffel}},\ }\bibfield  {title} {\enquote {\bibinfo {title} {Quantum approximate optimization algorithm for maxcut: A fermionic view},}\ }\href {\doibase 10.1103/PhysRevA.97.022304} {\bibfield  {journal} {\bibinfo  {journal} {Phys. Rev. A}\ }\textbf {\bibinfo {volume} {97}},\ \bibinfo {pages} {022304} (\bibinfo {year} {2018})}\BibitemShut {NoStop}%
\bibitem [{\citenamefont {Cole}\ and\ \citenamefont {Vishkin}(1986)}]{ColeVishkin1986}%
  \BibitemOpen
  \bibfield  {author} {\bibinfo {author} {\bibfnamefont {Richard}\ \bibnamefont {Cole}}\ and\ \bibinfo {author} {\bibfnamefont {Uzi}\ \bibnamefont {Vishkin}},\ }\bibfield  {title} {\enquote {\bibinfo {title} {Deterministic coin tossing with applications to optimal parallel list ranking},}\ }\href {\doibase 10.1016/S0019-9958(86)80023-7} {\bibfield  {journal} {\bibinfo  {journal} {Information and Control}\ }\textbf {\bibinfo {volume} {70}},\ \bibinfo {pages} {32--53} (\bibinfo {year} {1986})}\BibitemShut {NoStop}%
\bibitem [{\citenamefont {Luby}(1986)}]{Luby1986}%
  \BibitemOpen
  \bibfield  {author} {\bibinfo {author} {\bibfnamefont {Michael}\ \bibnamefont {Luby}},\ }\bibfield  {title} {\enquote {\bibinfo {title} {A simple parallel algorithm for the maximal independent set problem},}\ }\href {\doibase 10.1137/0215074} {\bibfield  {journal} {\bibinfo  {journal} {SIAM Journal on Computing}\ }\textbf {\bibinfo {volume} {15}},\ \bibinfo {pages} {1036--1053} (\bibinfo {year} {1986})}\BibitemShut {NoStop}%
\bibitem [{\citenamefont {Linial}(1992)}]{Linial1992}%
  \BibitemOpen
  \bibfield  {author} {\bibinfo {author} {\bibfnamefont {Nathan}\ \bibnamefont {Linial}},\ }\bibfield  {title} {\enquote {\bibinfo {title} {Locality in distributed graph algorithms},}\ }\href {\doibase 10.1137/0221015} {\bibfield  {journal} {\bibinfo  {journal} {SIAM J. Comput.}\ }\textbf {\bibinfo {volume} {21}},\ \bibinfo {pages} {193--201} (\bibinfo {year} {1992})}\BibitemShut {NoStop}%
\bibitem [{\citenamefont {Naor}\ and\ \citenamefont {Stockmeyer}(1995)}]{NaorStockmeyer1995}%
  \BibitemOpen
  \bibfield  {author} {\bibinfo {author} {\bibfnamefont {Moni}\ \bibnamefont {Naor}}\ and\ \bibinfo {author} {\bibfnamefont {Larry}\ \bibnamefont {Stockmeyer}},\ }\bibfield  {title} {\enquote {\bibinfo {title} {What can be computed locally?}}\ }\href {\doibase 10.1137/S0097539793254571} {\bibfield  {journal} {\bibinfo  {journal} {SIAM J. Comput.}\ }\textbf {\bibinfo {volume} {24}},\ \bibinfo {pages} {1259--1277} (\bibinfo {year} {1995})}\BibitemShut {NoStop}%
\bibitem [{\citenamefont {Suomela}(2013)}]{Suomela2013}%
  \BibitemOpen
  \bibfield  {author} {\bibinfo {author} {\bibfnamefont {Jukka}\ \bibnamefont {Suomela}},\ }\bibfield  {title} {\enquote {\bibinfo {title} {Survey of local algorithms},}\ }\href {\doibase 10.1145/2431211.2431223} {\bibfield  {journal} {\bibinfo  {journal} {ACM Comput. Surv.}\ }\textbf {\bibinfo {volume} {45}},\ \bibinfo {pages} {24:1--24:40} (\bibinfo {year} {2013})}\BibitemShut {NoStop}%
\bibitem [{\citenamefont {Lyons}(2017)}]{Lyons2017}%
  \BibitemOpen
  \bibfield  {author} {\bibinfo {author} {\bibfnamefont {Russell}\ \bibnamefont {Lyons}},\ }\bibfield  {title} {\enquote {\bibinfo {title} {Factors of {IID} on trees},}\ }\href {\doibase 10.1017/S096354831600033X} {\bibfield  {journal} {\bibinfo  {journal} {Combinatorics, Probability and Computing}\ }\textbf {\bibinfo {volume} {26}},\ \bibinfo {pages} {285--300} (\bibinfo {year} {2017})},\ \Eprint {http://arxiv.org/abs/1401.4197} {arXiv:1401.4197 [math.DS]} \BibitemShut {NoStop}%
\bibitem [{\citenamefont {Hirvonen}\ \emph {et~al.}(2017)\citenamefont {Hirvonen}, \citenamefont {Rybicki}, \citenamefont {Schmid},\ and\ \citenamefont {Suomela}}]{Hirvonen2017}%
  \BibitemOpen
  \bibfield  {author} {\bibinfo {author} {\bibfnamefont {Juho}\ \bibnamefont {Hirvonen}}, \bibinfo {author} {\bibfnamefont {Joel}\ \bibnamefont {Rybicki}}, \bibinfo {author} {\bibfnamefont {Stefan}\ \bibnamefont {Schmid}}, \ and\ \bibinfo {author} {\bibfnamefont {Jukka}\ \bibnamefont {Suomela}},\ }\bibfield  {title} {\enquote {\bibinfo {title} {Large cuts with local algorithms on triangle-free graphs},}\ }\href {\doibase 10.37236/6862} {\bibfield  {journal} {\bibinfo  {journal} {Electron. J. Combin.}\ }\textbf {\bibinfo {volume} {24}},\ \bibinfo {pages} {P4.21} (\bibinfo {year} {2017})},\ \Eprint {http://arxiv.org/abs/1402.2543} {arXiv:1402.2543} \BibitemShut {NoStop}%
\bibitem [{\citenamefont {Hastings}(2019)}]{Hastings2019}%
  \BibitemOpen
  \bibfield  {author} {\bibinfo {author} {\bibfnamefont {Matthew~B.}\ \bibnamefont {Hastings}},\ }\bibfield  {title} {\enquote {\bibinfo {title} {Classical and quantum bounded depth approximation algorithms},}\ }\href {\doibase 10.26421/QIC19.13-14-3} {\bibfield  {journal} {\bibinfo  {journal} {Quantum Inf. Comput.}\ }\textbf {\bibinfo {volume} {19}},\ \bibinfo {pages} {1116--1140} (\bibinfo {year} {2019})},\ \Eprint {http://arxiv.org/abs/1905.07047} {arXiv:1905.07047 [quant-ph]} \BibitemShut {NoStop}%
\bibitem [{\citenamefont {Marwaha}(2021)}]{Marwaha2021}%
  \BibitemOpen
  \bibfield  {author} {\bibinfo {author} {\bibfnamefont {Kunal}\ \bibnamefont {Marwaha}},\ }\bibfield  {title} {\enquote {\bibinfo {title} {Local classical {MAX-CUT} algorithm outperforms {$p=2$} {QAOA} on high-girth regular graphs},}\ }\href {\doibase 10.22331/q-2021-04-20-437} {\bibfield  {journal} {\bibinfo  {journal} {Quantum}\ }\textbf {\bibinfo {volume} {5}},\ \bibinfo {pages} {437} (\bibinfo {year} {2021})},\ \Eprint {http://arxiv.org/abs/2101.05513} {arXiv:2101.05513 [quant-ph]} \BibitemShut {NoStop}%
\bibitem [{\citenamefont {Barak}\ and\ \citenamefont {Marwaha}(2022)}]{BarakMarwaha2022}%
  \BibitemOpen
  \bibfield  {author} {\bibinfo {author} {\bibfnamefont {Boaz}\ \bibnamefont {Barak}}\ and\ \bibinfo {author} {\bibfnamefont {Kunal}\ \bibnamefont {Marwaha}},\ }\bibfield  {title} {\enquote {\bibinfo {title} {Classical algorithms and quantum limitations for maximum cut on high-girth graphs},}\ }in\ \href {\doibase 10.4230/LIPIcs.ITCS.2022.14} {\emph {\bibinfo {booktitle} {13th Innovations in Theoretical Computer Science Conference (ITCS 2022)}}},\ \bibinfo {series} {Leibniz International Proceedings in Informatics (LIPIcs)}, Vol.\ \bibinfo {volume} {215}\ (\bibinfo  {publisher} {Schloss Dagstuhl -- Leibniz-Zentrum f{\"u}r Informatik},\ \bibinfo {year} {2022})\ pp.\ \bibinfo {pages} {14:1--14:21},\ \Eprint {http://arxiv.org/abs/2106.05900} {arXiv:2106.05900 [quant-ph]} \BibitemShut {NoStop}%
\bibitem [{\citenamefont {Thompson}\ \emph {et~al.}(2022)\citenamefont {Thompson}, \citenamefont {Parekh},\ and\ \citenamefont {Marwaha}}]{ThompsonParekhMarwaha2022}%
  \BibitemOpen
  \bibfield  {author} {\bibinfo {author} {\bibfnamefont {Jessica~K.}\ \bibnamefont {Thompson}}, \bibinfo {author} {\bibfnamefont {Ojas}\ \bibnamefont {Parekh}}, \ and\ \bibinfo {author} {\bibfnamefont {Kunal}\ \bibnamefont {Marwaha}},\ }\bibfield  {title} {\enquote {\bibinfo {title} {An explicit vector algorithm for high-girth {MaxCut}},}\ }in\ \href {\doibase 10.1137/1.9781611977066.17} {\emph {\bibinfo {booktitle} {2022 Symposium on Simplicity in Algorithms ({SOSA})}}}\ (\bibinfo  {publisher} {Society for Industrial and Applied Mathematics},\ \bibinfo {year} {2022})\ pp.\ \bibinfo {pages} {238--246}\BibitemShut {NoStop}%
\bibitem [{\citenamefont {Basso}\ \emph {et~al.}(2022)\citenamefont {Basso}, \citenamefont {Farhi}, \citenamefont {Marwaha}, \citenamefont {Villalonga},\ and\ \citenamefont {Zhou}}]{Basso2022}%
  \BibitemOpen
  \bibfield  {author} {\bibinfo {author} {\bibfnamefont {Joao}\ \bibnamefont {Basso}}, \bibinfo {author} {\bibfnamefont {Edward}\ \bibnamefont {Farhi}}, \bibinfo {author} {\bibfnamefont {Kunal}\ \bibnamefont {Marwaha}}, \bibinfo {author} {\bibfnamefont {Benjamin}\ \bibnamefont {Villalonga}}, \ and\ \bibinfo {author} {\bibfnamefont {Leo}\ \bibnamefont {Zhou}},\ }\bibfield  {title} {\enquote {\bibinfo {title} {The {Quantum Approximate Optimization Algorithm} at high depth for {MaxCut} on large-girth regular graphs and the {Sherrington--Kirkpatrick} model},}\ }in\ \href {\doibase 10.4230/LIPIcs.TQC.2022.7} {\emph {\bibinfo {booktitle} {17th Conference on the Theory of Quantum Computation, Communication and Cryptography (TQC 2022)}}},\ \bibinfo {series} {Leibniz International Proceedings in Informatics}, Vol.\ \bibinfo {volume} {232}\ (\bibinfo  {publisher} {Schloss Dagstuhl -- Leibniz-Zentrum f{\"u}r Informatik},\ \bibinfo {year} {2022})\ pp.\ \bibinfo {pages} {7:1--7:21},\ \Eprint
  {http://arxiv.org/abs/2110.14206} {arXiv:2110.14206 [quant-ph]} \BibitemShut {NoStop}%
\bibitem [{\citenamefont {Hastings}(2021)}]{Hastings2021}%
  \BibitemOpen
  \bibfield  {author} {\bibinfo {author} {\bibfnamefont {Matthew~B.}\ \bibnamefont {Hastings}},\ }\href {\doibase 10.48550/arXiv.2111.12641} {\enquote {\bibinfo {title} {A classical algorithm which also beats {$\frac{1}{2}+\frac{2}{\pi}\frac{1}{\sqrt{D}}$} for high girth {MAX-CUT}},}\ } (\bibinfo {year} {2021}),\ \Eprint {http://arxiv.org/abs/2111.12641} {arXiv:2111.12641 [quant-ph]} \BibitemShut {NoStop}%
\bibitem [{\citenamefont {Li}\ \emph {et~al.}(2025)\citenamefont {Li}, \citenamefont {Su}, \citenamefont {Yang},\ and\ \citenamefont {Zhang}}]{Li2025LowGirth}%
  \BibitemOpen
  \bibfield  {author} {\bibinfo {author} {\bibfnamefont {Tongyang}\ \bibnamefont {Li}}, \bibinfo {author} {\bibfnamefont {Yuexin}\ \bibnamefont {Su}}, \bibinfo {author} {\bibfnamefont {Ziyi}\ \bibnamefont {Yang}}, \ and\ \bibinfo {author} {\bibfnamefont {Shengyu}\ \bibnamefont {Zhang}},\ }\bibfield  {title} {\enquote {\bibinfo {title} {Quantum approximate optimization algorithms for maximum cut on low-girth graphs},}\ }\href {\doibase 10.1103/jypq-v1fn} {\bibfield  {journal} {\bibinfo  {journal} {Physical Review Research}\ }\textbf {\bibinfo {volume} {7}},\ \bibinfo {pages} {033014} (\bibinfo {year} {2025})},\ \Eprint {http://arxiv.org/abs/2410.04409} {arXiv:2410.04409 [quant-ph]} \BibitemShut {NoStop}%
\bibitem [{\citenamefont {Barak}\ \emph {et~al.}(2015)\citenamefont {Barak}, \citenamefont {Moitra}, \citenamefont {O'Donnell}, \citenamefont {Raghavendra}, \citenamefont {Regev}, \citenamefont {Steurer}, \citenamefont {Trevisan}, \citenamefont {Vijayaraghavan}, \citenamefont {Witmer},\ and\ \citenamefont {Wright}}]{Barak2015}%
  \BibitemOpen
  \bibfield  {author} {\bibinfo {author} {\bibfnamefont {Boaz}\ \bibnamefont {Barak}}, \bibinfo {author} {\bibfnamefont {Ankur}\ \bibnamefont {Moitra}}, \bibinfo {author} {\bibfnamefont {Ryan}\ \bibnamefont {O'Donnell}}, \bibinfo {author} {\bibfnamefont {Prasad}\ \bibnamefont {Raghavendra}}, \bibinfo {author} {\bibfnamefont {Oded}\ \bibnamefont {Regev}}, \bibinfo {author} {\bibfnamefont {David}\ \bibnamefont {Steurer}}, \bibinfo {author} {\bibfnamefont {Luca}\ \bibnamefont {Trevisan}}, \bibinfo {author} {\bibfnamefont {Aravindan}\ \bibnamefont {Vijayaraghavan}}, \bibinfo {author} {\bibfnamefont {David}\ \bibnamefont {Witmer}}, \ and\ \bibinfo {author} {\bibfnamefont {John}\ \bibnamefont {Wright}},\ }\bibfield  {title} {\enquote {\bibinfo {title} {Beating the random assignment on constraint satisfaction problems of bounded degree},}\ }in\ \href {\doibase 10.4230/LIPIcs.APPROX-RANDOM.2015.110} {\emph {\bibinfo {booktitle} {Approximation, Randomization, and Combinatorial Optimization. Algorithms and Techniques
  (APPROX/RANDOM 2015)}}},\ \bibinfo {series} {Leibniz International Proceedings in Informatics}, Vol.~\bibinfo {volume} {40}\ (\bibinfo  {publisher} {Schloss Dagstuhl -- Leibniz-Zentrum f{\"u}r Informatik},\ \bibinfo {year} {2015})\ pp.\ \bibinfo {pages} {110--123}\BibitemShut {NoStop}%
\bibitem [{\citenamefont {Farhi}\ \emph {et~al.}(2014{\natexlab{b}})\citenamefont {Farhi}, \citenamefont {Goldstone},\ and\ \citenamefont {Gutmann}}]{Farhi2014E3LIN2}%
  \BibitemOpen
  \bibfield  {author} {\bibinfo {author} {\bibfnamefont {Edward}\ \bibnamefont {Farhi}}, \bibinfo {author} {\bibfnamefont {Jeffrey}\ \bibnamefont {Goldstone}}, \ and\ \bibinfo {author} {\bibfnamefont {Sam}\ \bibnamefont {Gutmann}},\ }\href {https://arxiv.org/abs/1412.6062} {\enquote {\bibinfo {title} {A {Quantum Approximate Optimization Algorithm} applied to a bounded occurrence constraint problem},}\ } (\bibinfo {year} {2014}{\natexlab{b}}),\ \bibinfo {note} {revised in 2015},\ \Eprint {http://arxiv.org/abs/1412.6062} {arXiv:1412.6062 [quant-ph]} \BibitemShut {NoStop}%
\bibitem [{\citenamefont {Bravyi}\ \emph {et~al.}(2020)\citenamefont {Bravyi}, \citenamefont {Kliesch}, \citenamefont {Koenig},\ and\ \citenamefont {Tang}}]{Bravyi2020}%
  \BibitemOpen
  \bibfield  {author} {\bibinfo {author} {\bibfnamefont {Sergey}\ \bibnamefont {Bravyi}}, \bibinfo {author} {\bibfnamefont {Alexander}\ \bibnamefont {Kliesch}}, \bibinfo {author} {\bibfnamefont {Robert}\ \bibnamefont {Koenig}}, \ and\ \bibinfo {author} {\bibfnamefont {Eugene}\ \bibnamefont {Tang}},\ }\bibfield  {title} {\enquote {\bibinfo {title} {Obstacles to variational quantum optimization from symmetry protection},}\ }\href {\doibase 10.1103/PhysRevLett.125.260505} {\bibfield  {journal} {\bibinfo  {journal} {Phys. Rev. Lett.}\ }\textbf {\bibinfo {volume} {125}},\ \bibinfo {pages} {260505} (\bibinfo {year} {2020})},\ \Eprint {http://arxiv.org/abs/1910.08980} {arXiv:1910.08980 [quant-ph]} \BibitemShut {NoStop}%
\bibitem [{\citenamefont {Bae}\ \emph {et~al.}(2025)\citenamefont {Bae}, \citenamefont {Kwon}, \citenamefont {Vijendran},\ and\ \citenamefont {Lee}}]{bae2025modified}%
  \BibitemOpen
  \bibfield  {author} {\bibinfo {author} {\bibfnamefont {Eunok}\ \bibnamefont {Bae}}, \bibinfo {author} {\bibfnamefont {Hyukjoon}\ \bibnamefont {Kwon}}, \bibinfo {author} {\bibfnamefont {V}~\bibnamefont {Vijendran}}, \ and\ \bibinfo {author} {\bibfnamefont {Soojoon}\ \bibnamefont {Lee}},\ }\bibfield  {title} {\enquote {\bibinfo {title} {Modified recursive {QAOA} for exact max-cut solutions on bipartite graphs: closing the gap beyond {QAOA} limit},}\ }\href {\doibase 10.1088/1751-8121/ae20d7} {\bibfield  {journal} {\bibinfo  {journal} {Journal of Physics A: Mathematical and Theoretical}\ }\textbf {\bibinfo {volume} {58}},\ \bibinfo {pages} {485304} (\bibinfo {year} {2025})}\BibitemShut {NoStop}%
\bibitem [{\citenamefont {Vijendran}\ \emph {et~al.}(2026{\natexlab{a}})\citenamefont {Vijendran}, \citenamefont {Koh}, \citenamefont {Bae}, \citenamefont {Kwon}, \citenamefont {Lam},\ and\ \citenamefont {Assad}}]{vijendran2026near}%
  \BibitemOpen
  \bibfield  {author} {\bibinfo {author} {\bibfnamefont {V}~\bibnamefont {Vijendran}}, \bibinfo {author} {\bibfnamefont {Dax~Enshan}\ \bibnamefont {Koh}}, \bibinfo {author} {\bibfnamefont {Eunok}\ \bibnamefont {Bae}}, \bibinfo {author} {\bibfnamefont {Hyukjoon}\ \bibnamefont {Kwon}}, \bibinfo {author} {\bibfnamefont {Ping~Koy}\ \bibnamefont {Lam}}, \ and\ \bibinfo {author} {\bibfnamefont {Syed~M}\ \bibnamefont {Assad}},\ }\bibfield  {title} {\enquote {\bibinfo {title} {Near-{O}ptimal {P}arameter {T}uning of {L}evel-1 {QAOA} for {I}sing {M}odels},}\ }\href {\doibase 10.22331/q-2026-07-15-2158} {\bibfield  {journal} {\bibinfo  {journal} {{Quantum}}\ }\textbf {\bibinfo {volume} {10}},\ \bibinfo {pages} {2158} (\bibinfo {year} {2026}{\natexlab{a}})}\BibitemShut {NoStop}%
\bibitem [{\citenamefont {Bae}\ and\ \citenamefont {Lee}(2024)}]{bae2024recursive}%
  \BibitemOpen
  \bibfield  {author} {\bibinfo {author} {\bibfnamefont {Eunok}\ \bibnamefont {Bae}}\ and\ \bibinfo {author} {\bibfnamefont {Soojoon}\ \bibnamefont {Lee}},\ }\bibfield  {title} {\enquote {\bibinfo {title} {Recursive {QAOA} outperforms the original {QAOA} for the {MAX-CUT} problem on complete graphs},}\ }\href {\doibase 10.1007/s11128-024-04286-0} {\bibfield  {journal} {\bibinfo  {journal} {Quantum Information Processing}\ }\textbf {\bibinfo {volume} {23}},\ \bibinfo {pages} {78} (\bibinfo {year} {2024})}\BibitemShut {NoStop}%
\bibitem [{\citenamefont {Vijendran}\ \emph {et~al.}(2026{\natexlab{b}})\citenamefont {Vijendran}, \citenamefont {Koh}, \citenamefont {Lam},\ and\ \citenamefont {Assad}}]{dw96-xxfy}%
  \BibitemOpen
  \bibfield  {author} {\bibinfo {author} {\bibfnamefont {V}~\bibnamefont {Vijendran}}, \bibinfo {author} {\bibfnamefont {Dax~Enshan}\ \bibnamefont {Koh}}, \bibinfo {author} {\bibfnamefont {Ping~Koy}\ \bibnamefont {Lam}}, \ and\ \bibinfo {author} {\bibfnamefont {Syed~M}\ \bibnamefont {Assad}},\ }\bibfield  {title} {\enquote {\bibinfo {title} {Classical and quantum heuristics for the binary paint-shop problem},}\ }\href {\doibase 10.1103/dw96-xxfy} {\bibfield  {journal} {\bibinfo  {journal} {Phys. Rev. Appl.}\ } (\bibinfo {year} {2026}{\natexlab{b}}),\ 10.1103/dw96-xxfy}\BibitemShut {NoStop}%
\bibitem [{\citenamefont {Marwaha}(2026)}]{Marwaha2026}%
  \BibitemOpen
  \bibfield  {author} {\bibinfo {author} {\bibfnamefont {Kunal}\ \bibnamefont {Marwaha}},\ }\href {\doibase 10.48550/arXiv.2606.29562} {\enquote {\bibinfo {title} {The {QAOA} on the ring of disagrees},}\ } (\bibinfo {year} {2026}),\ \Eprint {http://arxiv.org/abs/2606.29562} {arXiv:2606.29562 [quant-ph]} \BibitemShut {NoStop}%
\bibitem [{\citenamefont {Kol}\ \emph {et~al.}(2026)\citenamefont {Kol}, \citenamefont {Ben-Shahar}, \citenamefont {Sulimany},\ and\ \citenamefont {Englund}}]{Kol2026}%
  \BibitemOpen
  \bibfield  {author} {\bibinfo {author} {\bibfnamefont {Uri}\ \bibnamefont {Kol}}, \bibinfo {author} {\bibfnamefont {Maor}\ \bibnamefont {Ben-Shahar}}, \bibinfo {author} {\bibfnamefont {Kfir}\ \bibnamefont {Sulimany}}, \ and\ \bibinfo {author} {\bibfnamefont {Dirk}\ \bibnamefont {Englund}},\ }\href {\doibase 10.48550/arXiv.2606.29687} {\enquote {\bibinfo {title} {A machine-verified proof of a quantum-optimization conjecture},}\ } (\bibinfo {year} {2026}),\ \Eprint {http://arxiv.org/abs/2606.29687} {arXiv:2606.29687 [quant-ph]} \BibitemShut {NoStop}%
\bibitem [{\citenamefont {Mbeng}\ \emph {et~al.}(2019)\citenamefont {Mbeng}, \citenamefont {Fazio},\ and\ \citenamefont {Santoro}}]{Mbeng2019}%
  \BibitemOpen
  \bibfield  {author} {\bibinfo {author} {\bibfnamefont {Glen~Bigan}\ \bibnamefont {Mbeng}}, \bibinfo {author} {\bibfnamefont {Rosario}\ \bibnamefont {Fazio}}, \ and\ \bibinfo {author} {\bibfnamefont {Giuseppe~E.}\ \bibnamefont {Santoro}},\ }\href@noop {} {\enquote {\bibinfo {title} {Quantum annealing: a journey through digitalization, control, and hybrid quantum variational schemes},}\ } (\bibinfo {year} {2019}),\ \Eprint {http://arxiv.org/abs/1906.08948} {arXiv:1906.08948 [quant-ph]} \BibitemShut {NoStop}%
\bibitem [{\citenamefont {Vijendran}\ \emph {et~al.}(2024)\citenamefont {Vijendran}, \citenamefont {Das}, \citenamefont {Koh}, \citenamefont {Assad},\ and\ \citenamefont {Lam}}]{vijendran2024expressive}%
  \BibitemOpen
  \bibfield  {author} {\bibinfo {author} {\bibfnamefont {V}~\bibnamefont {Vijendran}}, \bibinfo {author} {\bibfnamefont {Aritra}\ \bibnamefont {Das}}, \bibinfo {author} {\bibfnamefont {Dax~Enshan}\ \bibnamefont {Koh}}, \bibinfo {author} {\bibfnamefont {Syed~M}\ \bibnamefont {Assad}}, \ and\ \bibinfo {author} {\bibfnamefont {Ping~Koy}\ \bibnamefont {Lam}},\ }\bibfield  {title} {\enquote {\bibinfo {title} {An expressive ansatz for low-depth quantum approximate optimisation},}\ }\href {\doibase 10.1088/2058-9565/ad200a} {\bibfield  {journal} {\bibinfo  {journal} {Quantum Science and Technology}\ }\textbf {\bibinfo {volume} {9}},\ \bibinfo {pages} {025010} (\bibinfo {year} {2024})}\BibitemShut {NoStop}%
\bibitem [{\citenamefont {Govia}\ \emph {et~al.}(2021)\citenamefont {Govia}, \citenamefont {Poole}, \citenamefont {Saffman},\ and\ \citenamefont {Krovi}}]{govia2021freedom}%
  \BibitemOpen
  \bibfield  {author} {\bibinfo {author} {\bibfnamefont {L.~C.~G.}\ \bibnamefont {Govia}}, \bibinfo {author} {\bibfnamefont {C.}~\bibnamefont {Poole}}, \bibinfo {author} {\bibfnamefont {M.}~\bibnamefont {Saffman}}, \ and\ \bibinfo {author} {\bibfnamefont {H.~K.}\ \bibnamefont {Krovi}},\ }\bibfield  {title} {\enquote {\bibinfo {title} {Freedom of the mixer rotation axis improves performance in the quantum approximate optimization algorithm},}\ }\href {\doibase 10.1103/PhysRevA.104.062428} {\bibfield  {journal} {\bibinfo  {journal} {Phys. Rev. A}\ }\textbf {\bibinfo {volume} {104}},\ \bibinfo {pages} {062428} (\bibinfo {year} {2021})}\BibitemShut {NoStop}%
\bibitem [{\citenamefont {Ng}\ \emph {et~al.}(2024)\citenamefont {Ng}, \citenamefont {Koh},\ and\ \citenamefont {Koh}}]{ng2024analytical}%
  \BibitemOpen
  \bibfield  {author} {\bibinfo {author} {\bibfnamefont {Truman~Yu}\ \bibnamefont {Ng}}, \bibinfo {author} {\bibfnamefont {Jin~Ming}\ \bibnamefont {Koh}}, \ and\ \bibinfo {author} {\bibfnamefont {Dax~Enshan}\ \bibnamefont {Koh}},\ }\href {\doibase 10.48550/arXiv.2411.09745} {\enquote {\bibinfo {title} {Analytical expressions for the quantum approximate optimization algorithm and its variants},}\ } (\bibinfo {year} {2024}),\ \Eprint {http://arxiv.org/abs/2411.09745} {arXiv:2411.09745 [quant-ph]} \BibitemShut {NoStop}%
\bibitem [{\citenamefont {Flin}\ \emph {et~al.}(2026)\citenamefont {Flin}, \citenamefont {Raevskaya}, \citenamefont {Stimpert}, \citenamefont {Suomela},\ and\ \citenamefont {Yang}}]{Flin2026}%
  \BibitemOpen
  \bibfield  {author} {\bibinfo {author} {\bibfnamefont {Maxime}\ \bibnamefont {Flin}}, \bibinfo {author} {\bibfnamefont {Alesya}\ \bibnamefont {Raevskaya}}, \bibinfo {author} {\bibfnamefont {Ronja}\ \bibnamefont {Stimpert}}, \bibinfo {author} {\bibfnamefont {Jukka}\ \bibnamefont {Suomela}}, \ and\ \bibinfo {author} {\bibfnamefont {Qingxin}\ \bibnamefont {Yang}},\ }\href {\doibase 10.48550/arXiv.2603.04235} {\enquote {\bibinfo {title} {{2}-coloring cycles in one round},}\ } (\bibinfo {year} {2026}),\ \Eprint {http://arxiv.org/abs/2603.04235} {arXiv:2603.04235 [cs.DC]} \BibitemShut {NoStop}%
\bibitem [{\citenamefont {Alon}\ and\ \citenamefont {Feldheim}(2014)}]{AlonFeldheim2014}%
  \BibitemOpen
  \bibfield  {author} {\bibinfo {author} {\bibfnamefont {Noga}\ \bibnamefont {Alon}}\ and\ \bibinfo {author} {\bibfnamefont {Ohad~N.}\ \bibnamefont {Feldheim}},\ }\bibfield  {title} {\enquote {\bibinfo {title} {A note on general sliding window processes},}\ }\href {\doibase 10.1214/ECP.v19-3341} {\bibfield  {journal} {\bibinfo  {journal} {Electronic Communications in Probability}\ }\textbf {\bibinfo {volume} {19}},\ \bibinfo {pages} {1--7} (\bibinfo {year} {2014})}\BibitemShut {NoStop}%
\bibitem [{\citenamefont {Garey}\ \emph {et~al.}(1976)\citenamefont {Garey}, \citenamefont {Johnson},\ and\ \citenamefont {Stockmeyer}}]{Garey1976}%
  \BibitemOpen
  \bibfield  {author} {\bibinfo {author} {\bibfnamefont {Michael~R.}\ \bibnamefont {Garey}}, \bibinfo {author} {\bibfnamefont {David~S.}\ \bibnamefont {Johnson}}, \ and\ \bibinfo {author} {\bibfnamefont {Larry}\ \bibnamefont {Stockmeyer}},\ }\bibfield  {title} {\enquote {\bibinfo {title} {Some simplified {NP}-complete graph problems},}\ }\href {\doibase 10.1016/0304-3975(76)90059-1} {\bibfield  {journal} {\bibinfo  {journal} {Theor. Comput. Sci.}\ }\textbf {\bibinfo {volume} {1}},\ \bibinfo {pages} {237--267} (\bibinfo {year} {1976})}\BibitemShut {NoStop}%
\bibitem [{\citenamefont {Goemans}\ and\ \citenamefont {Williamson}(1995)}]{GoemansWilliamson1995}%
  \BibitemOpen
  \bibfield  {author} {\bibinfo {author} {\bibfnamefont {Michel~X.}\ \bibnamefont {Goemans}}\ and\ \bibinfo {author} {\bibfnamefont {David~P.}\ \bibnamefont {Williamson}},\ }\bibfield  {title} {\enquote {\bibinfo {title} {Improved approximation algorithms for maximum cut and satisfiability problems using semidefinite programming},}\ }\href {\doibase 10.1145/227683.227684} {\bibfield  {journal} {\bibinfo  {journal} {J. ACM}\ }\textbf {\bibinfo {volume} {42}},\ \bibinfo {pages} {1115--1145} (\bibinfo {year} {1995})}\BibitemShut {NoStop}%
\bibitem [{\citenamefont {H{\aa}stad}(2001)}]{Hastad2001}%
  \BibitemOpen
  \bibfield  {author} {\bibinfo {author} {\bibfnamefont {Johan}\ \bibnamefont {H{\aa}stad}},\ }\bibfield  {title} {\enquote {\bibinfo {title} {Some optimal inapproximability results},}\ }\href {\doibase 10.1145/502090.502098} {\bibfield  {journal} {\bibinfo  {journal} {J. ACM}\ }\textbf {\bibinfo {volume} {48}},\ \bibinfo {pages} {798--859} (\bibinfo {year} {2001})}\BibitemShut {NoStop}%
\bibitem [{\citenamefont {{OpenAI}}(2026{\natexlab{a}})}]{OpenAIUniqueGames2026}%
  \BibitemOpen
  \bibfield  {author} {\bibinfo {author} {\bibnamefont {{OpenAI}}},\ }\href {https://github.com/openai/math/blob/main/preprints/The-Unique-Games-Theorem-September-23-2026/paper.pdf} {\enquote {\bibinfo {title} {The {Unique Games Theorem}},}\ }\bibinfo {howpublished} {OpenAI Math Release preprint} (\bibinfo {year} {2026}{\natexlab{a}})\BibitemShut {NoStop}%
\bibitem [{\citenamefont {Khot}\ \emph {et~al.}(2007)\citenamefont {Khot}, \citenamefont {Kindler}, \citenamefont {Mossel},\ and\ \citenamefont {O'Donnell}}]{KhotKindlerMosselODonnell2007}%
  \BibitemOpen
  \bibfield  {author} {\bibinfo {author} {\bibfnamefont {Subhash}\ \bibnamefont {Khot}}, \bibinfo {author} {\bibfnamefont {Guy}\ \bibnamefont {Kindler}}, \bibinfo {author} {\bibfnamefont {Elchanan}\ \bibnamefont {Mossel}}, \ and\ \bibinfo {author} {\bibfnamefont {Ryan}\ \bibnamefont {O'Donnell}},\ }\bibfield  {title} {\enquote {\bibinfo {title} {Optimal inapproximability results for {MAX-CUT} and other 2-variable {CSPs}?}}\ }\href {\doibase 10.1137/S0097539705447372} {\bibfield  {journal} {\bibinfo  {journal} {SIAM J. Comput.}\ }\textbf {\bibinfo {volume} {37}},\ \bibinfo {pages} {319--357} (\bibinfo {year} {2007})}\BibitemShut {NoStop}%
\bibitem [{\citenamefont {{OpenAI}}(2026{\natexlab{b}})}]{OpenAIMaxCut2026}%
  \BibitemOpen
  \bibfield  {author} {\bibinfo {author} {\bibnamefont {{OpenAI}}},\ }\href {https://github.com/openai/math/blob/main/preprints/A-Direct-Proof-of-Optimal-Max-Cut-Hardness-September-23-2026/paper.pdf} {\enquote {\bibinfo {title} {A direct proof of optimal {Max-Cut} hardness},}\ }\bibinfo {howpublished} {OpenAI Math Release preprint} (\bibinfo {year} {2026}{\natexlab{b}})\BibitemShut {NoStop}%
\bibitem [{\citenamefont {Trotter}\ and\ \citenamefont {Winkler}(1998)}]{TrotterWinkler1998}%
  \BibitemOpen
  \bibfield  {author} {\bibinfo {author} {\bibfnamefont {William~T.}\ \bibnamefont {Trotter}}\ and\ \bibinfo {author} {\bibfnamefont {Peter}\ \bibnamefont {Winkler}},\ }\bibfield  {title} {\enquote {\bibinfo {title} {Ramsey theory and sequences of random variables},}\ }\href {\doibase 10.1017/S0963548398003393} {\bibfield  {journal} {\bibinfo  {journal} {Combinatorics, Probability and Computing}\ }\textbf {\bibinfo {volume} {7}},\ \bibinfo {pages} {221--238} (\bibinfo {year} {1998})}\BibitemShut {NoStop}%
\end{thebibliography}%

\end{document}